\pdfoutput=1
\documentclass[12pt,a4paper]{article}
\usepackage[T1]{fontenc}
\usepackage[utf8]{inputenc}
\usepackage[british]{babel}
\usepackage{mathptmx}
\usepackage[margin=2.5cm]{geometry}
\usepackage{microtype}
\usepackage{amsmath,amssymb}
\usepackage{graphicx,booktabs,etoolbox}
\usepackage[font=small,labelfont=bf]{caption}
\usepackage{authblk}
\usepackage[numbers,sort&compress]{natbib}
\usepackage[colorlinks,allcolors=blue]{hyperref}
\graphicspath{{figures/}}
\AtBeginEnvironment{table}{\small}
\newcommand{\hd}[1]{\begin{tabular}[b]{@{}c@{}}#1\end{tabular}}
\newcommand{\Hm}{H_{\mathrm{m}}}
\newcommand{\Hgr}{H_{\mathrm{gr}}}

\title{Collective Dynamics and Transitions of Market States in Eigen-Entropy Space}
\author[1]{Abbinav Sankar Kailasam}
\author[2]{Priyanshu Raj}
\author[2]{Khushboo Srivastava}
\author[3]{Hirdesh K. Pharasi}
\author[1,2,*]{Anirban Chakraborti}
\affil[1]{Institute for Interdisciplinary Research, New Delhi 110074, India}
\affil[2]{School of Computational and Integrative Sciences, Jawaharlal Nehru University, New Delhi 110067, India}
\affil[3]{School of Engineering and Technology, BML Munjal University, Gurugram, Haryana 122413, India}
\affil[*]{Corresponding author: \href{mailto:anirban@jnu.ac.in}{anirban@jnu.ac.in}}
\date{}

\begin{document}
\maketitle

\begin{abstract}
\noindent A rising stock index can mask changes in how closely individual stocks move together. We study how this synchronisation evolves before, during and after market declines in a fixed panel of 347 S\&P~500
stocks from 2001 to November 2026. For monthly and quarterly windows we fit a three-state Gaussian mixture
to the principal components of twelve features of returns and their correlations. The states occupy overlapping regions of the eigen-entropy phase space ordered mainly by mean correlation. Most transitions connect neighbouring states. In an exploratory comparison, a mixture fitted to mean correlation alone reproduces the rarity of direct moves between the extremes and gives similar monthly persistence. The most synchronised state is uncommon during pre-crisis run-ups. All eight retrospectively identified
crises reach this state at the monthly scale, yet it accounts for only 102 of 285 crisis windows. Under the twelve-feature classification, each recovery ends in the least synchronised state at the monthly scale. A basket of equities related to artificial intelligence also shows strong synchronisation at times when the wider market is less synchronised. These configurations provide a coarse-grained description of how
collective behaviour evolves across market conditions.
\end{abstract}

\noindent\textbf{Keywords:} financial markets, eigen-entropy, correlation matrices, market states, collective dynamics, synchronisation

\section{Introduction}\label{sec:introduction}

An index can fall because a few large stocks lose value or because prices fall across much of the market.
The two declines may be similar in magnitude, yet the collective behaviour of the stocks can differ
considerably. Participants in financial markets act on different information, over different timescales
and under different constraints. Their decisions affect prices, which in turn influence subsequent
decisions~\cite{chakraborti2011,samal2021}. Interactions among participants and responses to common news
can both give rise to correlated returns. We ask how the market moves between configurations in which
these fluctuations are weakly or strongly synchronised.

The mean off-diagonal correlation $\mu$ summarises the extent to which returns move together within a time
window, or epoch. Strong correlations within a few groups and weaker correlations across many stocks can
produce the same mean. The spectrum of the correlation matrix provides one way to distinguish these
possibilities. Much of the spectrum is consistent with sampling noise~\cite{laloux1999,plerou2002}.
The largest eigenvalue is associated with a common market mode, while other eigenvectors outside the
random matrix bounds can identify business sectors~\cite{plerou2002}. Distances derived from correlations
also reveal a hierarchy of economic groups~\cite{mantegna1999}. Network geometry describes changes in
the connections between stocks~\cite{samal2021}, and persistent homology tracks how groups merge as the
distance threshold for connecting stocks increases~\cite{kulkarni2024}.

M{\"u}nnix et al.~\cite{munnix2012} grouped epochs with similar correlation matrices into market states.
Following these states over time, Pharasi et al.~\cite{pharasi2018,pharasi2019} observed frequent
persistence and predominantly neighbouring transitions. Much of this pattern survived averaging
correlations within and between sectors~\cite{martinezramos2024}. Subsequent work used trajectories and
transition patterns to guide the choice of states~\cite{pharasi2021,pharasi2024}. The collective market
mode dominates clustering of full correlation matrices~\cite{heckens2020}, and the states of the S\&P~500
follow $\mu$ particularly closely~\cite{pharasi2020}. This raises a question about the dynamics themselves.
How much of the observed persistence and transition structure would a classification based on mean
correlation alone reproduce? A similar ordering of epochs need not give similar visit lengths. A change in the assignment of a single epoch can split a long visit into shorter ones. Conversely, classifications
that disagree on many dates can give similar overall frequencies of state changes.

The eigen-entropy phase space of Chakraborti et al.~\cite{chakraborti2021} provides a common frame in
which to follow successive configurations. An eigen-entropy measures how evenly stocks contribute to a
set of weights derived from a matrix. Comparing the entropy of the full correlation matrix with those
of its market mode and its remaining modes locates an epoch in a plane. Chakraborti et al.\ found that
the entropy difference between the full matrix and its market mode decreases exponentially with $\mu$.
On a logarithmic scale, movement along one axis therefore tracks changes in synchronisation.

The scaling relation describes where epochs of a given mean correlation tend to lie. It leaves open
how long the market spends in different regions and which it visits in succession. A market that
synchronises during a crisis might have begun to do so while prices were still rising. Distinguishing
these histories requires a chronology of price movements alongside the sequence of configurations.
We ask four questions. Do statistically identified configurations occupy distinguishable regions of
the eigen-entropy phase space? How long does the market remain in each configuration and how does it
move between them? How do these paths differ across normal periods, pre-crisis run-ups, crises and
recoveries? Which properties recur across timescales and within a financial subsystem?

We follow a fixed panel of S\&P~500 equities from 2001 to November 2026 at monthly and quarterly
resolutions. We identify states from features of returns and correlations, examine their positions in the plane and compare visits and transitions with those obtained from $\mu$ alone. We then align both sequences with drawdowns
of the S\&P~500 index. Finally, we examine when a basket of equities related to artificial intelligence
(AI) synchronises with the broader market and compare its behaviour during run-ups and crises with that
of a technology basket from the dot-com era.

\section{Data and methodology}\label{sec:methods}

\begin{figure}[ht]
\centering
\includegraphics[width=\textwidth]{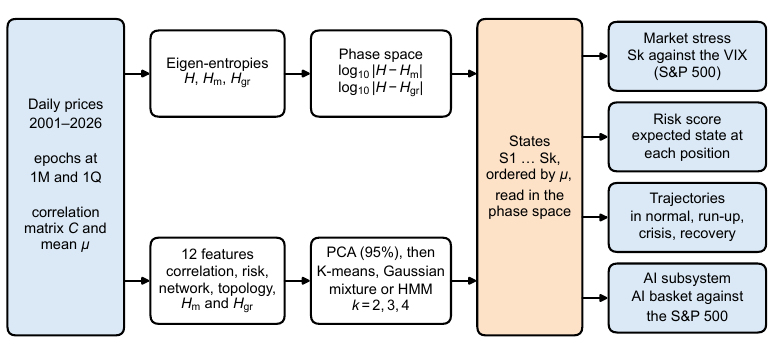}
\caption{\textbf{Analysis pipeline.}
Overlapping windows of returns yield correlation matrices at monthly (1M) and quarterly (1Q) resolutions.
Three eigen-entropies determine the coordinates of each epoch. Clustering principal components of the
features gives states ranked by mean correlation $\mu$. We compare the resulting paths across historical
conditions and equity panels. The VIX comparison applies only to the S\&P~500 panel.}
\label{fig:pipeline}
\end{figure}

Each epoch yields a point in the eigen-entropy plane and a state estimated from twelve features
(Fig.~\ref{fig:pipeline}). We follow both through time, using the same historical calendar for all panels.

\subsection{Financial data}\label{sec:methods-data}
Table~\ref{tab:panels} gives the price histories and numbers of complete epochs in the three fixed panels.
We fit each panel separately at each resolution.

\begin{table}[ht]
\caption{Equity panels and numbers of complete monthly (1M) and quarterly (1Q) epochs. Dates refer to adjusted
closing prices. The AI series is aligned with the S\&P~500 before constructing epochs.}\label{tab:panels}
\centering
\begin{tabular*}{\linewidth}{@{\extracolsep{\fill}}lrlrr@{}}
\toprule
Panel & Stocks & Price history & 1M & 1Q\\
\midrule
S\&P~500 & 347 & 2 Jan 2001--30 Nov 2026 & 1299 & 430\\
AI & 100 & 4 Jan 2021--30 Nov 2026 & 291 & 94\\
Dot-com & 100 & 2 Jan 1996--31 Dec 2002 & 349 & 114\\
\bottomrule
\end{tabular*}
\end{table}

We obtained daily closing prices adjusted for splits and dividends from Yahoo Finance in December 2026 and used
the trading calendar of the New York Stock Exchange. We excluded a stock if any price was missing or non-positive,
if an absolute daily log return exceeded 0.8 or if the return was zero for 22 consecutive trading days. We also
screened out dates with zero returns for at least 95\% of stocks. Neither zero-return screen removed any stock or
date. Of the 503 S\&P~500 constituents listed on Wikipedia on 13 December 2026, 151 lacked complete histories,
largely because they listed after the sample began. Five others exceeded the return threshold. All five moves
were genuine, including that of AIG on 15 September 2008. The resulting panel covers 6516 trading days and
favours firms that survived the entire period.

We selected the two baskets from Nasdaq's screener using industry classifications and a minimum market
capitalisation of \$1 billion at screening. Among eligible securities with complete prices we retained one
share class per company and selected the 100 with the highest mean daily dollar volume in December 2020
for AI and December 1995 for the dot-com basket (Supplementary Note~2). Both rankings apply retrospectively
to survivors. A continuous price record can span changes in the underlying business. We start the AI
return calculation from the closing price on 14 January 2021 to align epochs with the S\&P~500 panel.

The official S\&P~500 closing index (\texttt{\^{}GSPC}) from 3 January 1995 supplies the chronology of
market conditions. The CBOE Volatility Index (VIX) close provides an external measure of stress for the
S\&P~500 panel. Neither series enters the clustering.

\subsection{Temporal scales and correlation matrices}\label{sec:methods-scales}
For adjusted price $P_i(t)$ of stock $i$ on trading day $t$, we compute the daily log return
$r_i(t)=\ln[P_i(t)/P_i(t-1)]$. An epoch $\tau$ contains $M$ consecutive daily returns and ends on trading day
$t_\tau$. We retain every complete window whose start lies an integer multiple of the shift $\Delta$ from the
first return. We date each epoch by $t_\tau$.

At the monthly scale (1M), $(M,\Delta)=(22,5)$ trading days. At the quarterly scale (1Q) we use
$(66,15)$. Both the estimation period and the interval between observations triple, leaving the fraction
of shared returns $1-\Delta/M$ unchanged at approximately 0.77.

Writing $\langle\cdot\rangle_\tau$ for an average over the window and
$\sigma_{i,\tau}^2=\langle r_i^2\rangle_\tau-\langle r_i\rangle_\tau^2$, we form the Pearson correlation matrix
of the $N$ stocks and its mean off-diagonal correlation,
\begin{equation}
 C_{ij}^{(\tau)}=\frac{\langle r_i r_j\rangle_\tau-
 \langle r_i\rangle_\tau\langle r_j\rangle_\tau}{\sigma_{i,\tau}\sigma_{j,\tau}},
 \qquad \mu_\tau=\frac{1}{N(N-1)}\sum_{i\ne j} C_{ij}^{(\tau)} .
\end{equation}
A high $\mu_\tau$ indicates that returns tend to move together across the panel. Each matrix is symmetric and
positive semidefinite with unit diagonal. Centring the returns leaves at most $M-1$ independent time directions.
The rank is thus at most 21 at 1M and 65 at 1Q, below $N$ in every panel. The resulting singularity matters for
portfolio optimisation, while the shared returns induce dependence between successive estimates.

\subsection{Spectral decomposition and eigen-entropy}\label{sec:methods-entropy}
Suppressing the epoch index, let $\lambda_1\geq\cdots\geq\lambda_N\geq0$ and $\mathbf v_i$ denote the
eigenvalues and orthonormal eigenvectors of $C$. Each eigenvalue gives the variance of the standardised returns
projected onto its eigenvector. Following Chakraborti et al.~\cite{chakraborti2021}, we separate the leading
market mode from the remaining group and random modes~\cite{laloux1999,plerou2002},
\begin{equation}
 C=C_{\mathrm m}+C_{\mathrm{gr}},\qquad
 C_{\mathrm m}=\lambda_1\mathbf v_1\mathbf v_1^\top,\qquad
 C_{\mathrm{gr}}=\sum_{i=2}^N\lambda_i\mathbf v_i\mathbf v_i^\top .
\end{equation}
The first term describes the strongest common direction of fluctuation. The residual matrix
$C_{\mathrm{gr}}$ retains both group structure and sampling noise. We make no further separation of
these contributions.

For each of these matrices $A$, we form the element-wise square $B=A\circ A$, with $B_{ij}=A_{ij}^2$.
By the Perron--Frobenius theorem, this non-negative matrix admits a non-negative eigenvector $\mathbf w$
for its largest eigenvalue. We require this eigenvalue to be simple so that the normalised weights are unique.
We take the Shannon entropy of the normalised eigenvector entries~\cite{chakraborti2021},
\begin{equation}
 p_i=\frac{w_i}{\sum_j w_j},\qquad H(A)=-\sum_{i:p_i>0}p_i\ln p_i .
\end{equation}
It ranges from zero when a single stock carries all the weight to $\ln N$ when every stock carries equal weight.
The weights describe participation across stocks. They come from a single eigenvector of the
element-wise square, whereas an entropy of the eigenvalue spectrum would distribute weight across modes.
We write $H=H(C)$, $\Hm=H(C_{\mathrm m})$ and $\Hgr=H(C_{\mathrm{gr}})$.

The meaning of participation is particularly transparent for the market mode. With $y_i=v_{1i}^2$, where $v_{1i}$ is the $i$th entry of $\mathbf v_1$, the element-wise square is rank one,
\begin{equation}
 C_{\mathrm m}\circ C_{\mathrm m}=\lambda_1^2\mathbf y\mathbf y^\top,\qquad
 \sum_i y_i=1,\qquad \Hm=-\sum_{i:y_i>0}y_i\ln y_i .
\end{equation}
Thus $\Hm$ measures how evenly stocks participate in the leading mode. The magnitude of its eigenvalue cancels
from the normalisation.

Each epoch has coordinates $\mathbf z_\tau=(u_\tau,v_\tau)$ given by
\begin{equation}
 u=\log_{10}\max\{|H-\Hm|,10^{-8}\},\qquad
 v=\log_{10}\max\{|H-\Hgr|,10^{-8}\}.
\end{equation}
The floor keeps both logarithms finite. Taking absolute values discards the sign of each difference.
$H-\Hm$ is positive throughout the S\&P~500 sample and in both baskets at 1M. At 1Q it is non-positive in
25 of 94 AI epochs and 1 of 114 dot-com epochs. The entropy bound depends on $N$, so we compare ranks
within panels of different sizes.

For the S\&P~500 we assess the empirical scaling $H-\Hm=\alpha e^{-\beta\mu}$ of
Chakraborti et al.~\cite{chakraborti2021} by least squares on $\ln(H-\Hm)$ and report adjusted $R^2$ on that
scale. For a positive difference above the floor the fitted relation gives
$u_{\mathrm{fit}}=\log_{10}\alpha-\beta\mu/\ln 10$.

We describe the distribution of positions by Gaussian kernel density estimation and by Gaussian mixtures
selected using the Bayesian information criterion (BIC)~\cite{schwarz1978}. These describe the geometry of
the plane independently of the choice of state count in feature space (Supplementary Note~1).

\subsection{Feature space}\label{sec:methods-features}
We describe each epoch by twelve features (Table~\ref{tab:features}). Ten draw on financial, network and
topological measures used by Samal et al.~\cite{samal2021} and Kulkarni et al.~\cite{kulkarni2024}. We include
$\Hm$ and $\Hgr$ to represent participation in the two parts of the spectrum. Both enter the phase coordinates,
so the appearance of the fitted states in the plane cannot independently validate the clustering.

\begin{table}[ht]
\caption{Features of an epoch. The financial measures use the panel's own prices. The network and persistence
measures use distances derived from the same correlation matrix (Supplementary Note~4).}\label{tab:features}
\centering
\begin{tabular*}{\linewidth}{@{\extracolsep{\fill}}ll@{}}
\toprule
Feature & Quantity measured\\
\midrule
Panel index return & Log change in mean price over $\Delta$ days\\
GARCH volatility & Conditional standard deviation of that return\\
Markowitz risk & Minimum daily portfolio standard deviation\\
Mean correlation & Mean of the off-diagonal entries of $C$\\
Network entropy & Entropy of the remaining degree\\
Communication efficiency & Mean inverse shortest-path length\\
Forman--Ricci curvature & Mean curvature over weighted edges\\
Persistent entropy & Entropy of normalised finite lifetimes\\
Landscape $L_1$ norm & Area under the first landscape\\
Landscape $L_2$ norm & Square root of its integrated square\\
Market-mode entropy $\Hm$ & Entropy of squared market-mode loadings\\
Residual entropy $\Hgr$ & Eigen-entropy of the group and random part\\
\bottomrule
\end{tabular*}
\end{table}

\textbf{Financial measures.}
The panel price index $I(t)=N^{-1}\sum_i P_i(t)$ is the mean price, so higher-priced stocks have greater influence.
Its log return $r_{I,\tau}=\ln[I(t_\tau)/I(t_\tau-\Delta)]$ covers the final $\Delta$ trading days.
We estimate its conditional standard deviation $\sigma_{I,\tau}$ using a constant-mean GARCH(1,1)
model~\cite{bollerslev1986},
\begin{equation}
 r_{I,\tau}=c+\epsilon_\tau,\qquad
 \sigma_{I,\tau}^2=\omega+a\epsilon_{\tau-1}^2+b\sigma_{I,\tau-1}^2 .
\end{equation}
We estimate one model over all epochs of each panel and scale, except in the out-of-sample analysis.
For the sample covariance matrix $\Sigma_\tau$ of daily stock returns in the window, Markowitz
risk~\cite{markowitz1952} is
\begin{equation}
 \sigma_{\mathrm{MV},\tau}=\left(\min_{\boldsymbol\theta\geq0,\ \sum_i \theta_i=1}
 \boldsymbol\theta^\top\Sigma_\tau\boldsymbol\theta\right)^{1/2}.
\end{equation}
Here $\boldsymbol\theta$ is the vector of portfolio weights. Markowitz risk is a daily standard deviation, whereas GARCH volatility refers to $\Delta$-day returns. We refer to the
index return, GARCH volatility and Markowitz risk collectively as the risk features.

The singular covariance matrix admits a zero-variance long-only portfolio in 261 of 1299 monthly S\&P~500 epochs.
There the SCS solver returns a residual above zero. The monthly S\&P~500 GARCH fit stops at its starting values,
and the quarterly dot-com fit has $a=0$, $b=1$, so its variance follows a time trend. We retain these estimates
and report the sensitivity of the classifications to numerical accuracy in Supplementary Note~3.

\textbf{Correlation, network and topology.}
We compute distances $d_{ij}=\sqrt{2(1-C_{ij})}$~\cite{mantegna1999}. For network measures we construct
a minimum spanning tree and add every pair with $C_{ij}\geq0.65$, using distance as edge length. For
zero-dimensional persistent homology we vary the distance threshold over all pairs and record when
components merge. Both landscape norms depend on the longest tree edge alone and rank epochs identically
(Supplementary Note~4).

\textbf{Principal components.}
We standardise each feature to zero mean and unit variance within each panel and scale. For covariance
eigenvalues $\eta_1\geq\cdots\geq\eta_{12}$ we retain the smallest number $q$ of principal components
with $\sum_{j=1}^q\eta_j/\sum_{j=1}^{12}\eta_j\geq0.95$. The monthly and quarterly fits retain 6 and 7
components for the S\&P~500 panel, 7 and 5 for AI and 6 and 7 for the dot-com basket, respectively
(Supplementary Note~1).

\subsection{Statistical identification of market states}\label{sec:methods-states}
We assign the principal component scores $\mathbf x_\tau$ to $k=2,3,4$ states, giving three resolutions
of the coarse-graining~\cite{munnix2012}. K-means minimises the within-cluster sum of squared distances
to the centres. A Gaussian mixture allows groups of different shapes and sizes, with density
\begin{equation}
 p(\mathbf x)=\sum_{i=1}^k \phi_i\,\mathcal N(\mathbf x;\mathbf m_i,V_i),
 \qquad \phi_i\geq0,\quad\sum_i \phi_i=1 .
\end{equation}
We fit K-means and the Gaussian mixture in scikit-learn~\cite{pedregosa2011}.
The mixing weights $\phi_i$, means $\mathbf m_i$ and full covariance matrices $V_i$ are fitted by maximum likelihood. We assign
each epoch to the component with the highest posterior probability. A Gaussian hidden Markov model (HMM)
also estimates transitions between successive latent states. Supplementary Note~1 gives fitting details.

We rank states by their mean $\mu$ within each fit and label them S1, S2 and so on in increasing order. The rank fixes the order of the means but leaves the extent of overlap open. We chose the three-state Gaussian mixture as the principal classification after examining initial results, taking account of its stability across initialisations. It provides an interpretable intermediate resolution. The remaining eight configurations allow comparisons across algorithms and state counts.
The algorithms use time differently. K-means and the mixture classify an epoch from its features,
whereas the HMM uses the order of observations to estimate a sequence of latent states. We therefore
interpret their residence distributions in the context of each fitting procedure.

After inspecting the fitted states we also fitted a Gaussian mixture to $\mu$ alone on the same epochs. This exploratory benchmark asks which features of the dynamics recur under a simpler classification. For the dynamical comparison both fits use $k=3$ and determine their own state sizes. Because a larger state offers more opportunities for both endpoints of a pair to fall within it, we report the state sizes alongside the transition frequencies.

\subsection{Characterisation of market dynamics}\label{sec:methods-dynamics}
We colour each position $\mathbf z_\tau$ by its label $s_\tau$ and join successive positions within
historical episodes. For $T$ epochs we define the occupancy $\pi_i$, pair counts $n_{ij}(h)$ at lag $h$,
conditional transition frequencies and overall fraction of matching endpoints as
\begin{equation}
 \pi_i=\frac{1}{T}\sum_{\tau=1}^T\mathbf{1}\{s_\tau=i\},\qquad
 n_{ij}(h)=\sum_{\tau=1}^{T-h}\mathbf{1}\{s_\tau=i,\ s_{\tau+h}=j\},
\end{equation}
\begin{equation}
 P_{ij}(h)=\frac{n_{ij}(h)}{\sum_{\ell=1}^k n_{i\ell}(h)},\qquad
 P_{\mathrm{stay}}(h)=\frac{\sum_{i=1}^k n_{ii}(h)}{T-h}.
\end{equation}
Rows without eligible starts remain undefined. At step 1 windows share 17 of 22 or 51 of 66 returns.
Step 5 is the first lag with disjoint windows, whose endpoints are 25 or 75 trading days apart. The
market may change state between matching endpoints.

A visit is a maximal run of consecutive epochs in one state. We allocate one shift per observation,
so a run of $n$ epochs has duration $n\Delta$ on the sampled sequence. For the $R_i$ visits to state
$i$, with durations $D_{ir}$, we report the median and empirical survival function
\begin{equation}
 \widehat S_i(d)=\frac{1}{R_i}\sum_{r=1}^{R_i}\mathbf{1}\{D_{ir}\geq d\}.
 \label{eq:run-survival}
\end{equation}
We retain boundary runs at their observed lengths, which can underestimate their duration.

\textbf{Continuous phase-space risk score.}
For each Gaussian mixture we estimate a bivariate Gaussian density $g_i$ from the mean and sample
covariance of positions assigned to state $i$. Using the observed occupancies as prior weights, we obtain
\begin{equation}
 P(\mathrm S_i\mid\mathbf z)=\frac{\pi_i g_i(\mathbf z)}{\sum_j\pi_j g_j(\mathbf z)},\qquad
 R(\mathbf z)=\sum_{i=1}^k\frac{i-1}{k-1}P(\mathrm S_i\mid\mathbf z).
\end{equation}
At $k=3$ the score is $0.5P(\mathrm{S2}\mid\mathbf z)+P(\mathrm{S3}\mid\mathbf z)$. It gives the expected
normalised state rank at a position. Estimation uses feature-based labels, whereas evaluation needs only
the two coordinates. The probabilities in this equation refer to the fitted densities in the plane.
They differ from the component probabilities used to assign labels in principal component space.
The score has no calibration to loss magnitude or crisis probability.

\subsection{Identification of historical market conditions}\label{sec:methods-conditions}
We date historical conditions retrospectively from the closing value $J_t$ of the S\&P~500 index, independently of the fitted states. For the running peak $J_t^*=\max_{t'\leq t}J_{t'}$, the drawdown is $1-J_t/J_t^*$. If a drawdown reaches
15\%, we label the period from the peak through the lowest close before the peak is regained or the
record ends as a crisis. Recovery begins the next day and lasts while the index remains below the peak.
Within recoveries we apply the rule recursively from the trough to identify nested declines.

For each non-nested crisis a rise of at least 15\% over the preceding twelve months defines a pre-crisis
run-up ending just before the peak. Crises take precedence over recoveries,
then run-ups. Other days are normal.

A window containing any crisis day counts as a crisis epoch, even if it ends after the trough. Otherwise
a strict majority of days determines its condition, leaving four monthly and one quarterly S\&P~500
epochs unclassified. We revised these rules after examining initial results (Supplementary Note~5).
For a condition $\mathcal C_j$ and counts $n(\cdot)$ we distinguish the two conditional frequencies
\begin{equation}
 P(\mathrm S_i\mid\mathcal C_j)=\frac{n(\mathrm S_i\cap\mathcal C_j)}{n(\mathcal C_j)},\qquad
 P(\mathcal C_j\mid\mathrm S_i)=\frac{n(\mathrm S_i\cap\mathcal C_j)}{n(\mathrm S_i)} .
\end{equation}
The second denominator includes unclassified epochs. We count step-5 pairs within uninterrupted episodes
and record whether each crisis reaches S3 and each recovery ends in S1. For interrupted recoveries we
use the last epoch of the final segment. A crisis reaches S3 if at least one assigned epoch lies in
that state. This episode count gives each decline the same weight irrespective of duration, whereas
$P(\mathrm{S3}\mid\mathcal C_j)$ gives each assigned epoch the same weight.

\subsection{Statistical validation and robustness}\label{sec:methods-validation}
\textbf{Market stress.}
We compare the highest-ranked state with a VIX close above 30 on the last trading day of each S\&P~500
epoch. This labels 123 of 1299 monthly and 40 of 430 quarterly epochs. We call these stress epochs, to distinguish them from the crisis epochs dated by drawdowns. Precision is the fraction of epochs in the highest-ranked state that are stress epochs, and recall is the fraction of stress epochs that lie in that state. We use their harmonic mean (F1), assigning zero when it is undefined. The check is contemporaneous.

\textbf{Earlier fits.}
For each calendar year from 2018 onwards we test the S\&P~500 epochs ending in that year. Training uses only
epochs ending before the first test window begins. We estimate the GARCH parameters, feature means and standard
deviations, principal components, three-component mixture and state ordering on the training sample. We update
conditional variance with observed returns using those parameters. We also refit the mixture to $\mu$ alone.
We pool classifications across test years before computing F1. A second check uses a single split at
1 January 2018 (Supplementary Table~\ref{tab:oos}). Both classify completed windows with earlier fits.
All other state analyses use full-sample fits.

\textbf{Uncertainty and sensitivity.}
We use 1000 circular block bootstrap resamples~\cite{kunsch1989,politis1992} with blocks of 25 consecutive
epoch or pair contributions and report the 2.5th and 97.5th percentiles. For differences in F1, persistence,
S3 endpoint agreement and crisis occupancy we resample the two classifications together, recomputing
ratios with labels and dates fixed. These intervals omit selection and fitting uncertainty and carry no
adjustment for multiple comparisons. We also omit each crisis in turn without refitting. Supplementary
Note~1 describes checks for sensitivity to initialisation, temporal drift and revised prices.
For the temporal drift check we correlate the indicator of membership in each state with epoch order
using Spearman's $\rho$. For the association between the first principal component and $\mu$ we report
Pearson's $r$. The sign of a principal component is arbitrary.

\textbf{Timing of market stress.}
We use Spearman correlations to relate the score to $\mu$, volatility, Markowitz risk and, for the
S\&P~500 panel, the VIX. Bidirectional Granger tests~\cite{granger1969} on disjoint windows probe lagged
associations with the VIX within the estimation sample (Supplementary Note~1).

\section{Organisation of financial markets in the eigen-entropy phase space}\label{sec:organisation}

We first locate the S\&P~500 epochs in the plane without reference to their state labels. We then examine
how the labels fitted in feature space relate to position and to financial measures. S1, S2 and S3 refer to the principal classification unless otherwise specified.

\subsection{Geometry and scaling of the eigen-entropy phase space}\label{sec:geometry}
\begin{figure}[ht]
\centering
\includegraphics[width=\textwidth]{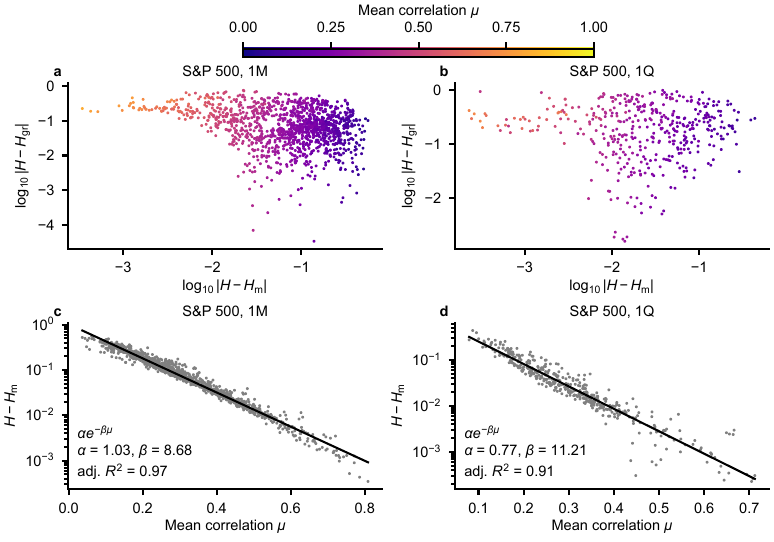}
\caption{\textbf{The eigen-entropy phase space and its scaling with the mean correlation.}
S\&P~500 positions at 1M (\textbf{a}) and 1Q (\textbf{b}) coloured by mean correlation $\mu$ on a
common scale. Panels \textbf{c} and \textbf{d} show $H-\Hm$ against $\mu$ at the respective scales.
Black lines show the log-linear fits, with adjusted $R^2$ calculated on the logarithmic scale.
Axis ranges differ between panels.}
\label{fig:phase-space}
\end{figure}

The 1299 monthly and 430 quarterly epochs trace a gradient in mean correlation
(Fig.~\ref{fig:phase-space}a,b). At both scales the most strongly synchronised epochs lie towards the
left of the plane, where $H$ approaches $\Hm$. Mean correlation generally falls as the gap widens.

The horizontal ordering follows the scaling reported by Chakraborti et al.~\cite{chakraborti2021}.
Fitting $H-\Hm=\alpha\exp(-\beta\mu)$ gives $\alpha=1.03$ and $\beta=8.68$ at 1M, compared with
$\alpha=0.77$ and $\beta=11.21$ at 1Q (Fig.~\ref{fig:phase-space}c,d). The adjusted $R^2$ of the fit to
$\ln(H-\Hm)$ is 0.97 and 0.91, respectively. Thus the fitted horizontal displacement for a given increase
in $\mu$ is larger at 1Q, although the linear relation accounts for a smaller fraction of the variation in $u$.

Epochs at similar $u$ can differ considerably in $v$. As $H$ approaches $\Hgr$ from either side, $v$
decreases. The difference $H-\Hgr$ is non-positive in 30\% of monthly and 8\% of quarterly epochs.
Two positions at the same height may therefore correspond to entropy differences of opposite sign.

\begin{figure}[ht]
\centering
\includegraphics[width=\textwidth]{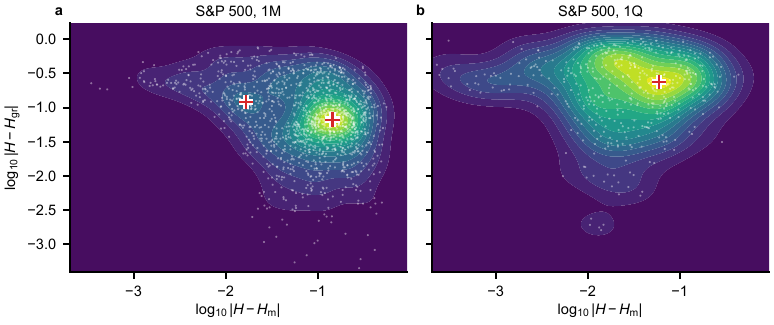}
\caption{\textbf{Density of epochs in the eigen-entropy plane.}
Gaussian kernel density estimates for the S\&P~500 panel at 1M (\textbf{a}) and 1Q (\textbf{b}).
White points mark epochs and red crosses mark local maxima above 10\% of the peak density.
Five monthly epochs fall below the displayed range of $v$.}
\label{fig:density}
\end{figure}

At the bandwidth used here the density estimate has two local maxima at 1M and one at 1Q
(Fig.~\ref{fig:density}). The observed points show no clear gap between the more densely occupied regions
at this resolution. The number of maxima depends on smoothing. Fitting mixtures directly to the plane
gives minimum BIC at six components at 1M and three at 1Q. The smallest counts within ten BIC units of
the minimum are three and two (Supplementary Fig.~\ref{fig:bic}). These counts describe density in the
plane and need not agree with the number of states in feature space.

\subsection{Statistical organisation of market states}\label{sec:coarse-graining}
\begin{figure}[ht]
\centering
\includegraphics[width=\textwidth]{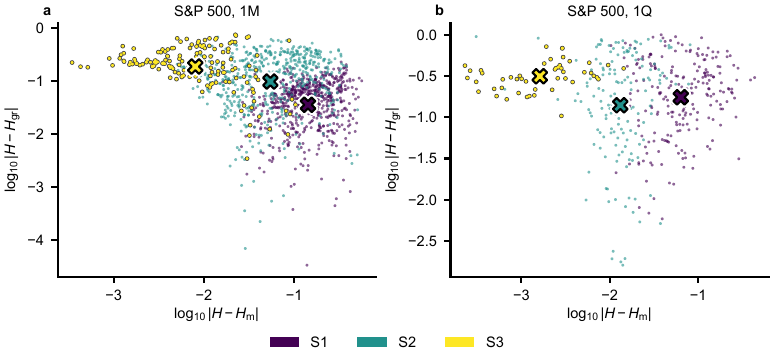}
\caption{\textbf{Three market states in the phase space.}
S\&P~500 epochs at 1M (\textbf{a}) and 1Q (\textbf{b}) coloured by state. A Gaussian mixture with three components
groups the principal components (95\% of the variance) of the twelve standardised features of each epoch. States are numbered S1 to S3 by mean correlation $\mu$, and crosses mark the state means in the plane.}
\label{fig:states}
\end{figure}

The three populations overlap, but their centres shift towards smaller $u$ with increasing state rank
(Fig.~\ref{fig:states}). Mean $u$ in S1, S2 and S3 is $-0.85$, $-1.26$ and $-2.10$ at 1M and $-1.20$,
$-1.88$ and $-2.79$ at 1Q. At 1M the centre of S2 lies between those of S1 and S3 along both axes.
At 1Q its mean $v$ lies slightly below that of S1. Ranking by $\mu$ fixes the order of the state means
in correlation, leaving these spatial relationships to be determined from the data.

The first principal component accounts for 52\% of feature variance at 1M and 53\% at 1Q. Its Pearson
correlation with $\mu$ is 0.95 and 0.93, respectively. At both resolutions communication efficiency
and network entropy have coefficients of the same sign as $\mu$, while Forman--Ricci curvature has
the opposite sign (Supplementary Tables~\ref{tab:pca-1M} and~\ref{tab:pca-1Q}).

Several features respond to the same change in correlations. Increasing a pairwise correlation shortens
the corresponding distance and can add an edge to the network. Shorter paths increase communication
efficiency, whose monthly Spearman correlation with $\mu$ is 0.97. The corresponding monthly values are 0.96 for $\Hm$, $-0.93$ for
Forman--Ricci curvature and 0.92 for network entropy. These associations help explain how measures
with different definitions contribute to a common direction of variation.

The mixture fitted to $\mu$ alone gives the same label as the twelve features in 926 of 1299 monthly
epochs (71\%) and 371 of 430 quarterly epochs (86\%). Agreement is higher at 1Q even though the scaling
fit has a lower adjusted $R^2$. One comparison concerns discrete assignments and the other a continuous
coordinate. The close correspondence with $\mu$ accords with earlier work on US correlation
matrices~\cite{pharasi2020,heckens2020}. Supplementary Figs.~\ref{fig:states_grid-SP500-1M}
to~\ref{fig:states_grid-AI-1Q} show the alternative classifications.

\subsection{Financial characterisation of market states}\label{sec:profile}
S3 occupies similar fractions of the sample at the two resolutions, with 153 of 1299 monthly epochs
(11.8\%) and 50 of 430 quarterly epochs (11.6\%). The share of S1 increases from 47\% to 52\%
(Table~\ref{tab:profile}).

At 1M the mean correlations of S1, S2 and S3 are 0.22, 0.35 and 0.55. Mean GARCH volatility and Markowitz risk rise across the three states at both scales.

A simple portfolio illustrates why synchronisation matters for diversification. Suppose all $N$ stocks have
the same return variance $\sigma^2$ and each has weight $1/N$. Summing the diagonal and off-diagonal terms
of the portfolio variance~\cite{markowitz1952} gives
\begin{equation}
 \sigma_p^2=\frac{N\sigma^2+N(N-1)\sigma^2\mu}{N^2}
 =\sigma^2\left[\frac{1}{N}+\left(1-\frac{1}{N}\right)\mu\right].
\end{equation}
At fixed positive $\mu$, the contribution of the individual variances declines as $N$ grows, while the
covariance contribution approaches $\sigma^2\mu$. A rise in synchronisation can therefore reduce the benefit
of diversification even when individual volatilities remain unchanged. The empirical minimum-variance
portfolios allow both volatility and weight to vary across stocks.

At both scales only S3 has a negative mean panel index return. This association with losses is empirical,
since correlation alone leaves the direction of returns open. Mean VIX also increases from S1 to S3,
from 15.9 to 34.0 at 1M and from 16.1 to 31.2 at 1Q.

\begin{table}[ht]
\caption{States of the S\&P~500 panel under the principal classification: number of epochs and mean of each measure. The VIX is the close on the last trading day of the epoch.}\label{tab:profile}
\begin{tabular*}{\textwidth}{@{\extracolsep\fill}llrrrrrrrr}
\toprule
Scale & State & Epochs & $\mu$ & $H_\mathrm{m}$ & $H_\mathrm{gr}$ & \hd{GARCH\\volatility} & \hd{Markowitz\\risk} & \hd{Index\\return} & VIX \\
\midrule
1M & S1 & 613 & 0.22 & 5.55 & 5.71 & 0.0193 & 0.0008 & 0.0031 & 15.9 \\
1M & S2 & 533 & 0.35 & 5.65 & 5.57 & 0.0242 & 0.0022 & 0.0023 & 19.9 \\
1M & S3 & 153 & 0.55 & 5.76 & 5.52 & 0.0410 & 0.0071 & $-$0.0037 & 34.0 \\
1Q & S1 & 224 & 0.23 & 5.61 & 5.44 & 0.0327 & 0.0029 & 0.0092 & 16.1 \\
1Q & S2 & 156 & 0.35 & 5.72 & 5.46 & 0.0416 & 0.0044 & 0.0054 & 20.3 \\
1Q & S3 & 50 & 0.56 & 5.80 & 5.46 & 0.0574 & 0.0099 & $-$0.0022 & 31.2 \\
\bottomrule
\end{tabular*}
\end{table}

\subsection{Market states and external measures of financial stress}\label{sec:validation}
\begin{figure}[ht]
\centering
\includegraphics[width=\textwidth]{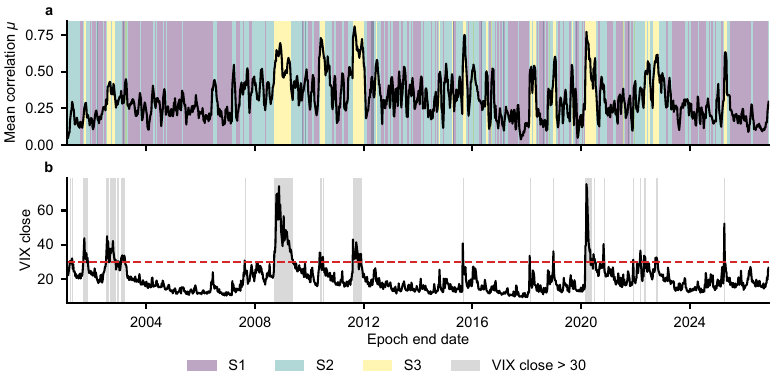}
\caption{\textbf{States of the S\&P~500 over time.}
\textbf{a}, Mean correlation $\mu$ of each 1M epoch at its last trading day, with the background coloured by state. \textbf{b}, Closing value of the VIX on the last trading day of each epoch with the threshold of 30 (dashed line).
Grey bands mark the stress epochs used in Table~\ref{tab:f1}.}
\label{fig:timeline}
\end{figure}

Sustained monthly visits to S3 coincide with high VIX readings in 2008--09, 2011 and 2020
(Fig.~\ref{fig:timeline}). Each label summarises a window of returns, whereas the VIX criterion refers
to its last day. Of 123 monthly stress epochs, 89 fall in S3 and account for 58\% of its 153 epochs. At 1Q the overlap is 24 of 40 stress epochs and 24 of 50 S3 epochs.

The monthly F1 is 0.645 for the twelve features and 0.453 for the mixture fitted to $\mu$ alone
(Table~\ref{tab:f1}). The paired difference is 0.192 (95\% interval 0.102 to 0.304).
At 1Q it falls to 0.016 ($-0.008$ to 0.054). Changing the initialisation of the three-component
mixture has little effect on F1, although the algorithms differ (Supplementary Note~1 and
Supplementary Tables~\ref{tab:f1-all-1M} and~\ref{tab:f1-all-1Q}).

With yearly refits from 2018 onwards, F1 is 0.511 against 0.485 at 1M and 0.455 against 0.519 at 1Q.
The paired intervals span zero at both scales (Supplementary Table~\ref{tab:oos}). Only 29 monthly
and 12 quarterly test epochs meet the stress criterion. Evaluating the original full-sample fits on
the same 448 monthly test epochs gives 0.511 and 0.487. Thus the smaller monthly difference also
appears when the evaluation period changes and the fits remain fixed.

\begin{table}[ht]
\caption{Agreement of S3 with the stress epochs of the S\&P~500 panel (VIX close above 30 on the last trading day of the epoch). Precision, recall and the first F1 column refer to the twelve features. The next column gives F1 for the mixture fitted to $\mu$ alone. The last column refers to the twelve features with yearly refits on earlier epochs from 2018 onwards, pooled over test years (Supplementary Table~\ref{tab:oos}).}\label{tab:f1}
\begin{tabular*}{\textwidth}{@{\extracolsep\fill}lrrrrrr}
\toprule
Scale & \hd{Stress\\epochs} & Precision & Recall & F1 (features) & F1 ($\mu$) & \hd{F1 out of\\sample} \\
\midrule
1M & 123 & 0.582 & 0.724 & 0.645 & 0.453 & 0.511 \\
1Q & 40 & 0.480 & 0.600 & 0.533 & 0.517 & 0.455 \\
\bottomrule
\end{tabular*}
\end{table}

\subsection{A continuous representation of market synchronisation}\label{sec:risk-score}
\begin{figure}[ht]
\centering
\includegraphics[width=\textwidth]{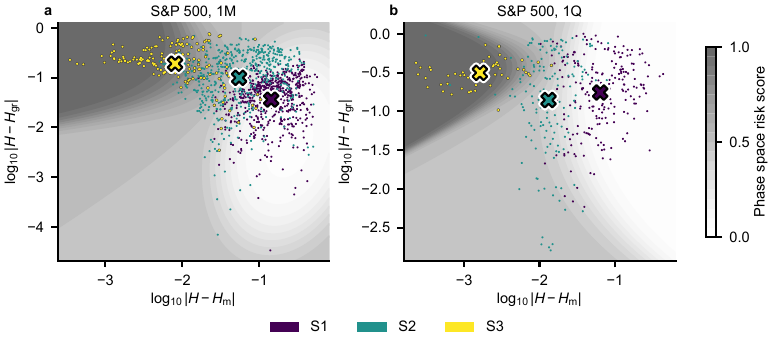}
\caption{\textbf{A risk score from the position in the phase space.}
Expected normalised state rank for the S\&P~500 panel at 1M (\textbf{a}) and 1Q (\textbf{b}), estimated
from one Gaussian density per state with observed occupancies as prior weights. Points denote epochs
coloured by fitted state and crosses mark state means. The score is not a calibrated crisis probability.}
\label{fig:risk-score}
\end{figure}

At both scales the phase-space risk score rises towards the strongly synchronised end of the plane
(Fig.~\ref{fig:risk-score}). An intermediate score can reflect uncertainty about the state. For example,
equal probabilities of S1 and S3 give a score of one half for any probability of S2.

The score tracks mean correlation more closely than the financial risk measures (Table~\ref{tab:risk-score}).
Its Spearman correlation with $\mu$ is 0.901 at 1M and 0.959 at 1Q, compared with 0.450 and 0.444
with the VIX. The corresponding correlations with Markowitz risk are 0.789 and 0.820. Supplementary Figs.~\ref{fig:risk_score_scatter_k2-SP500-1M}
to~\ref{fig:risk_score_scatter_k4-AI-1Q} show the individual observations.

At 1M, including past VIX values improves the fit of the score given its own history. We find no
comparable evidence in the opposite direction. At 1Q the result depends on which epoch starts the
sequence of disjoint windows (Supplementary Note~1 and Supplementary Table~\ref{tab:granger}).

\begin{table}[ht]
\caption{Spearman correlation of the phase-space risk score at $k=3$ with mean correlation $\mu$, Markowitz risk, GARCH volatility and, for the S\&P~500 panel, the VIX close on the last trading day of the epoch.}\label{tab:risk-score}
\begin{tabular*}{\textwidth}{@{\extracolsep\fill}llrrrrr}
\toprule
Scale & Market & Epochs & $\mu$ & Markowitz risk & GARCH volatility & VIX \\
\midrule
1M & S\&P 500 & 1299 & 0.901 & 0.789 & 0.459 & 0.450 \\
1M & AI basket & 291 & 0.749 & 0.699 & 0.565 &  \\
1Q & S\&P 500 & 430 & 0.959 & 0.820 & 0.470 & 0.444 \\
1Q & AI basket & 94 & 0.544 & 0.684 & 0.660 &  \\
\bottomrule
\end{tabular*}
\end{table}

\section{Dynamics of collective market behaviour}\label{sec:dynamics}

A few long visits and many short ones can give the same occupancy. We distinguish these histories
by following the sequence of S\&P~500 states and comparing its transitions and residence times with
those of the mixture fitted to $\mu$ alone.

\subsection{Temporal evolution of market states}\label{sec:chronology}
The market spends most time in S1 but visits S2 most often. At 1M the 613 epochs in S1 form 85 runs,
the 533 in S2 form 111 runs and the 153 in S3 form 27 runs (Fig.~\ref{fig:timeline}a). At 1Q the
respective counts are 30, 35 and nine visits.

The three longest monthly visits to S3 account for 69 of its 153 epochs. The longest comprises 30 epochs
ending between 17 September 2008 and 16 April 2009. Two further runs contribute 20 epochs in 2011 and
19 in 2020. Individual events can therefore account for a substantial share of the observed persistence.

At 1M the absolute Spearman correlations of membership indicators with epoch order are at most 0.008.
At 1Q membership of S1 increases over time ($\rho=0.19$) and membership of S2 decreases ($\rho=-0.24$).
Several alternative classifications separate early and late periods more sharply, tracking changes in
the features (Supplementary Note~1). The monthly HMM at $k=3$ is one example (Supplementary
Figs.~\ref{fig:states_timeline-SP500-1M} and~\ref{fig:states_timeline-SP500-1Q}).
The survivor panel limits our ability to attribute these changes
to the market as a whole.

\subsection{Transition structure of market states}\label{sec:transitions}
\begin{figure}[ht]
\centering
\includegraphics[width=\textwidth]{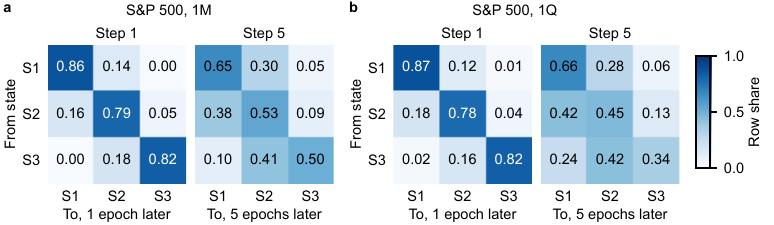}
\caption{\textbf{Transitions between the states.}
Share of the S\&P~500 epochs in each state (rows) that are followed by an epoch in each state (columns) one epoch
later (step 1) and five epochs later (step 5), at 1M (\textbf{a}) and 1Q (\textbf{b}). At step 1 neighbouring
epochs share 17 of 22 returns at 1M and 51 of 66 at 1Q. At step 5 they share none.}
\label{fig:transitions}
\end{figure}

At both resolutions the diagonal entry is the largest in each row of the one-step transition matrix
(Fig.~\ref{fig:transitions}). For S1, S2 and S3 the probabilities of a matching label at the next epoch
are 0.86, 0.79 and 0.82 at 1M and 0.87, 0.78 and 0.82 at 1Q.

Of 222 monthly changes, 220 (99.1\%) occur between neighbouring states. Both exceptions take the market
from S1 to S3. None of the 153 monthly epochs in S3 is immediately followed by S1. At 1Q, 70 of 73 changes
(95.9\%) occur between neighbours. Two changes take the market from S1 to S3 and one from S3 to S1.
The concentration of transitions near the diagonal resembles that reported for states identified from
correlation matrices~\cite{pharasi2018,pharasi2019} and from matrices averaged over business
sectors~\cite{martinezramos2024}. Here the states come from a set of features that includes the mean
correlation itself.

At step 5 the matching probabilities fall to 0.65, 0.53 and 0.50 at 1M and to 0.66, 0.45 and 0.34 at
1Q. The largest change occurs in quarterly S3. Of 50 pairs starting there, 21 end in S2, 17 in S3 and
12 in S1. The two windows no longer overlap, but the market also has more time to change state.
These frequencies cannot separate the two effects. They describe pairs of observations without assuming
that the state sequence follows a first-order Markov process.

\subsection{Persistence and residence-time distributions}\label{sec:residence}
Let $N_i$ be the number of epochs in state $i$, $R_i$ its number of runs and $\overline D_i$ the mean
duration of those runs. Each of the $N_i$ epochs contributes one shift $\Delta$ to the sum of the durations.
With the convention of Section~\ref{sec:methods-dynamics},
\begin{equation}
 \overline D_i=\frac{N_i\Delta}{R_i},\qquad
 \pi_i=\frac{R_i\overline D_i}{T\Delta}.
 \label{eq:occupancy-runs}
\end{equation}
The identity explains how S2 can be visited more often than S1 while occupying fewer epochs. A monthly
visit to S2 lasts on average 24 trading days, compared with 36 in S1 and 28 in S3. At 1Q the corresponding
means are 67 days in S2, 112 in S1 and 83 in S3.

\begin{figure}[ht]
\centering
\includegraphics[width=\textwidth]{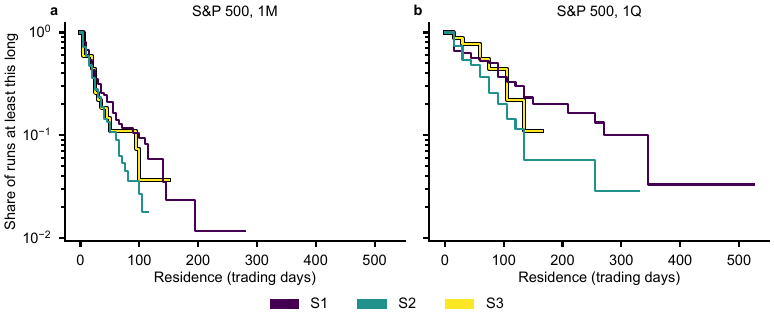}
\caption{\textbf{Residence times in the states.}
Share of the runs of consecutive S\&P~500 epochs in each state that last at least a given number of trading days, at
1M (\textbf{a}) and 1Q (\textbf{b}). A run of $n$ epochs lasts $n$ times the shift (5 or 15 trading days), so both
scales share one axis.}
\label{fig:residence}
\end{figure}

The shortest median residence also occurs in S2 at both scales (Fig.~\ref{fig:residence}). At 1M the
medians are 20, 15 and 20 trading days in S1, S2 and S3, respectively. S1 and S3 thus have the same median
despite their very different occupancies. Their longest runs differ substantially, reaching 280 days in S1
and 150 in S3, compared with 115 in S2. At 1Q the medians are 82.5, 45 and 75 days and the maxima are 525,
330 and 165 days. In each case the mean exceeds the median, reflecting the contribution of long visits.

Only nine visits contribute to the quarterly S3 survival curve. Each accounts for one ninth of the
empirical fraction at every duration it reaches. The curves also depend on the classification procedure.
The HMM uses temporal order in fitting the states, whereas the Gaussian mixture does not
(Supplementary Figs.~\ref{fig:states_residence_k2-SP500-1M} to~\ref{fig:states_residence_k4-AI-1Q}).

\subsection{Dependence on temporal resolution}\label{sec:scales}
Adjacent labels agree in 1076 of 1298 monthly pairs (82.9\%) and 356 of 429 quarterly pairs (83.0\%).
This similarity occurs at the same fractional overlap. Five shifts apart, 58.4\% of monthly and 54.4\%
of quarterly pairs have matching endpoints.

Measured in epochs, median visits to S1, S2 and S3 last 4, 3 and 4 observations at 1M and 5.5, 3 and 5
at 1Q. The entire increase in median S2 residence from 15 to 45 trading days follows from tripling the
shift. For S1 and S3 the number of consecutive observations also increases.

\subsection{Dynamics under coarse-graining by mean correlation}\label{sec:mu-bins}
At 1M the two classifications disagree on 373 of 1299 individual epochs, yet their numbers of state changes
differ by only three. To understand this contrast we compare the order and duration of visits on the same
dates (Supplementary Table~\ref{tab:benchmark-dynamics} and Supplementary Fig.~\ref{fig:benchmark}). The mixture fitted to $\mu$ alone assigns
710, 425 and 164 monthly epochs to S1, S2 and S3, compared with 613, 533 and 153 for the twelve features.
Differences in occupancy can therefore contribute to differences in persistence.

At 1M adjacent persistence is 82.9\% for the twelve features and 83.1\% for the mixture fitted to $\mu$
alone. The difference, taking the twelve features first, is $-0.2$ percentage points (paired 95\% interval
$-3.6$ to 2.9). At step 5 the corresponding proportions are 58.4\% and 57.3\%, a difference of 1.2 points
($-4.5$ to 6.8). At 1Q the mixture fitted to $\mu$ alone is more persistent at both lags. Adjacent persistence
is 83.0\% against 87.6\%, a difference of $-4.7$ points ($-7.9$ to $-1.2$). At step 5 the proportions are
54.4\% and 60.2\%, a difference of $-5.9$ points ($-13.7$ to 1.2). Only the quarterly step-1 interval excludes
zero. Differences use the unrounded proportions and the intervals hold both sets of labels fixed.

For S3 the direction of the difference changes with scale. At step 5 the probability of returning to or
remaining in S3 is 0.50 against 0.42 at 1M and 0.34 against 0.37 at 1Q. All four intervals for differences
in S3 persistence across the two lags and scales include zero. Both classifications rarely move between S1
and S3 in adjacent epochs. The twelve features give two such changes and the mixture fitted to $\mu$ alone
gives three in 1298 monthly pairs. The counts are three and one in 429 quarterly pairs. At step 5 opposite
extremes occur at the ends of 44 and 79 of 1294 monthly pairs and 25 and nine of 425 quarterly pairs.

The distinction between agreement on individual epochs and agreement on visits is particularly clear for S2.
At 1M both classifications give a median visit of 15 trading days. At 1Q the classifications agree on 86\%
of all epochs, yet the twelve features assign 156 epochs to S2 in 35 runs with a median of 45 days, while
the mixture fitted to $\mu$ alone assigns 183 epochs to S2 in 26 runs with a median of 82.5 days.

The two fits therefore agree more closely on the frequency of adjacent extreme moves than on the
duration of individual visits. The paired intervals describe sampling variation conditional on the
classifications and cannot establish equivalence between them.

\section{Collective behaviour in different market conditions}\label{sec:conditions}

A long decline contributes many epochs to a pooled state share but only one episode to the count of
crises reaching that state. We compare both quantities using the retrospective chronology of the S\&P~500
index (Section~\ref{sec:methods-conditions}). The same chronology distinguishes conditions during the
preceding rise and subsequent recovery. This extends the comparison of selected market events in
earlier studies~\cite{pharasi2018,chakraborti2021} to the intervals separating them.
Supplementary Figs.~\ref{fig:trajectories_shares_k2-SP500-1M} to~\ref{fig:trajectories_shares_k4-AI-1Q}
show how the state shares vary across algorithms and state counts.

\subsection{Market configurations under normal conditions}\label{sec:normal}
\begin{figure}[ht]
\centering
\includegraphics[width=\textwidth]{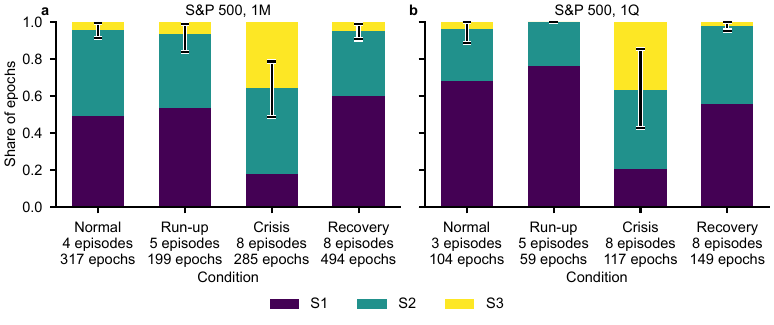}
\caption{\textbf{State shares by market condition.}
State frequencies within each condition for the S\&P~500 panel at 1M (\textbf{a}) and 1Q (\textbf{b}).
A single crisis day suffices for a crisis label. Error bars give 95\% circular block bootstrap intervals
for the S3 share. Four monthly epochs and one quarterly epoch lack a condition label and are omitted.}
\label{fig:shares}
\end{figure}

Of 317 normal monthly epochs, 155 lie in S1 and 148 in S2 (Fig.~\ref{fig:shares}). Only 14 lie in S3
(4.4\%, 95\% interval 0.6\% to 8.8\%). At 1Q the balance shifts towards S1, which accounts for 71 of
104 epochs, compared with 29 in S2 and four in S3.

The period from April 2013 to September 2017 contributes 226 of the 317 normal monthly epochs and all
14 normal epochs in S3. S2 accounts for 129 of these 226 epochs. In contrast, 64 of
69 normal epochs from July 2025 to November 2026 lie in S1.

\subsection{Collective behaviour during pre-crisis run-ups}\label{sec:bubbles}
Across the five qualifying run-ups, S1 accounts for 106 of 199 monthly epochs (53.3\%) and 45 of
59 quarterly epochs (76.3\%). S3 accounts for 13 monthly epochs (6.5\%, 95\% interval 1.0\% to 16.1\%)
and no quarterly epochs. As in normal periods, the panel spends most of the time in S1 or S2.

Ten of the 13 monthly S3 epochs precede the 2018 decline. The remaining three comprise one before COVID
and two before the 2022 decline. The balance between the lower states also differs across episodes.
Before the Lehman collapse, 14 of 16 run-up epochs lie in S2, whereas 31 of 48 before the 2022 decline
lie in S1. The index can therefore rise substantially across a range of collective configurations.

\subsection{Collective synchronisation during financial crises}\label{sec:crises}
The share of S3 increases from normal to crisis periods by 31.4 percentage points at 1M and 32.9 points
at 1Q. It accounts for 102 of 285 monthly crisis epochs (35.8\%, 95\% interval 21.4\% to 51.2\%) and
43 of 117 quarterly crisis epochs (36.8\%, 14.5\% to 57.3\%). S2 nevertheless remains the most frequent
state during crises, with 132 monthly and 50 quarterly epochs.

A different question concerns the historical setting of a visit to S3. Of the 153 monthly epochs in S3,
102 (66.7\%) fall in a crisis. At 1Q the fraction rises to 43 of 50 (86.0\%). Writing $\mathcal C$ for a crisis epoch, Bayes' rule gives
\begin{equation}
 P(\mathcal C\mid\mathrm{S3})=P(\mathrm{S3}\mid\mathcal C)\frac{P(\mathcal C)}{P(\mathrm{S3})}.
\end{equation}
The share of all epochs classified as crises rises from 285 of 1299 to 117 of 430. A longer window
can intersect a decline even when most of its returns lie outside it. The change in $P(\mathcal C\mid\mathrm{S3})$ therefore reflects the dating rule as well as the sequence of states.

All eight crises reach S3 at 1M, and five end in it (Table~\ref{tab:episodes-monthly}). The observed part
of the dot-com decline spends 16 of 89 epochs in S3, compared with eight of nine for COVID. At 1Q six crises
reach S3. The exceptions are the dot-com decline and the 2018 decline. All six quarterly COVID epochs lie
in S3 (Supplementary Note~5). These six windows overlap and refer to a single short shock.

\begin{table}[ht]
\caption{Monthly S\&P~500 crisis and recovery episodes. The second column gives the number of crisis epochs in S3 over all epochs of the crisis. The last three columns give the state of the first and last assigned epochs of the crisis and of the last assigned epoch of the recovery. The dot-com decline began before the panel. For the interrupted Lehman recovery this is the last epoch of its final segment.}\label{tab:episodes-monthly}
\centering
\begin{tabular*}{\linewidth}{@{\extracolsep{\fill}}lrrrrr@{}}
\toprule
Crisis & \hd{Epochs\\in S3} & \hd{Share\\(\%)} & \hd{Crisis\\start} & \hd{Crisis\\end} & \hd{Recovery\\end}\\
\midrule
Dot-com decline & 16/89 & 18.0 & S2 & S2 & S1\\
Lehman collapse & 28/75 & 37.3 & S1 & S3 & S1\\
Flash crash & 9/14 & 64.3 & S1 & S2 & S1\\
US downgrade & 12/26 & 46.2 & S1 & S3 & S1\\
2018 decline & 6/18 & 33.3 & S1 & S3 & S1\\
COVID & 8/9 & 88.9 & S1 & S3 & S1\\
2022 decline & 18/43 & 41.9 & S2 & S2 & S1\\
Tariff shock & 5/11 & 45.5 & S1 & S3 & S1\\
\bottomrule
\end{tabular*}
\end{table}

Within uninterrupted crises, 50 of 66 monthly pairs starting in S3 also end there five shifts later
(75.8\%), compared with 76 of 153 (49.7\%) across the full sample. Requiring five more shifts within
the same crisis favours long episodes and excludes starts near the end of a decline. At 1Q only 14
pairs qualify (Supplementary Note~5).

The mixture fitted to $\mu$ alone assigns 89 of 285 monthly crisis epochs to S3. The difference from
the twelve features is 4.6 percentage points in favour of the latter (paired 95\% interval $-4.6$ to 15.2).
The only monthly crisis missed by the simpler classification is the dot-com decline, which began before
the panel. Omitting it reverses the difference to $-1.5$ points. Omitting any other crisis leaves it
between 4.1 and 6.9 points (Supplementary Table~\ref{tab:benchmark-conditions}). At 1Q the twelve features assign 43 of 117 crisis epochs to S3, against 40 for the mixture fitted
to $\mu$ alone. Two crises fall within the same recovery, further limiting the number of distinct
histories underlying these comparisons.

\subsection{Post-crisis recovery and the return to lower synchronisation}\label{sec:recovery}
During recoveries S1 accounts for 297 of 494 monthly and 83 of 149 quarterly epochs. S3 accounts for
24 and three, respectively. Under the principal classification the recoveries from the Lehman collapse,
the US downgrade and COVID begin in S3 at 1M. The remaining five begin in S2. All eight end in S1.
The endpoint is the last assigned window and can differ from the date the index regained its peak.

The mixture fitted to $\mu$ alone visits S1 in every monthly recovery but ends the dot-com recovery in
S2. At 1Q four recoveries end in S1 under the principal classification and five under the mixture fitted
to $\mu$ alone (Supplementary Note~5).

The flash crash and US downgrade interrupt the Lehman recovery, dividing it into segments of 53, 22 and
54 monthly epochs. Both nested crises reach S3 while the index remains below its pre-Lehman peak.

\subsection{Comparative trajectories through the eigen-entropy phase space}\label{sec:paths}
\begin{figure}[ht]
\centering
\includegraphics[width=\textwidth]{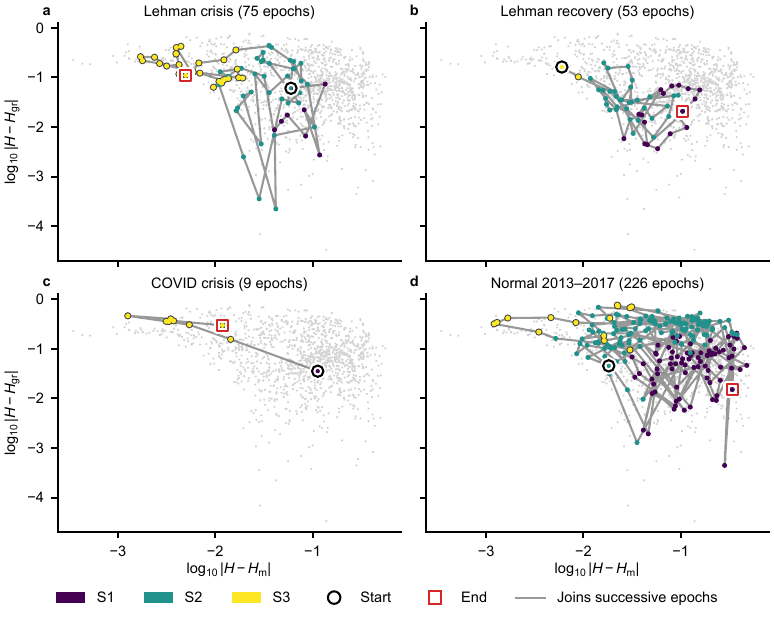}
\caption{\textbf{Paths of the S\&P~500 through the phase space.}
Coloured points show the states of 1M epochs in four episodes against all epochs in grey. The episodes are the Lehman collapse (\textbf{a}, epochs ending October 2007 to April 2009), the recovery after it up to the 2010 flash crash
(\textbf{b}, April 2009 to April 2010), the COVID decline (\textbf{c}, February to April 2020) and the longest normal
run (\textbf{d}, April 2013 to September 2017). Circles mark the first epoch and squares the last.
Lines join successive epochs without indicating positions between observations.}
\label{fig:paths}
\end{figure}

Figure~\ref{fig:paths} follows four monthly paths through the same plane. During the Lehman collapse the market starts in S1 and ends in S3, moving towards smaller $u$ as the entropy of the full matrix approaches
that of the market mode. Of the 75 epochs, eight lie in S1, 39 in S2 and 28 in S3. The path changes state
four times. The first segment of the ensuing recovery starts in S3 and ends in S1, with ten changes of state
in 53 epochs. The return towards lower synchronisation involves repeated changes of configuration.

The COVID path crosses the plane much more abruptly. The first crisis epoch lies in S1 and the next eight
in S3. The transition into the epoch ending 27 February 2020 accounts for one of the two monthly changes
from S1 directly to S3 in the entire sample (Section~\ref{sec:transitions}). The other occurred during the
recovery from the dot-com decline, in the epoch ending 19 March 2003. In both cases the observations are
five trading days apart. They leave the intervening evolution unresolved.

The normal period of 2013--17 contains 53 changes of state in 226 epochs. Its path repeatedly visits
S1 and S2 with occasional excursions into S3. The same region of the plane can thus be reached during
a prolonged decline, a sudden shock or a period outside any qualifying drawdown.

\section{Collective behaviour within a financial subsystem: AI-related equities}\label{sec:subsystem}

\subsection{Collective organisation at the subsystem level}\label{sec:subsystem-motivation}
Correlation hierarchies reveal economically related groups~\cite{mantegna1999}, and the spectrum of
returns contains both common and sectoral modes~\cite{plerou2002}. We examine collective behaviour at
these different levels by asking how often a group of AI-related equities reaches its most synchronised
state at the same time as the wider market. We first compare the profiles and dynamics of states fitted
to each panel, then examine when their visits to S3 coincide.

\subsection{The AI equity subsystem and comparative framework}\label{sec:subsystem-universe}
The basket spans several industries. Only 36 of its 100 stocks belong to our panel of 347 S\&P~500
equities (Supplementary Table~\ref{tab:ai-basket}). The two panels therefore share some returns and
their measurements are dependent. Industry membership only approximates exposure to AI, and without a control matched by size or industry we cannot attribute differences between the panels to that exposure.

We fit each panel over its full history and then restrict the S\&P~500 sequence to windows matching both
boundaries of the AI epochs. The 291 shared monthly and 94 shared quarterly epochs cover 2021 to 2026.
Both panels use conditions dated from the S\&P~500 index. We compare $\mu$ and state ranks because
the entropy bound depends on panel size and state boundaries depend on the fitted sample. S3 can therefore correspond to different correlation levels in the two panels, and the broad-market boundaries also reflect the period before 2021.

\subsection{Statistical organisation and dynamics of AI-related equities}\label{sec:subsystem-evolution}
At 1M mean correlation in the AI basket rises from 0.279 in S1 to 0.324 in S2 and 0.549 in S3.
Mean GARCH volatility and Markowitz risk increase in the same order at both scales. At 1Q, however,
S1 and S2 have similar mean correlations (0.278 and 0.286). Mean panel index returns are negative
only in S3 at 1M and positive in every state at 1Q (Supplementary Note~2).

\begin{figure}[ht]
\centering
\includegraphics[width=\textwidth]{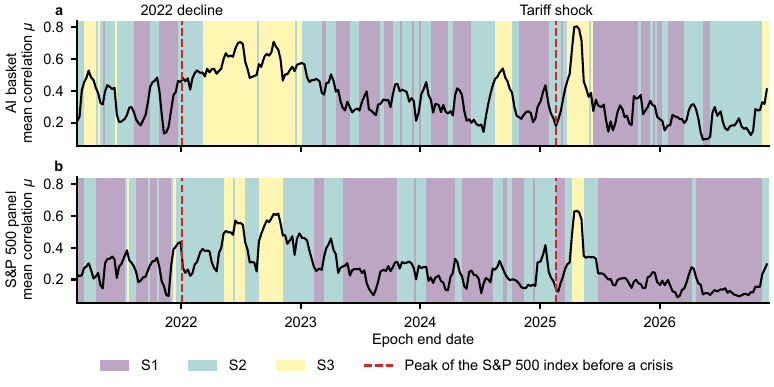}
\caption{\textbf{Mean correlation of the AI basket and the S\&P~500.}
$\mu$ of the AI basket (\textbf{a}) and the S\&P~500 (\textbf{b}) for each 1M epoch they share, at its last
trading day (February 2021 to November 2026), over a background coloured by each panel's own states (Gaussian
mixture, $k = 3$). Dashed lines mark the S\&P~500 index peaks before the 2022 decline (3 January 2022)
and the tariff shock (19 February 2025).}
\label{fig:subsystem-timeline}
\end{figure}

Both panels reach their highest monthly $\mu$ in the epoch ending 23 April 2025 during the tariff shock
(Fig.~\ref{fig:subsystem-timeline}). Over the shared epochs, mean $\mu$ is 0.360 for the AI basket
against 0.270 for the S\&P~500 panel at 1M and 0.346 against 0.265 at 1Q. The basket has the higher
average in each condition, although its $\mu$ falls below that of the S\&P~500 panel in 34 of 291 monthly and 3 of 94
quarterly epochs. The monthly maxima are 0.81 and 0.63, respectively.

Neighbouring states account for 57 of 58 monthly changes and eight of ten quarterly changes in the
AI basket. Its ten monthly runs of S3 have a median duration of 20 trading days, the same median as
the S\&P~500 panel over this period.

The panels differ more at step 5. Of 64 monthly pairs starting in AI S3, 42 end there, compared with
9 of 25 for the S\&P~500 panel. Long runs contribute many starts to this comparison, which also allows
intervening changes. The quarterly counts are 15 of 24 and 3 of 12. Only two runs account for all
quarterly visits to AI S3.

\subsection{Localised and market-wide synchronisation}\label{sec:subsystem-sync}
Let $s^{\mathrm{AI}}_\tau$ and $s^{\mathrm{SP}}_\tau$ denote the AI and S\&P~500 states in shared epoch $\tau$. For the $T$
shared epochs at a given scale we define the joint frequencies
\begin{equation}
 \Pi_{ij}=\frac{1}{T}\sum_{\tau=1}^{T}
 \mathbf{1}\{s^{\mathrm{AI}}_\tau=i,\ s^{\mathrm{SP}}_\tau=j\},\qquad i,j\in\{1,2,3\}.
\end{equation}
For visits to S3 by the AI basket (AI) and the S\&P~500 panel (SP), the conditional frequencies are
\begin{equation}
 P(\mathrm{AI}\mid\mathrm{SP})=\frac{\Pi_{33}}{\sum_i \Pi_{i3}},\qquad
 P(\mathrm{SP}\mid\mathrm{AI})=\frac{\Pi_{33}}{\sum_j \Pi_{3j}} .
\end{equation}
They count the same joint visits against different marginal totals. Their asymmetry gives no direction
of influence.

\begin{table}[ht]
\centering
\caption{Joint counts of AI and S\&P~500 states on shared epochs. Rows give the AI state and columns the
S\&P~500 state. Each entry in the $3\times3$ array is $T\,\Pi_{ij}$. Totals include epochs without a
condition label.}\label{tab:joint-states}
\begin{tabular*}{0.82\textwidth}{@{\extracolsep{\fill}}llrrrr@{}}
\toprule
Scale & AI state & S1 & S2 & S3 & Total\\
\midrule
1M & S1 & 78 & 25 & 1 & 104\\
   & S2 & 78 & 41 & 1 & 120\\
   & S3 & 4 & 40 & 23 & 67\\
   & Total & 160 & 106 & 25 & 291\\
\midrule
1Q & S1 & 46 & 1 & 0 & 47\\
   & S2 & 23 & 0 & 0 & 23\\
   & S3 & 2 & 10 & 12 & 24\\
   & Total & 71 & 11 & 12 & 94\\
\bottomrule
\end{tabular*}
\end{table}

The basket occupies S3 in 23 of 25 monthly and all 12 quarterly S\&P~500 S3 epochs
(Table~\ref{tab:joint-states}). Conversely, the wider panel occupies S3 in 23 of 67 monthly and
12 of 24 quarterly AI S3 epochs. We call the remaining AI S3 epochs localised synchronisation.
In 40 of these 44 monthly epochs the S\&P~500 panel is in S2.

All joint visits to S3 occur in crises (Supplementary Note~2). At 1M the AI basket occupies S3 in
41 of 54 crisis epochs against 23 for the S\&P~500 panel. The 2022 decline accounts for 16 of the 18
additional epochs, with 34 of 43 against 18 of 43. During the tariff shock the counts are seven and
five of 11. At 1Q the basket occupies S3 in 20 of 24 crisis epochs, against 12 for the wider panel. The entire
quarterly difference comes from the 2022 decline. During the tariff shock all four quarterly S3 epochs
in each panel coincide.

\begin{figure}[ht]
\centering
\includegraphics[width=\textwidth]{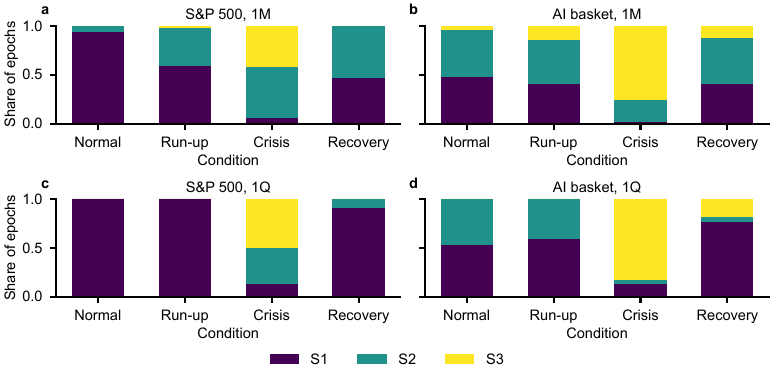}
\caption{\textbf{State shares of the AI basket and the S\&P~500 by market condition.}
Each panel gives the distribution of states within each condition for the shared epochs (Gaussian mixture,
$k = 3$): the S\&P~500 (\textbf{a}, \textbf{c}) and the AI basket (\textbf{b}, \textbf{d}) at 1M (\textbf{a},
\textbf{b}) and 1Q (\textbf{c}, \textbf{d}), 2021 to 2026. Conditions are dated on the S\&P~500 index, as in Fig.~\ref{fig:shares}.}
\label{fig:subsystem-shares}
\end{figure}

At 1M the AI basket occupies S3 in 3 of 73 normal, 14 of 93 run-up and 9 of 69 recovery epochs
(Fig.~\ref{fig:subsystem-shares}). All 14 run-up epochs in S3 are localised. Seven fall between March and June 2021 and seven in August and September 2024.
The panel index return over the final five trading days is positive in ten and negative in four. At 1Q none of the 27 run-up
epochs falls in AI S3.

\subsection{The role of mean correlation in the AI subsystem}\label{sec:subsystem-implications}
The first principal component correlates with $\mu$ at $r=0.94$ at both scales. The mixture fitted
to $\mu$ alone agrees with the principal classification on 157 of 291 monthly and 69 of 94 quarterly
epochs. It gives no adjacent moves between S1 and S3 (Supplementary Table~\ref{tab:benchmark-dynamics}).

At 1M the twelve features assign 67 epochs to S3 and the mixture fitted to $\mu$ alone assigns 24.
The former include 41 of 54 crisis epochs and the latter 23 of 54. Crises nevertheless account for a smaller fraction of the larger state, 41 of 67 epochs against 23 of 24. At 1Q both fits place 20 of 24 crisis
epochs in S3 (Supplementary Table~\ref{tab:benchmark-conditions}).

The AI score tracks $\mu$ less closely at 1Q ($\rho=0.544$) than at 1M ($\rho=0.749$). The quarterly
comparison warrants care given the similar mean correlations of S1 and S2 and the loss of the sign
of $H-\Hm$ in the horizontal coordinate. This difference in rank correlation alone cannot identify
which aspect of the quarterly fit accounts for the weaker association.

\subsection{A historical comparison with the dot-com era}\label{sec:subsystem-dotcom}
\begin{figure}[ht]
\centering
\includegraphics[width=\textwidth]{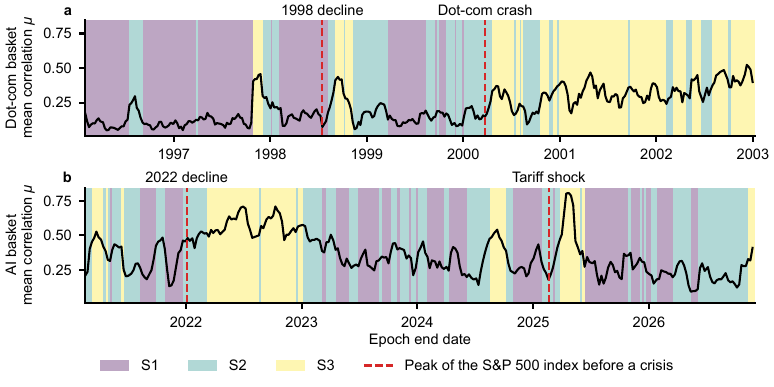}
\caption{\textbf{Mean correlation of the dot-com and AI baskets over their own states.}
$\mu$ of the dot-com basket (\textbf{a}, 1996 to 2002) and the AI basket (\textbf{b}, 2021 to 2026) for each
1M epoch at its last trading day, over a background coloured by each basket's own states (Gaussian mixture, $k = 3$).
Dashed lines mark the S\&P~500 index peaks preceding the declines. These occur on 17 July 1998 and
24 March 2000 in \textbf{a} and on 3 January 2022 and 19 February 2025 in \textbf{b}.}
\label{fig:bubbles}
\end{figure}

In the separately fitted dot-com basket, S3 accounts for 103 of 142 monthly crisis epochs, five of
97 run-up epochs and none of 92 normal epochs (Fig.~\ref{fig:bubbles}). All five run-up observations
precede the 1998 decline. None falls in the 49 run-up epochs immediately preceding the March 2000 peak. At 1Q neither basket reaches S3 during
a run-up (Supplementary Table~\ref{tab:bubbles}).

The contrast between crises and run-ups recurs within each era. Differences in industry screens,
survival and liquidity limit comparisons of correlation levels across eras, and the earlier sample
ends during an incomplete recovery (Supplementary Note~2). These patterns cannot establish whether
AI-related equities are in a speculative bubble.

\section{Discussion}\label{sec:discussion}

\subsection{Collective organisation and statistical coarse-graining}\label{sec:discussion-states}\label{sec:discussion-entropy}
The S\&P~500 panel returns to similar regions of the eigen-entropy plane during events as different
as the Lehman collapse and the COVID decline. In what sense does the market revisit a state? Clustering
correlation matrices groups epochs by the similarity of their correlation patterns~\cite{munnix2012}.
Here the classification retains selected features of returns and correlations. Different groups of stocks
can contribute to the same macroscopic configuration. The trajectories show when such configurations
recur without requiring the same stocks to drive each visit.

Chakraborti et al.~\cite{chakraborti2021} interpreted the separation of market events in this plane
in terms of order and disorder. The intervening epochs add an important qualification. Crises and
quieter periods can favour different regions even as the market frequently passes through positions
between them. The overlap of the state populations supports treating the labels as a coarse-graining
of continuously varying synchronisation. The density estimates alone cannot establish the existence
or absence of distinct physical phases.

The prominence of mean correlation has a spectral basis. Let
$\mathbf e=(1,\ldots,1)^\top/\sqrt N$ be the uniform unit vector. The variational characterisation of the largest eigenvalue gives
\begin{equation}
 \mathbf e^\top C\mathbf e
 = \frac{1}{N}\left(N+\sum_{i\ne j}C_{ij}\right)
 = 1+(N-1)\mu \leq \lambda_1 .
 \label{eq:discussion-rayleigh}
\end{equation}
A high mean correlation requires a large leading eigenvalue. Equality holds when the uniform direction
belongs to the leading eigenspace. The bound leaves open how evenly individual stocks participate in
the leading mode~\cite{plerou2002}. This distinction matters because the normalisation defining $\Hm$
cancels $\lambda_1$. The observed exponential scaling of $H-\Hm$ with $\mu$ is an empirical regularity
whose functional form does not follow from Eq.~\eqref{eq:discussion-rayleigh}.

The plane shows how far the market moves within a visit and where the populations overlap. Its
horizontal axis tracks changes in $\mu$ closely. Interpreting the vertical spread is more difficult
because $v$ discards the sign of the entropy difference and magnifies small changes in its magnitude
near zero. Both sampling variation and differences in the organisation of stocks could contribute.

\subsection{Persistence, transitions and market conditions}\label{sec:discussion-dynamics}\label{sec:discussion-conditions}
The mixture fitted to $\mu$ alone reproduces the predominance of neighbouring changes also observed
in studies of correlation matrices~\cite{pharasi2018}. A market moving gradually along the direction
of synchronisation will tend to cross neighbouring boundaries. Overlapping windows reinforce this pattern because each new estimate retains much of the preceding return history. The results thus describe the evolution of observed
configurations without identifying a unique mechanism for persistence.

Agreement on individual epochs is a poor guide to agreement on visit lengths. At 1Q the two classifications
agree more often than at 1M, yet their median residence times in S2 differ more. Moving a boundary can reassign a single epoch and divide a long visit in two. The short visits to the intermediate state under the principal classification could partly reflect the spacing of the boundaries.

A rise in correlations can limit diversification precisely when the index is falling. In the
equal-variance example of Section~\ref{sec:profile}, increasing the number of holdings leaves a
contribution to portfolio variance proportional to $\mu$. The greater frequency of S3 during declines
is consistent with changes in network geometry during market turmoil~\cite{samal2021}. Common shocks
and interactions among participants could both produce these observations. Changes in volatility
complicate correlation-based tests of contagion~\cite{forbes2002}. An increase in synchronisation
alone cannot establish transmission between stocks.

During an advance, a few heavily weighted stocks can lift the index, or different groups can contribute
at different times. Neither requires sustained high correlations across the panel. Our classifications
cannot identify which stocks drove the rise. During recovery the market can return to weaker
synchronisation before the index regains its peak and subsequently synchronise again. These histories
allow different paths into and out of S3, but the selected episodes provide insufficient evidence for
a systematic asymmetry or hysteresis.

\subsection{Temporal resolution and financial subsystems}\label{sec:discussion-scales}
Both resolutions show persistent states, predominantly neighbouring transitions and higher risk at the strongly synchronised end of the plane. Longer windows provide more observations per correlation estimate but combine a longer history,
and larger shifts leave fewer observations of the path. A window can continue to reflect a decline
well into the subsequent recovery. Recovery endpoints differ between the scales, and residence times depend on the shift (Section~\ref{sec:scales}). Recurring qualitative patterns at two resolutions therefore cannot establish scale invariance.

The distinction between group and market-wide behaviour is clearest during localised visits to AI S3.
The wider panel usually occupies its intermediate state on these dates. The comparison concerns the timing of strong synchronisation relative to each panel's own range. The concentration of the crisis difference in 2022 and the presence
of both gains and losses during localised run-up visits limit what can be attributed to the investment
theme. The historical comparison with the dot-com basket extends the contrast between crises and run-ups
to another period but covers only part of the subsequent recovery.

\subsection{Limitations and open questions}\label{sec:discussion-limits}
Conditioning on survival and complete price histories excludes failed firms and later listings from the S\&P~500 panel. The industry classifications and capitalisations used to select the
two baskets depend on the screening date. Thin trading affects the dot-com basket, and some securities change economic identity.

We selected the principal classification after examining initial results. Some alternatives follow
long-term drift in the features. Numerical limitations affect two risk measures (Supplementary Note~3).
In a repeat download, small revisions to prices moved the quarterly S\&P~500 fit across the threshold
for retaining a seventh principal component. Agreement with the original labels was 76\% with six
components and 95\% when seven were retained (Supplementary Note~1).

Retrospective dating, nested declines and a few long crises limit the number of distinct histories.
The bootstrap holds the classifications fixed, and fewer than four complete blocks fit into the
quarterly AI sample. The monthly advantage of the twelve features in agreement with VIX stress is smaller in the later evaluation period, and the walk-forward intervals include zero at both scales. The VIX comparison concerns completed windows and establishes no forecasting advantage.

At comparable mean correlation, do differences in the organisation of stocks recur and persist through
time? Heckens et al.~\cite{heckens2020} found different dynamics after removing the leading mode from
correlation matrices. Comparing epochs at fixed $\mu$ addresses a related question while retaining that
mode. Distinguishing reproducible group structure from sampling variation in the remaining dispersion
requires a separate investigation.

\section{Conclusion}\label{sec:conclusion}

We followed the collective behaviour of a fixed S\&P~500 panel through the eigen-entropy phase space
from 2001 to November 2026. At monthly and quarterly resolutions the statistically identified states
occupy distinguishable but overlapping regions. Mean correlation organises much of this variation.
The states give a coarse-grained description of how the market moves between weaker and stronger
synchronisation.

Most adjacent epochs retain their state, and most changes connect neighbours. Median visits are shortest
in the intermediate state under the principal classification. Strong synchronisation occurs more often
during crises than during normal periods or pre-crisis run-ups. All eight retrospectively identified
crises reach S3 at the monthly scale, yet only 102 of 285 crisis epochs lie there. The final recovery
epoch lies in S1 in all eight monthly sequences under the principal classification, with less consistent
endpoints at the quarterly scale. Within the AI basket, periods of strong synchronisation also occur
while the wider market occupies a lower-ranked state.

The comparison with a simpler description links these observations to the collective fluctuations
of the panel. A mixture fitted to mean correlation alone reproduces the rarity of direct moves between the extreme
states and gives similar overall monthly persistence. Individual visits can still differ considerably
in duration. The stronger monthly agreement of the twelve features with VIX stress over the full sample gives
no clear advantage when earlier fits are evaluated on later windows. Whether configurations with comparable mean correlation exhibit reproducible differences
in collective organisation remains open.


\section*{Data availability}
We obtained adjusted stock prices, the S\&P~500 index and the VIX from Yahoo Finance. The S\&P~500 constituent list came
from Wikipedia and the basket candidates from Nasdaq's screener. We do not redistribute the original prices. The code
repository contains the universe records, input hashes, derived quantities and results, and a script that requests the
recorded securities from the provider. Revisions to adjusted prices can change the fitted states (Supplementary Note~1).
The original Wikipedia revision and complete screening snapshots are unavailable.

\section*{Code availability}
The analysis and figure-generation code is distributed under the MIT licence at
\url{https://github.com/AbbinavSK/classifying-market-states-in-phase-space}. Supplementary Note~3 identifies the
numerical checks performed separately from the main pipeline.

\section*{Acknowledgements}
The authors thank Suchetana Sadhukhan, Thomas H. Seligman, Kiran Sharma, and Hrishidev Unni for initial discussions and critical inputs.
AI usage: We used Claude (Anthropic) and ChatGPT (OpenAI) to assist with writing code, and editing the text. The authors
reviewed all output and take full responsibility for the content.


\section*{Competing interests}
The authors declare no competing interests.

\bibliographystyle{unsrtnat}
\bibliography{references}

\clearpage
\appendix
\setcounter{figure}{0}\setcounter{table}{0}\setcounter{equation}{0}
\renewcommand{\thefigure}{S\arabic{figure}}
\renewcommand{\thetable}{S\arabic{table}}
\renewcommand{\theequation}{S\arabic{equation}}
\renewcommand{\theHfigure}{S\arabic{figure}}
\renewcommand{\theHtable}{S\arabic{table}}
\renewcommand{\theHequation}{S\arabic{equation}}
\AtBeginEnvironment{table}{\footnotesize\setlength{\tabcolsep}{4pt}}
\begin{center}
{\Large Supplementary Information}\\[6pt]
{\large Collective dynamics of market states in the eigen-entropy phase space}
\end{center}
\phantomsection\addcontentsline{toc}{section}{Supplementary Information}
\bigskip

\noindent\textbf{Guide to the Supplementary Information.}
Note~1 covers statistical estimation and robustness, Note~2 the equity baskets, Note~3 numerical
accuracy, Note~4 network geometry and persistent homology, and Note~5 historical episodes.
Tables and figures follow the notes. Numbers prefixed by S refer to this document. The monthly (1M)
and quarterly (1Q) resolutions use the windows defined in the main text, Section~\ref{sec:methods-scales}.

\section*{Supplementary Note 1: statistical methods and robustness}
\subsection*{S1.1 Phase-space density and mixture selection}
We estimate the density of S\&P~500 positions with a bivariate Gaussian kernel using Scott's bandwidth
rule. Both scales use a common $200\times200$ grid. Along each axis the limits extend 0.3 units beyond
the pooled 0.5th and 99.5th percentiles. A local maximum must attain the largest density in a
$15\times15$ neighbourhood and exceed 10\% of the global grid maximum. The number of maxima depends
on smoothing and grid resolution.

\begin{figure}[htbp]
\centering
\includegraphics[width=0.68\textwidth]{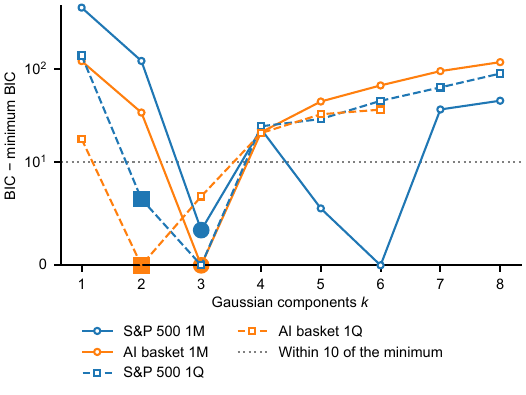}
\caption{\textbf{BIC of Gaussian mixtures in the phase space.} Bayesian information criterion (BIC) of Gaussian mixtures with $k$ full-covariance components fitted to the phase space of each scale, minus its minimum. 1M epochs are 22 trading days shifted by 5 and 1Q epochs are 66 trading days shifted by 15. The vertical axis is linear below 10 and logarithmic above. Filled markers show the smallest $k$ within 10 of the minimum (dotted line).}
\label{fig:bic}
\end{figure}

For the S\&P~500 panel and AI basket we separately fit full-covariance Gaussian mixtures to the plane
with one to $\min(8,\lfloor T/15\rfloor)$ components for $T$ epochs. The Bayesian information criterion
(BIC) reaches its minimum at six and three components for the S\&P~500 panel at 1M and 1Q, respectively,
and at three and two for the AI basket. The smallest count within ten BIC units of the minimum is three
at 1M and two at 1Q for both panels (Fig.~\ref{fig:bic}).

\subsection*{S1.2 Principal components and alternative classifications}
\begin{figure}[htbp]
\centering
\includegraphics[width=\textwidth,height=0.85\textheight,keepaspectratio]{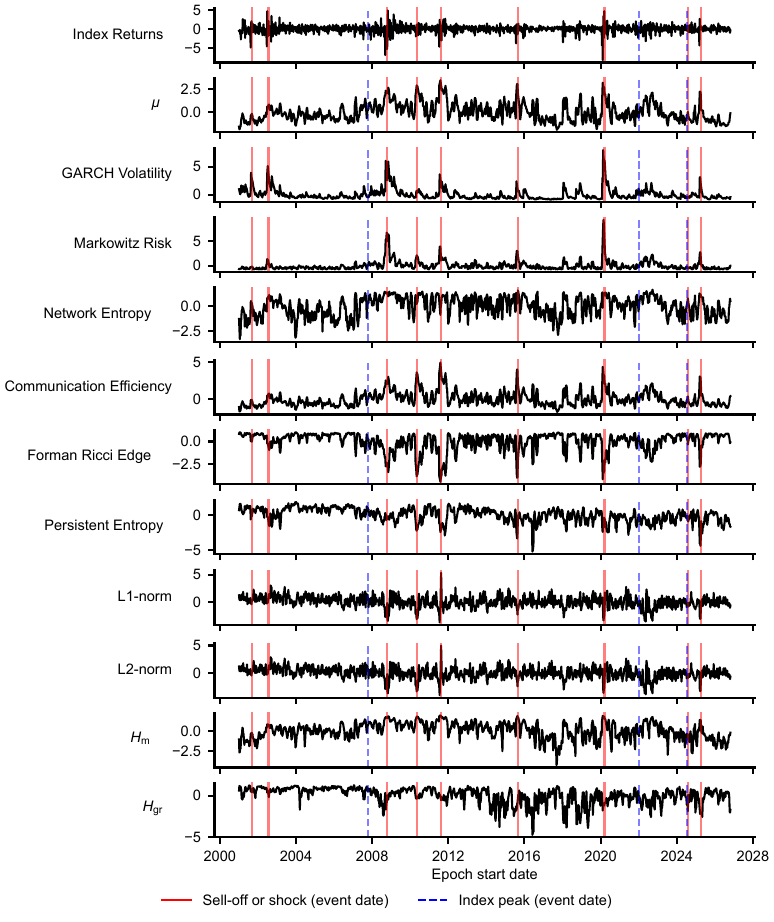}
\caption{\textbf{Features over time, S\&P~500 1M.} Each of the twelve features, standardised over the epochs, against the first trading day of each epoch. Vertical lines mark single historical events: sell-offs and shocks (red, solid) and index peaks (blue, dashed). They are not the market conditions, which are intervals dated on the S\&P~500 index. In the panel labels, Index Returns and Forman Ricci Edge denote the panel index return and Forman--Ricci curvature.}
\label{fig:states_features-SP500-1M}
\end{figure}

\begin{figure}[htbp]
\centering
\includegraphics[width=\textwidth,height=0.85\textheight,keepaspectratio]{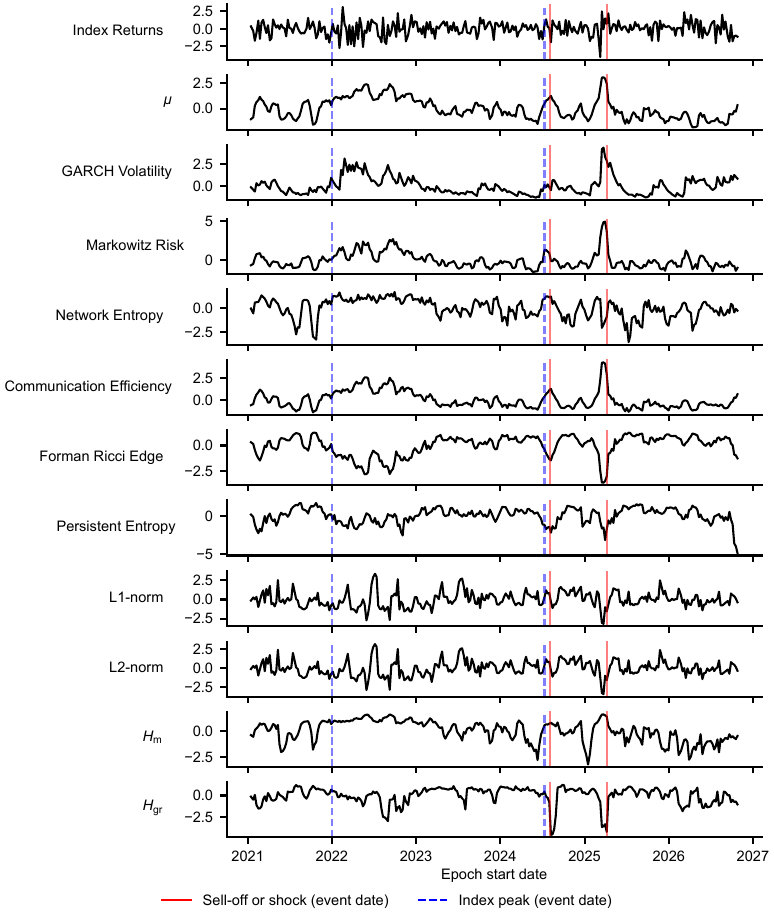}
\caption{\textbf{Features over time, AI~basket 1M.} Each of the twelve features, standardised over the epochs, against the first trading day of each epoch. Vertical lines mark single historical events: sell-offs and shocks (red, solid) and index peaks (blue, dashed). They are not the market conditions, which are intervals dated on the S\&P~500 index.}
\label{fig:states_features-AI-1M}
\end{figure}

\begin{figure}[htbp]
\centering
\includegraphics[width=\textwidth,height=0.85\textheight,keepaspectratio]{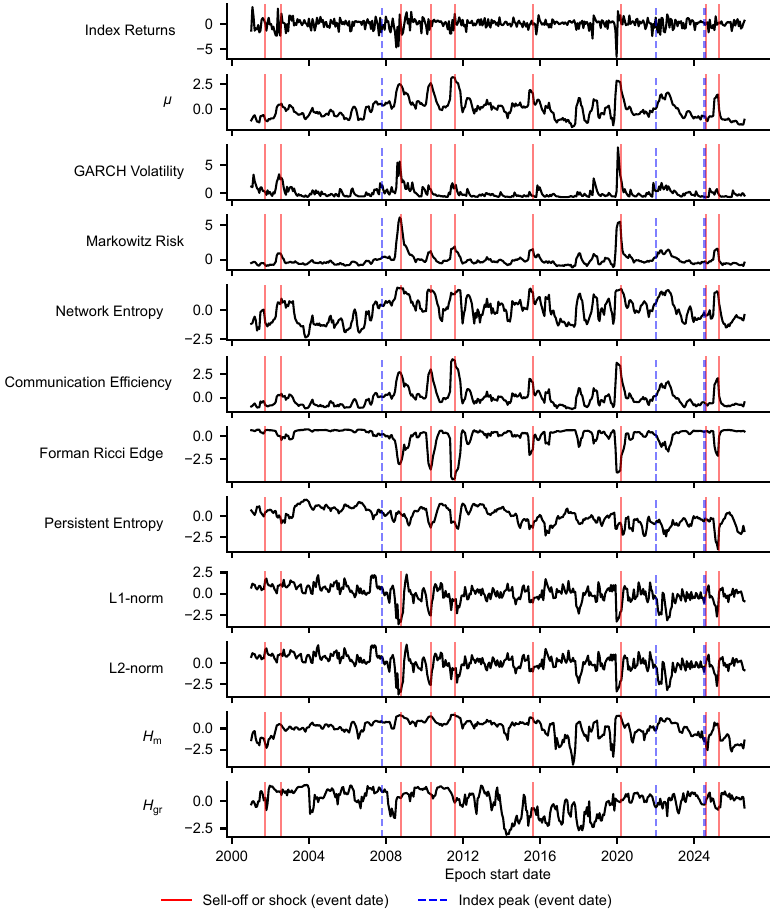}
\caption{\textbf{Features over time, S\&P~500 1Q.} Each of the twelve features, standardised over the epochs, against the first trading day of each epoch. Vertical lines mark single historical events: sell-offs and shocks (red, solid) and index peaks (blue, dashed). They are not the market conditions, which are intervals dated on the S\&P~500 index.}
\label{fig:states_features-SP500-1Q}
\end{figure}

\begin{figure}[htbp]
\centering
\includegraphics[width=\textwidth,height=0.85\textheight,keepaspectratio]{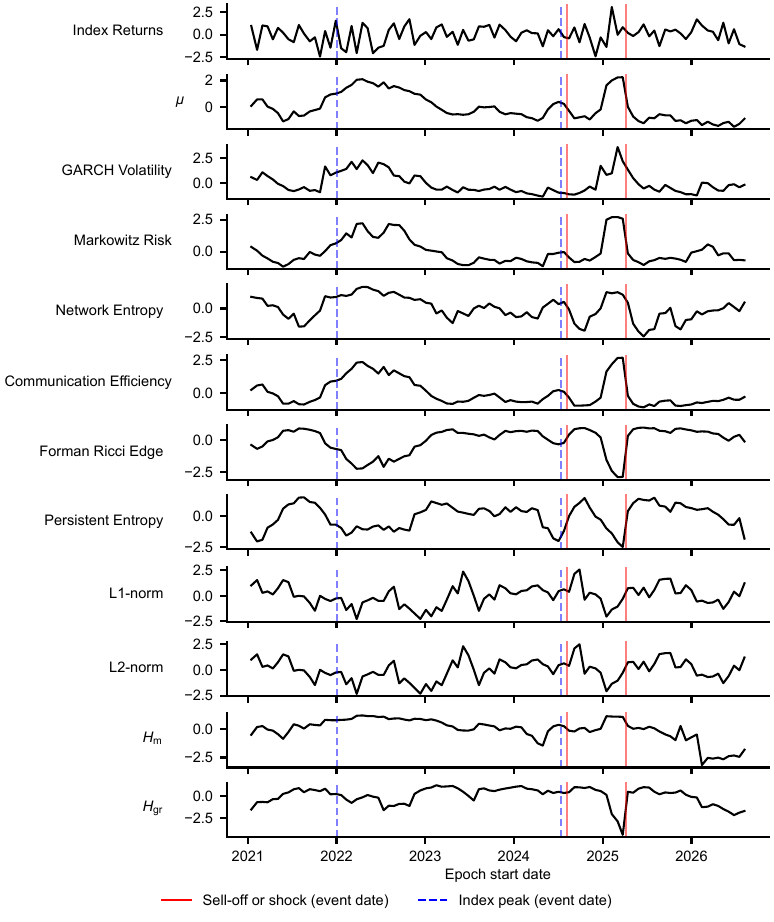}
\caption{\textbf{Features over time, AI~basket 1Q.} Each of the twelve features, standardised over the epochs, against the first trading day of each epoch. Vertical lines mark single historical events: sell-offs and shocks (red, solid) and index peaks (blue, dashed). They are not the market conditions, which are intervals dated on the S\&P~500 index.}
\label{fig:states_features-AI-1Q}
\end{figure}

\begin{figure}[htbp]
\centering
\includegraphics[width=\textwidth,height=0.85\textheight,keepaspectratio]{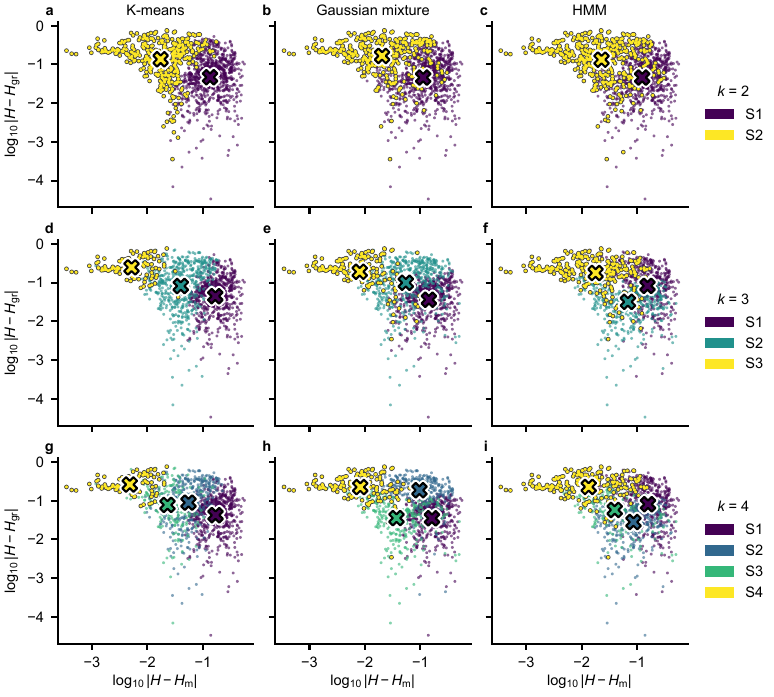}
\caption{\textbf{States at $k = 2$, 3 and 4, S\&P~500 1M.} Epochs in the phase space coloured by state. K-means (left column), a Gaussian mixture (middle column) and a hidden Markov model (HMM, right column) group the principal components (95\% of the variance) of the twelve standardised features into $k = 2$ (\textbf{a}--\textbf{c}), 3 (\textbf{d}--\textbf{f}) and 4 (\textbf{g}--\textbf{i}) states. States are numbered S1 to Sk by mean correlation $\mu$ and crosses mark the state means.}
\label{fig:states_grid-SP500-1M}
\end{figure}

\begin{figure}[htbp]
\centering
\includegraphics[width=\textwidth,height=0.85\textheight,keepaspectratio]{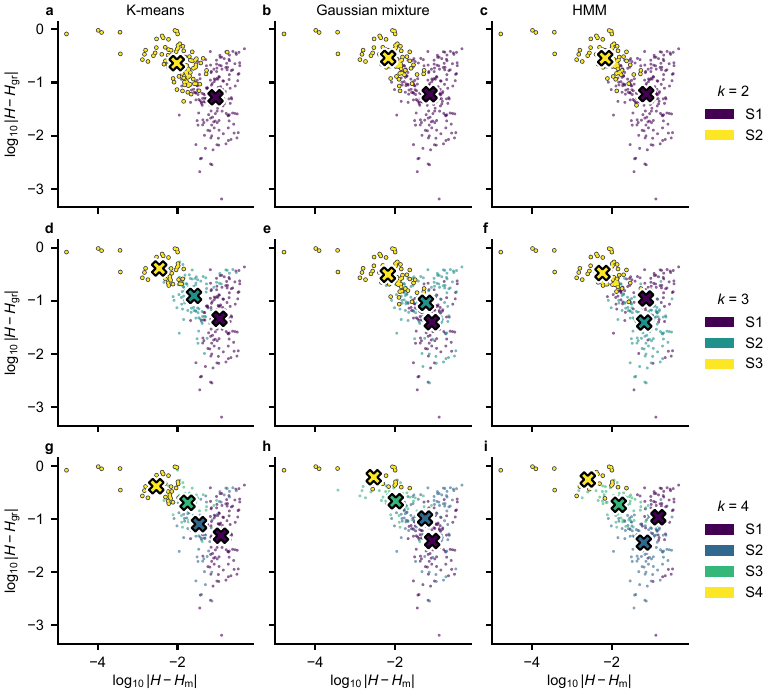}
\caption{\textbf{States at $k = 2$, 3 and 4, AI~basket 1M.} Epochs in the phase space coloured by state. K-means (left column), a Gaussian mixture (middle column) and a hidden Markov model (HMM, right column) group the principal components (95\% of the variance) of the twelve standardised features into $k = 2$ (\textbf{a}--\textbf{c}), 3 (\textbf{d}--\textbf{f}) and 4 (\textbf{g}--\textbf{i}) states. States are numbered S1 to Sk by mean correlation $\mu$ and crosses mark the state means.}
\label{fig:states_grid-AI-1M}
\end{figure}

\begin{figure}[htbp]
\centering
\includegraphics[width=\textwidth,height=0.85\textheight,keepaspectratio]{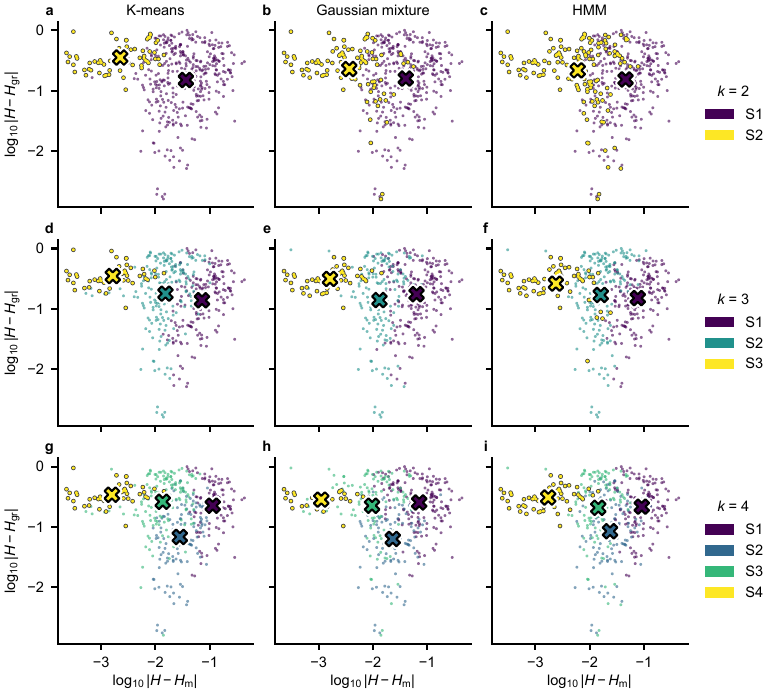}
\caption{\textbf{States at $k = 2$, 3 and 4, S\&P~500 1Q.} Epochs in the phase space coloured by state. K-means (left column), a Gaussian mixture (middle column) and a hidden Markov model (HMM, right column) group the principal components (95\% of the variance) of the twelve standardised features into $k = 2$ (\textbf{a}--\textbf{c}), 3 (\textbf{d}--\textbf{f}) and 4 (\textbf{g}--\textbf{i}) states. States are numbered S1 to Sk by mean correlation $\mu$ and crosses mark the state means.}
\label{fig:states_grid-SP500-1Q}
\end{figure}

\begin{figure}[htbp]
\centering
\includegraphics[width=\textwidth,height=0.85\textheight,keepaspectratio]{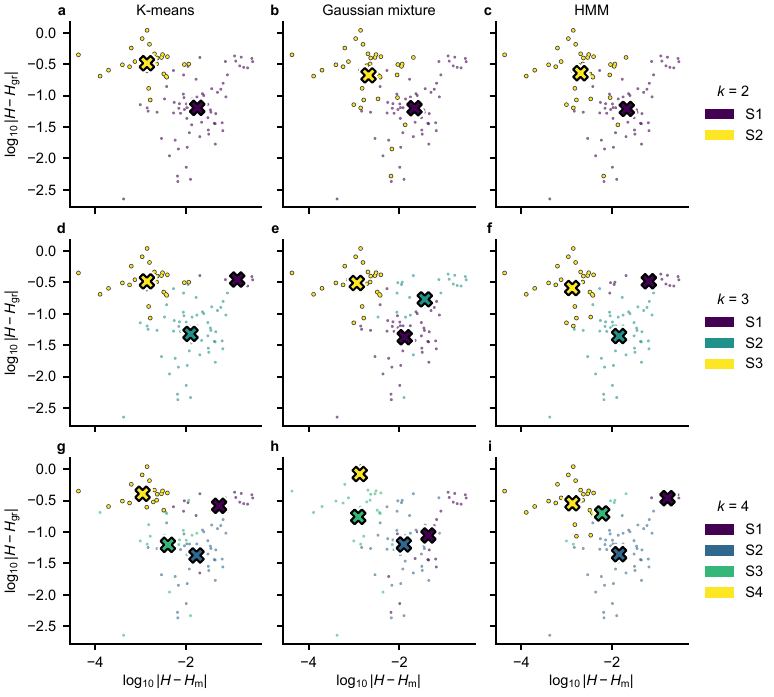}
\caption{\textbf{States at $k = 2$, 3 and 4, AI~basket 1Q.} Epochs in the phase space coloured by state. K-means (left column), a Gaussian mixture (middle column) and a hidden Markov model (HMM, right column) group the principal components (95\% of the variance) of the twelve standardised features into $k = 2$ (\textbf{a}--\textbf{c}), 3 (\textbf{d}--\textbf{f}) and 4 (\textbf{g}--\textbf{i}) states. States are numbered S1 to Sk by mean correlation $\mu$ and crosses mark the state means.}
\label{fig:states_grid-AI-1Q}
\end{figure}

Tables~\ref{tab:pca-1M} and~\ref{tab:pca-1Q} give the loadings of the retained components.
Figures~\ref{fig:states_features-SP500-1M} to~\ref{fig:states_features-AI-1Q} show the features over
time. For each panel and scale we compare K-means, a Gaussian mixture and a Gaussian hidden Markov
model (HMM) at $k=2,3,4$. All fits rank states by their mean correlation $\mu$
(Figs.~\ref{fig:states_grid-SP500-1M} to~\ref{fig:states_grid-AI-1Q}).

K-means and the Gaussian mixture each use ten initialisations. The HMM uses a single chronological
sequence with full covariance matrices and up to 200 expectation--maximisation iterations for each of
ten seeds. We select the fit of highest likelihood and use its Viterbi path. The principal classification
is the three-state Gaussian mixture chosen after initial inspection (main text,
Section~\ref{sec:methods-states}).

\subsection*{S1.3 Initialisation sensitivity and temporal drift}
We repeated each configuration with ten alternative initialisations and compared F1 for the highest-ranked
state against the VIX criterion. For the three-state Gaussian mixture F1 ranges from 0.645 to 0.647 at
1M and from 0.533 to 0.539 at 1Q. Across initialisations the three-state HMM attains F1 as high as 0.65 at 1M and as low as 0.43 at 1Q. Tables~\ref{tab:f1-all-1M} and~\ref{tab:f1-all-1Q} report the fits of highest likelihood. At $k=4$ the monthly Gaussian mixture ranges from 0.47 to 0.68. The four-state HMM ranges from 0.50
to 0.65 at 1M and from 0.51 to 0.58 at 1Q. Similar F1 values can arise from different assignments of
individual epochs.

\begin{figure}[htbp]
\centering
\includegraphics[width=\textwidth,height=0.85\textheight,keepaspectratio]{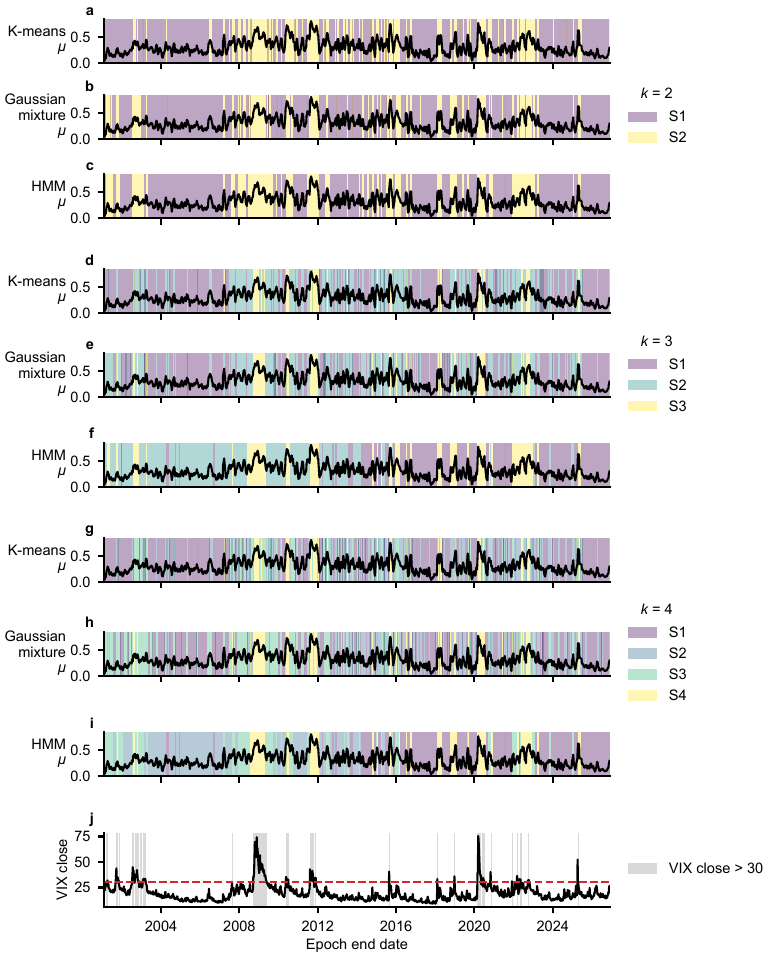}
\caption{\textbf{States over time at $k = 2$, 3 and 4, S\&P~500 1M.} \textbf{a}--\textbf{i}, Mean correlation $\mu$ of each epoch at its last trading day, with the background coloured by the state of the epoch. The rows show K-means, the Gaussian mixture and the HMM with $k = 2$ (\textbf{a}--\textbf{c}), 3 (\textbf{d}--\textbf{f}) and 4 (\textbf{g}--\textbf{i}) states numbered S1 to Sk by mean correlation $\mu$. \textbf{j}, Closing value of the VIX on the last trading day of each epoch with the threshold of 30 (dashed line). Grey bands mark the stress epochs, whose close is above it. The bands do not enter the states.}
\label{fig:states_timeline-SP500-1M}
\end{figure}

\begin{figure}[htbp]
\centering
\includegraphics[width=\textwidth,height=0.85\textheight,keepaspectratio]{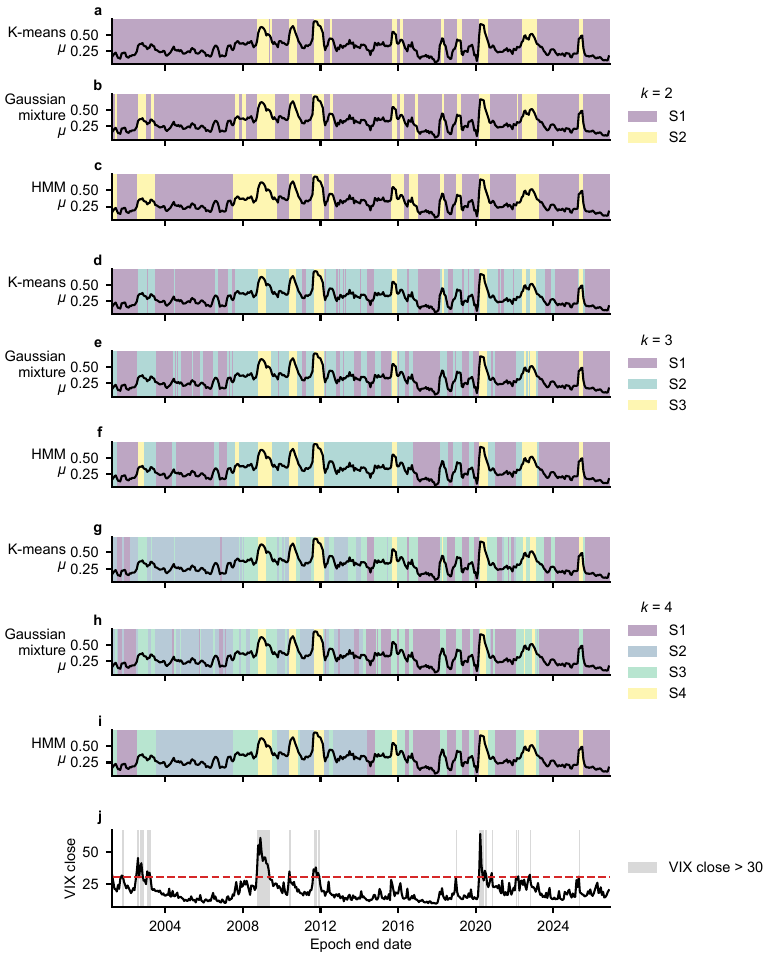}
\caption{\textbf{States over time at $k = 2$, 3 and 4, S\&P~500 1Q.} \textbf{a}--\textbf{i}, Mean correlation $\mu$ of each epoch at its last trading day, with the background coloured by the state of the epoch. The rows show K-means, the Gaussian mixture and the HMM with $k = 2$ (\textbf{a}--\textbf{c}), 3 (\textbf{d}--\textbf{f}) and 4 (\textbf{g}--\textbf{i}) states numbered S1 to Sk by mean correlation $\mu$. \textbf{j}, Closing value of the VIX on the last trading day of each epoch with the threshold of 30 (dashed line). Grey bands mark the stress epochs, whose close is above it. The bands do not enter the states.}
\label{fig:states_timeline-SP500-1Q}
\end{figure}

In the S\&P~500 panel the Spearman correlations of persistent entropy and $H_{\mathrm{gr}}$ with epoch
order are $-0.52$ and $-0.50$ at 1M and $-0.65$ and $-0.40$ at 1Q. The monthly HMM at $k=3,4$ and
all quarterly algorithms at $k=4$ separate early and late periods. Absolute correlations of state
membership with epoch order reach values between 0.44 and 0.65
(Figs.~\ref{fig:states_timeline-SP500-1M} and~\ref{fig:states_timeline-SP500-1Q}). For the principal
classification at 1M the corresponding magnitudes do not exceed 0.008.

\subsection*{S1.4 Transition counts and residence times}
\begin{figure}[htbp]
\centering
\includegraphics[width=\textwidth,height=0.85\textheight,keepaspectratio]{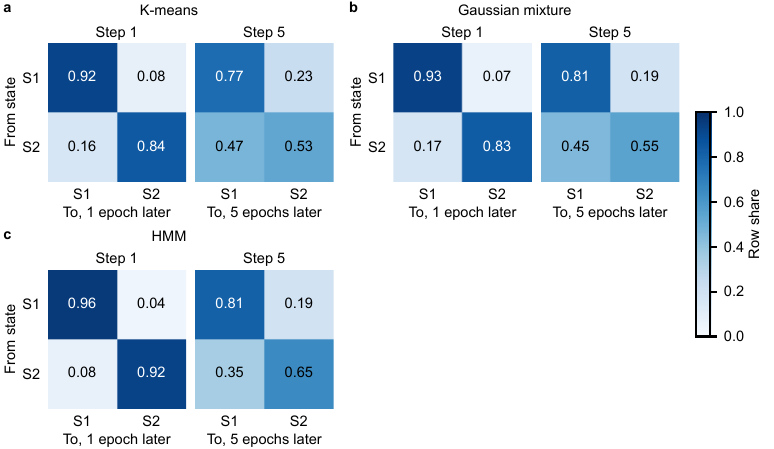}
\caption{\textbf{Transitions between the states at $k = 2$, S\&P~500 1M.} Row shares of the transitions from each state (rows) to each state (columns) one epoch later (step 1) and five epochs later (step 5) for K-means (\textbf{a}), the Gaussian mixture (\textbf{b}) and the HMM (\textbf{c}). Windows one step apart share most of their days and windows five steps apart share none.}
\label{fig:states_transitions_k2-SP500-1M}
\end{figure}

\begin{figure}[htbp]
\centering
\includegraphics[width=\textwidth,height=0.85\textheight,keepaspectratio]{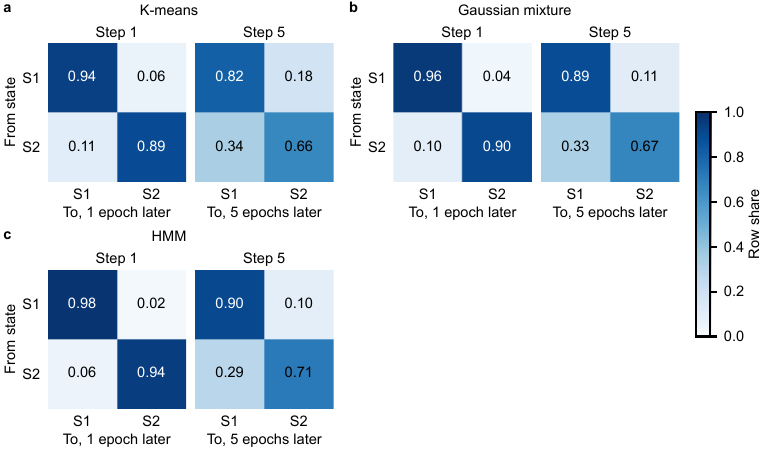}
\caption{\textbf{Transitions between the states at $k = 2$, AI~basket 1M.} Row shares of the transitions from each state (rows) to each state (columns) one epoch later (step 1) and five epochs later (step 5) for K-means (\textbf{a}), the Gaussian mixture (\textbf{b}) and the HMM (\textbf{c}). Windows one step apart share most of their days and windows five steps apart share none.}
\label{fig:states_transitions_k2-AI-1M}
\end{figure}

\begin{figure}[htbp]
\centering
\includegraphics[width=\textwidth,height=0.85\textheight,keepaspectratio]{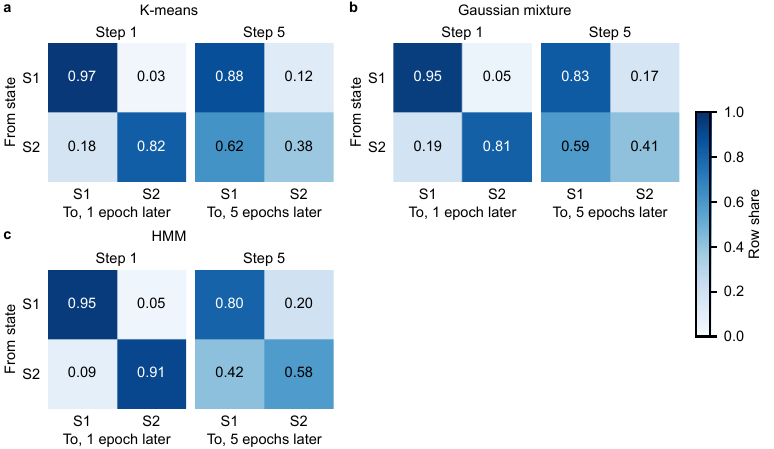}
\caption{\textbf{Transitions between the states at $k = 2$, S\&P~500 1Q.} Row shares of the transitions from each state (rows) to each state (columns) one epoch later (step 1) and five epochs later (step 5) for K-means (\textbf{a}), the Gaussian mixture (\textbf{b}) and the HMM (\textbf{c}). Windows one step apart share most of their days and windows five steps apart share none.}
\label{fig:states_transitions_k2-SP500-1Q}
\end{figure}

\begin{figure}[htbp]
\centering
\includegraphics[width=\textwidth,height=0.85\textheight,keepaspectratio]{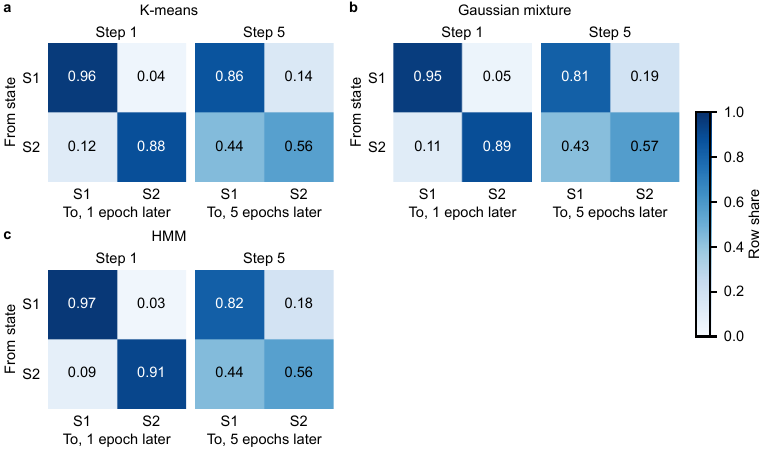}
\caption{\textbf{Transitions between the states at $k = 2$, AI~basket 1Q.} Row shares of the transitions from each state (rows) to each state (columns) one epoch later (step 1) and five epochs later (step 5) for K-means (\textbf{a}), the Gaussian mixture (\textbf{b}) and the HMM (\textbf{c}). Windows one step apart share most of their days and windows five steps apart share none.}
\label{fig:states_transitions_k2-AI-1Q}
\end{figure}

\begin{figure}[htbp]
\centering
\includegraphics[width=\textwidth,height=0.85\textheight,keepaspectratio]{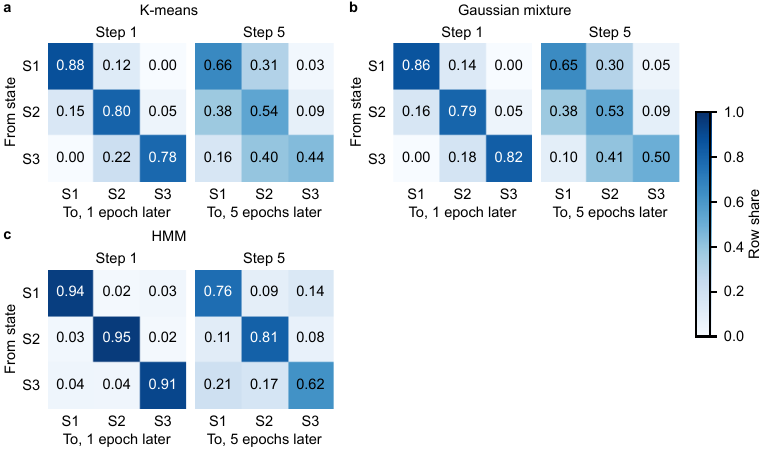}
\caption{\textbf{Transitions between the states at $k = 3$, S\&P~500 1M.} Row shares of the transitions from each state (rows) to each state (columns) one epoch later (step 1) and five epochs later (step 5) for K-means (\textbf{a}), the Gaussian mixture (\textbf{b}) and the HMM (\textbf{c}). Windows one step apart share most of their days and windows five steps apart share none.}
\label{fig:states_transitions_k3-SP500-1M}
\end{figure}

\begin{figure}[htbp]
\centering
\includegraphics[width=\textwidth,height=0.85\textheight,keepaspectratio]{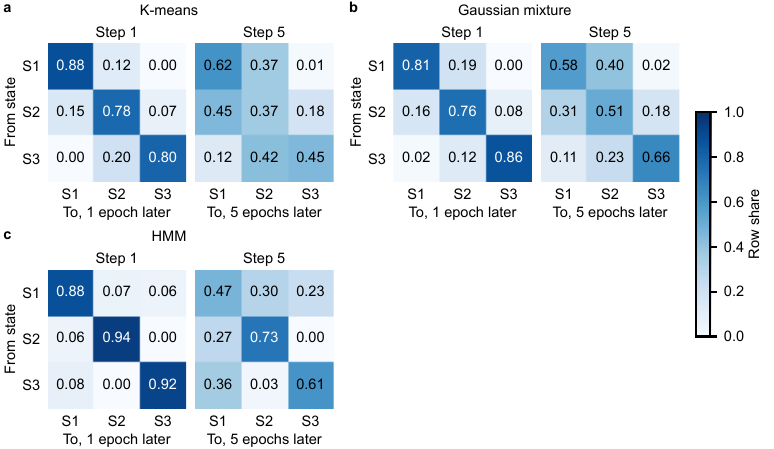}
\caption{\textbf{Transitions between the states at $k = 3$, AI~basket 1M.} Row shares of the transitions from each state (rows) to each state (columns) one epoch later (step 1) and five epochs later (step 5) for K-means (\textbf{a}), the Gaussian mixture (\textbf{b}) and the HMM (\textbf{c}). Windows one step apart share most of their days and windows five steps apart share none.}
\label{fig:states_transitions_k3-AI-1M}
\end{figure}

\begin{figure}[htbp]
\centering
\includegraphics[width=\textwidth,height=0.85\textheight,keepaspectratio]{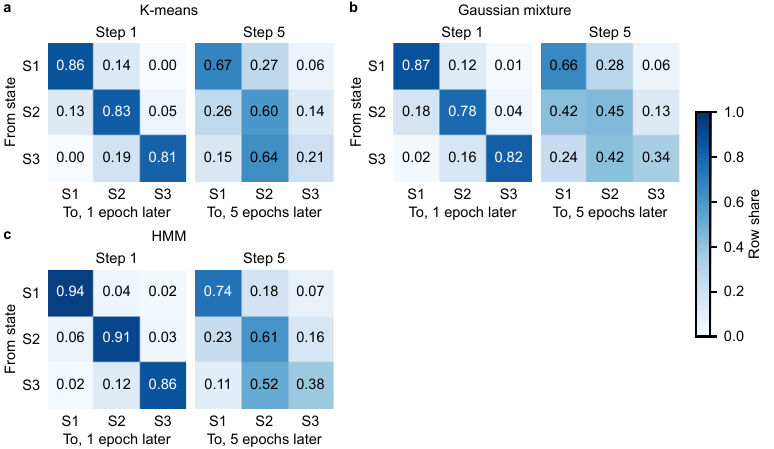}
\caption{\textbf{Transitions between the states at $k = 3$, S\&P~500 1Q.} Row shares of the transitions from each state (rows) to each state (columns) one epoch later (step 1) and five epochs later (step 5) for K-means (\textbf{a}), the Gaussian mixture (\textbf{b}) and the HMM (\textbf{c}). Windows one step apart share most of their days and windows five steps apart share none.}
\label{fig:states_transitions_k3-SP500-1Q}
\end{figure}

\begin{figure}[htbp]
\centering
\includegraphics[width=\textwidth,height=0.85\textheight,keepaspectratio]{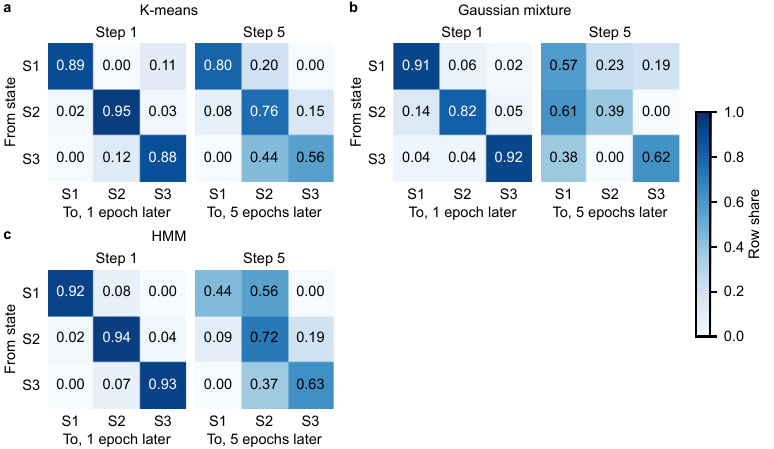}
\caption{\textbf{Transitions between the states at $k = 3$, AI~basket 1Q.} Row shares of the transitions from each state (rows) to each state (columns) one epoch later (step 1) and five epochs later (step 5) for K-means (\textbf{a}), the Gaussian mixture (\textbf{b}) and the HMM (\textbf{c}). Windows one step apart share most of their days and windows five steps apart share none.}
\label{fig:states_transitions_k3-AI-1Q}
\end{figure}

\begin{figure}[htbp]
\centering
\includegraphics[width=\textwidth,height=0.85\textheight,keepaspectratio]{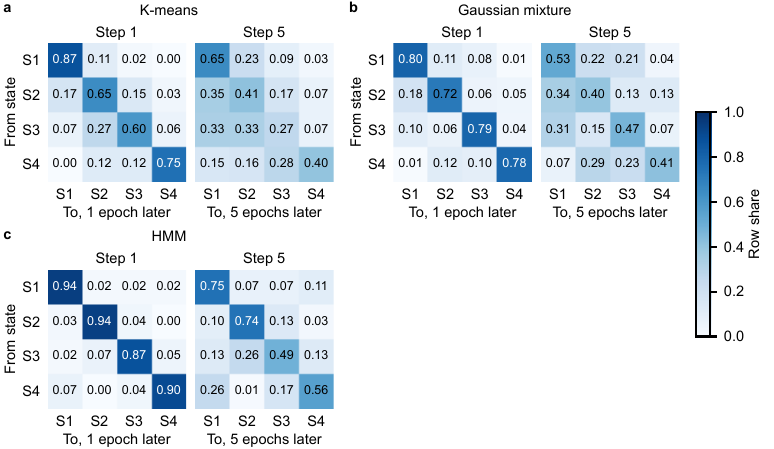}
\caption{\textbf{Transitions between the states at $k = 4$, S\&P~500 1M.} Row shares of the transitions from each state (rows) to each state (columns) one epoch later (step 1) and five epochs later (step 5) for K-means (\textbf{a}), the Gaussian mixture (\textbf{b}) and the HMM (\textbf{c}). Windows one step apart share most of their days and windows five steps apart share none.}
\label{fig:states_transitions_k4-SP500-1M}
\end{figure}

\begin{figure}[htbp]
\centering
\includegraphics[width=\textwidth,height=0.85\textheight,keepaspectratio]{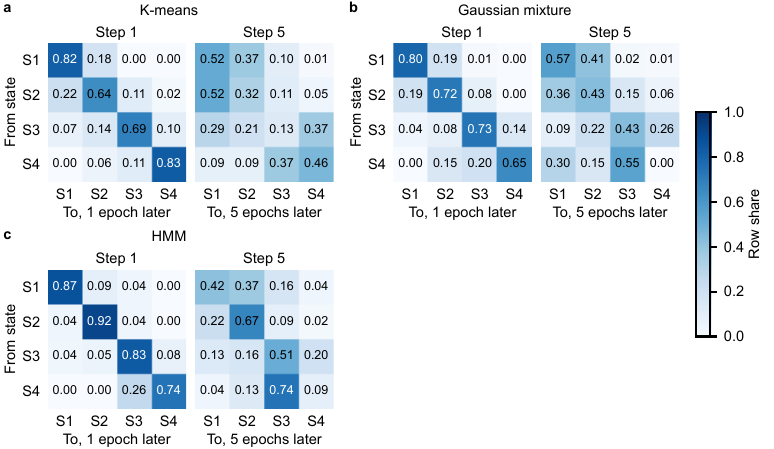}
\caption{\textbf{Transitions between the states at $k = 4$, AI~basket 1M.} Row shares of the transitions from each state (rows) to each state (columns) one epoch later (step 1) and five epochs later (step 5) for K-means (\textbf{a}), the Gaussian mixture (\textbf{b}) and the HMM (\textbf{c}). Windows one step apart share most of their days and windows five steps apart share none.}
\label{fig:states_transitions_k4-AI-1M}
\end{figure}

\begin{figure}[htbp]
\centering
\includegraphics[width=\textwidth,height=0.85\textheight,keepaspectratio]{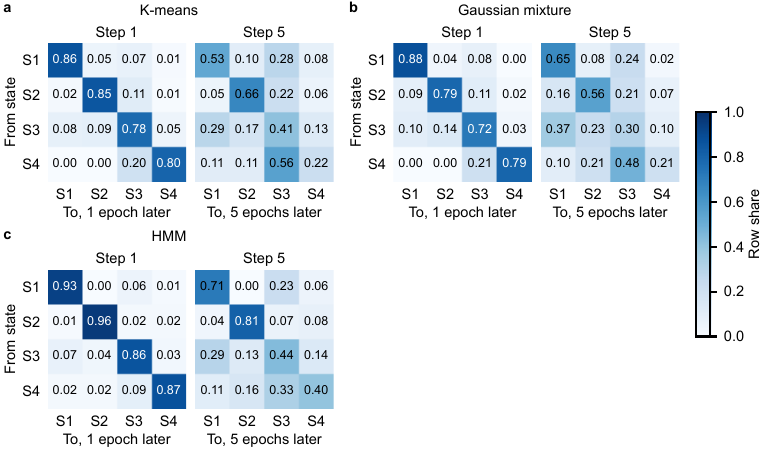}
\caption{\textbf{Transitions between the states at $k = 4$, S\&P~500 1Q.} Row shares of the transitions from each state (rows) to each state (columns) one epoch later (step 1) and five epochs later (step 5) for K-means (\textbf{a}), the Gaussian mixture (\textbf{b}) and the HMM (\textbf{c}). Windows one step apart share most of their days and windows five steps apart share none.}
\label{fig:states_transitions_k4-SP500-1Q}
\end{figure}

\begin{figure}[htbp]
\centering
\includegraphics[width=\textwidth,height=0.85\textheight,keepaspectratio]{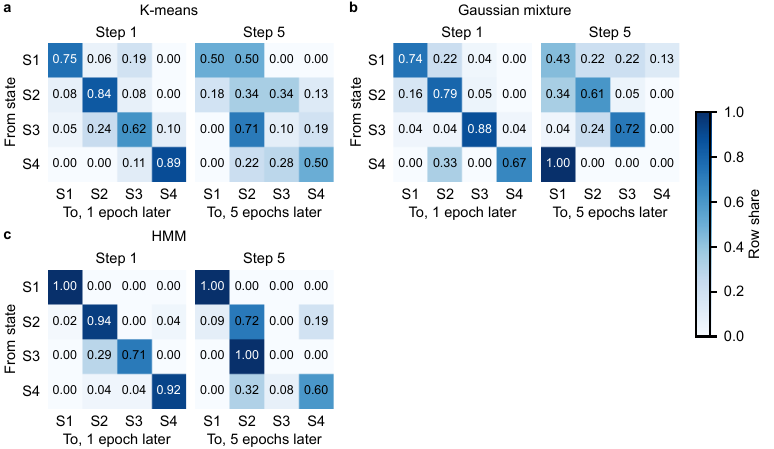}
\caption{\textbf{Transitions between the states at $k = 4$, AI~basket 1Q.} Row shares of the transitions from each state (rows) to each state (columns) one epoch later (step 1) and five epochs later (step 5) for K-means (\textbf{a}), the Gaussian mixture (\textbf{b}) and the HMM (\textbf{c}). Windows one step apart share most of their days and windows five steps apart share none.}
\label{fig:states_transitions_k4-AI-1Q}
\end{figure}

\begin{figure}[htbp]
\centering
\includegraphics[width=\textwidth,height=0.85\textheight,keepaspectratio]{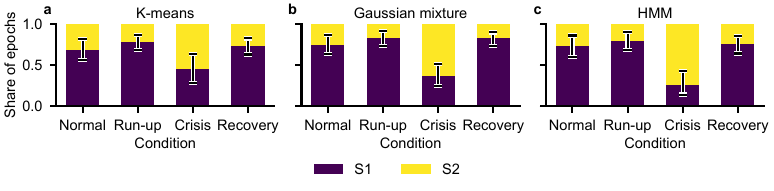}
\caption{\textbf{State shares by condition at $k = 2$, S\&P~500 1M.} Share of the epochs of normal, pre-crisis run-up, crisis and recovery conditions in each state for K-means (\textbf{a}), the Gaussian mixture of the main text (\textbf{b}) and the HMM (\textbf{c}). Error bars are 95\% intervals of the S2 share from 1000 circular block bootstrap resamples with blocks of 25 epochs. A run-up is a rise of the index before a crisis, dated with hindsight.}
\label{fig:trajectories_shares_k2-SP500-1M}
\end{figure}

\begin{figure}[htbp]
\centering
\includegraphics[width=\textwidth,height=0.85\textheight,keepaspectratio]{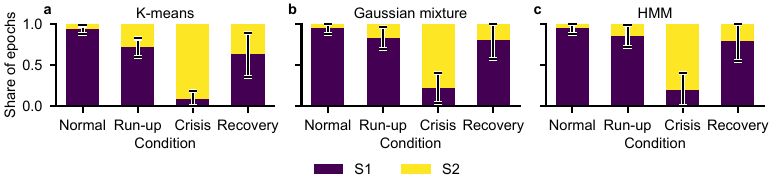}
\caption{\textbf{State shares by condition at $k = 2$, AI~basket 1M.} Share of the epochs of normal, pre-crisis run-up, crisis and recovery conditions in each state for K-means (\textbf{a}), the Gaussian mixture of the main text (\textbf{b}) and the HMM (\textbf{c}). Error bars are 95\% intervals of the S2 share from 1000 circular block bootstrap resamples with blocks of 25 epochs. A run-up is a rise of the index before a crisis, dated with hindsight.}
\label{fig:trajectories_shares_k2-AI-1M}
\end{figure}

\begin{figure}[htbp]
\centering
\includegraphics[width=\textwidth,height=0.85\textheight,keepaspectratio]{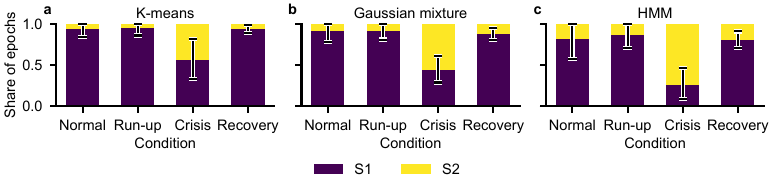}
\caption{\textbf{State shares by condition at $k = 2$, S\&P~500 1Q.} Share of the epochs of normal, pre-crisis run-up, crisis and recovery conditions in each state for K-means (\textbf{a}), the Gaussian mixture of the main text (\textbf{b}) and the HMM (\textbf{c}). Error bars are 95\% intervals of the S2 share from 1000 circular block bootstrap resamples with blocks of 25 epochs. A run-up is a rise of the index before a crisis, dated with hindsight.}
\label{fig:trajectories_shares_k2-SP500-1Q}
\end{figure}

\begin{figure}[htbp]
\centering
\includegraphics[width=\textwidth,height=0.85\textheight,keepaspectratio]{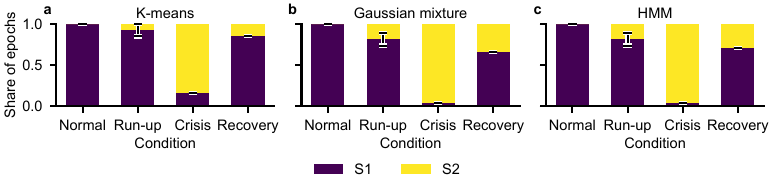}
\caption{\textbf{State shares by condition at $k = 2$, AI~basket 1Q.} Share of the epochs of normal, pre-crisis run-up, crisis and recovery conditions in each state for K-means (\textbf{a}), the Gaussian mixture of the main text (\textbf{b}) and the HMM (\textbf{c}). Error bars are 95\% intervals of the S2 share from 1000 circular block bootstrap resamples with blocks of 25 epochs. A run-up is a rise of the index before a crisis, dated with hindsight.}
\label{fig:trajectories_shares_k2-AI-1Q}
\end{figure}

\begin{figure}[htbp]
\centering
\includegraphics[width=\textwidth,height=0.85\textheight,keepaspectratio]{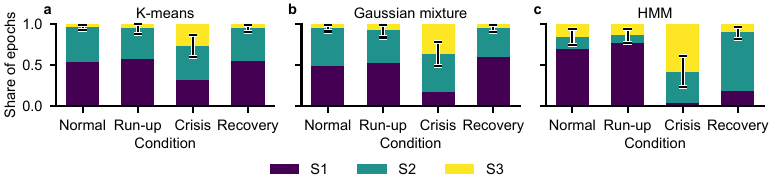}
\caption{\textbf{State shares by condition at $k = 3$, S\&P~500 1M.} Share of the epochs of normal, pre-crisis run-up, crisis and recovery conditions in each state for K-means (\textbf{a}), the Gaussian mixture of the main text (\textbf{b}) and the HMM (\textbf{c}). Error bars are 95\% intervals of the S3 share from 1000 circular block bootstrap resamples with blocks of 25 epochs. A run-up is a rise of the index before a crisis, dated with hindsight.}
\label{fig:trajectories_shares_k3-SP500-1M}
\end{figure}

\begin{figure}[htbp]
\centering
\includegraphics[width=\textwidth,height=0.85\textheight,keepaspectratio]{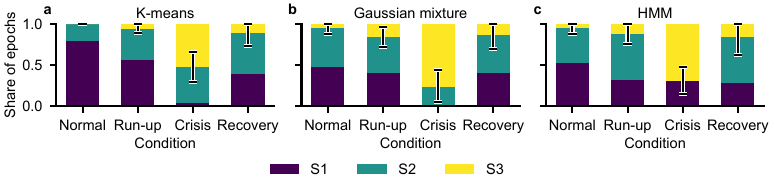}
\caption{\textbf{State shares by condition at $k = 3$, AI~basket 1M.} Share of the epochs of normal, pre-crisis run-up, crisis and recovery conditions in each state for K-means (\textbf{a}), the Gaussian mixture of the main text (\textbf{b}) and the HMM (\textbf{c}). Error bars are 95\% intervals of the S3 share from 1000 circular block bootstrap resamples with blocks of 25 epochs. A run-up is a rise of the index before a crisis, dated with hindsight.}
\label{fig:trajectories_shares_k3-AI-1M}
\end{figure}

\begin{figure}[htbp]
\centering
\includegraphics[width=\textwidth,height=0.85\textheight,keepaspectratio]{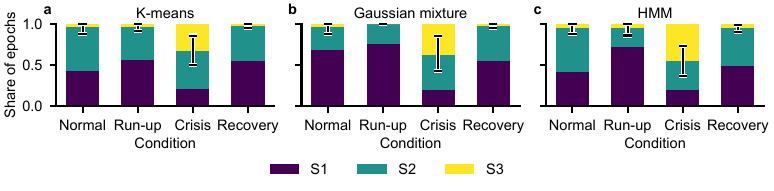}
\caption{\textbf{State shares by condition at $k = 3$, S\&P~500 1Q.} Share of the epochs of normal, pre-crisis run-up, crisis and recovery conditions in each state for K-means (\textbf{a}), the Gaussian mixture of the main text (\textbf{b}) and the HMM (\textbf{c}). Error bars are 95\% intervals of the S3 share from 1000 circular block bootstrap resamples with blocks of 25 epochs. A run-up is a rise of the index before a crisis, dated with hindsight.}
\label{fig:trajectories_shares_k3-SP500-1Q}
\end{figure}

\begin{figure}[htbp]
\centering
\includegraphics[width=\textwidth,height=0.85\textheight,keepaspectratio]{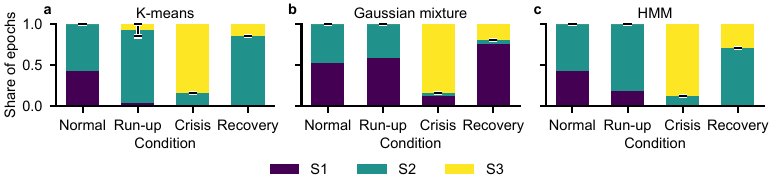}
\caption{\textbf{State shares by condition at $k = 3$, AI~basket 1Q.} Share of the epochs of normal, pre-crisis run-up, crisis and recovery conditions in each state for K-means (\textbf{a}), the Gaussian mixture of the main text (\textbf{b}) and the HMM (\textbf{c}). Error bars are 95\% intervals of the S3 share from 1000 circular block bootstrap resamples with blocks of 25 epochs. A run-up is a rise of the index before a crisis, dated with hindsight.}
\label{fig:trajectories_shares_k3-AI-1Q}
\end{figure}

\begin{figure}[htbp]
\centering
\includegraphics[width=\textwidth,height=0.85\textheight,keepaspectratio]{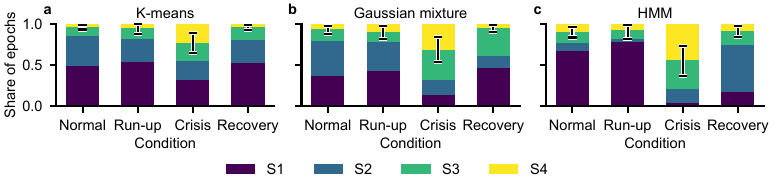}
\caption{\textbf{State shares by condition at $k = 4$, S\&P~500 1M.} Share of the epochs of normal, pre-crisis run-up, crisis and recovery conditions in each state for K-means (\textbf{a}), the Gaussian mixture of the main text (\textbf{b}) and the HMM (\textbf{c}). Error bars are 95\% intervals of the S4 share from 1000 circular block bootstrap resamples with blocks of 25 epochs. A run-up is a rise of the index before a crisis, dated with hindsight.}
\label{fig:trajectories_shares_k4-SP500-1M}
\end{figure}

\begin{figure}[htbp]
\centering
\includegraphics[width=\textwidth,height=0.85\textheight,keepaspectratio]{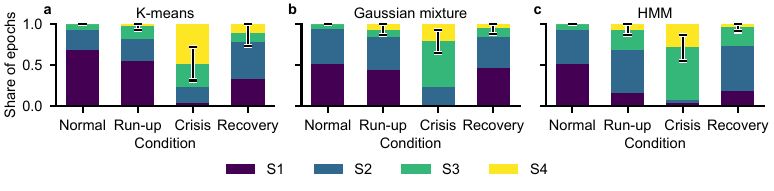}
\caption{\textbf{State shares by condition at $k = 4$, AI~basket 1M.} Share of the epochs of normal, pre-crisis run-up, crisis and recovery conditions in each state for K-means (\textbf{a}), the Gaussian mixture of the main text (\textbf{b}) and the HMM (\textbf{c}). Error bars are 95\% intervals of the S4 share from 1000 circular block bootstrap resamples with blocks of 25 epochs. A run-up is a rise of the index before a crisis, dated with hindsight.}
\label{fig:trajectories_shares_k4-AI-1M}
\end{figure}

\begin{figure}[htbp]
\centering
\includegraphics[width=\textwidth,height=0.85\textheight,keepaspectratio]{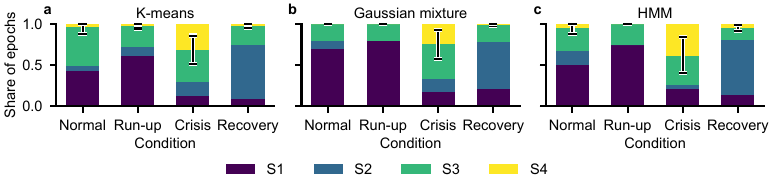}
\caption{\textbf{State shares by condition at $k = 4$, S\&P~500 1Q.} Share of the epochs of normal, pre-crisis run-up, crisis and recovery conditions in each state for K-means (\textbf{a}), the Gaussian mixture of the main text (\textbf{b}) and the HMM (\textbf{c}). Error bars are 95\% intervals of the S4 share from 1000 circular block bootstrap resamples with blocks of 25 epochs. A run-up is a rise of the index before a crisis, dated with hindsight.}
\label{fig:trajectories_shares_k4-SP500-1Q}
\end{figure}

\begin{figure}[htbp]
\centering
\includegraphics[width=\textwidth,height=0.85\textheight,keepaspectratio]{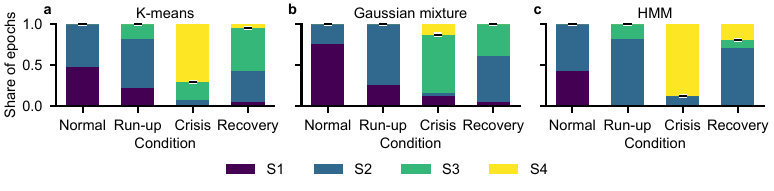}
\caption{\textbf{State shares by condition at $k = 4$, AI~basket 1Q.} Share of the epochs of normal, pre-crisis run-up, crisis and recovery conditions in each state for K-means (\textbf{a}), the Gaussian mixture of the main text (\textbf{b}) and the HMM (\textbf{c}). Error bars are 95\% intervals of the S4 share from 1000 circular block bootstrap resamples with blocks of 25 epochs. A run-up is a rise of the index before a crisis, dated with hindsight.}
\label{fig:trajectories_shares_k4-AI-1Q}
\end{figure}

\begin{figure}[htbp]
\centering
\includegraphics[width=\textwidth,height=0.85\textheight,keepaspectratio]{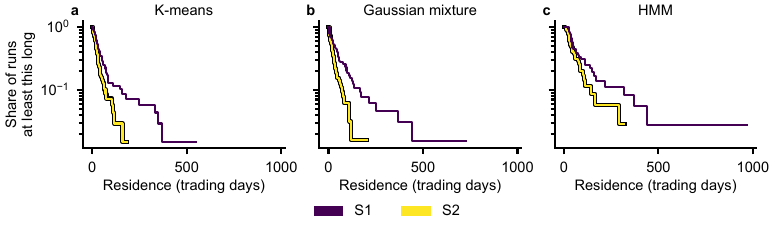}
\caption{\textbf{Residence in the states at $k = 2$, S\&P~500 1M.} Share of the runs of consecutive epochs in each state (step 1) that last at least $d$ trading days, for K-means (\textbf{a}), the Gaussian mixture (\textbf{b}) and the HMM (\textbf{c}). A run of $n$ epochs lasts $n$ times the shift of the scale.}
\label{fig:states_residence_k2-SP500-1M}
\end{figure}

\begin{figure}[htbp]
\centering
\includegraphics[width=\textwidth,height=0.85\textheight,keepaspectratio]{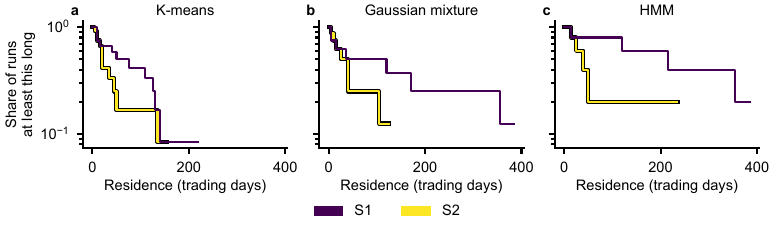}
\caption{\textbf{Residence in the states at $k = 2$, AI~basket 1M.} Share of the runs of consecutive epochs in each state (step 1) that last at least $d$ trading days, for K-means (\textbf{a}), the Gaussian mixture (\textbf{b}) and the HMM (\textbf{c}). A run of $n$ epochs lasts $n$ times the shift of the scale.}
\label{fig:states_residence_k2-AI-1M}
\end{figure}

\begin{figure}[htbp]
\centering
\includegraphics[width=\textwidth,height=0.85\textheight,keepaspectratio]{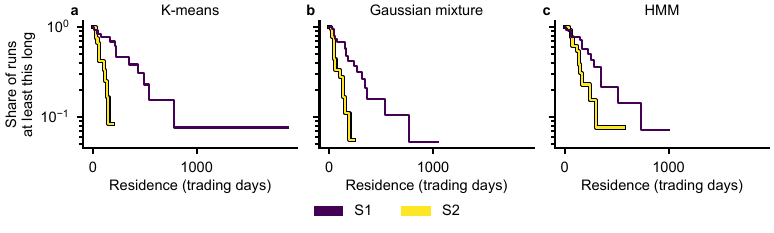}
\caption{\textbf{Residence in the states at $k = 2$, S\&P~500 1Q.} Share of the runs of consecutive epochs in each state (step 1) that last at least $d$ trading days, for K-means (\textbf{a}), the Gaussian mixture (\textbf{b}) and the HMM (\textbf{c}). A run of $n$ epochs lasts $n$ times the shift of the scale.}
\label{fig:states_residence_k2-SP500-1Q}
\end{figure}

\begin{figure}[htbp]
\centering
\includegraphics[width=\textwidth,height=0.85\textheight,keepaspectratio]{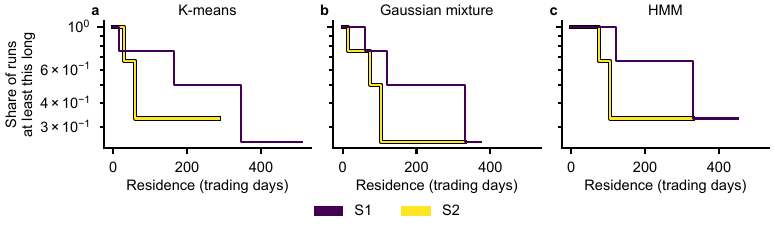}
\caption{\textbf{Residence in the states at $k = 2$, AI~basket 1Q.} Share of the runs of consecutive epochs in each state (step 1) that last at least $d$ trading days, for K-means (\textbf{a}), the Gaussian mixture (\textbf{b}) and the HMM (\textbf{c}). A run of $n$ epochs lasts $n$ times the shift of the scale.}
\label{fig:states_residence_k2-AI-1Q}
\end{figure}

\begin{figure}[htbp]
\centering
\includegraphics[width=\textwidth,height=0.85\textheight,keepaspectratio]{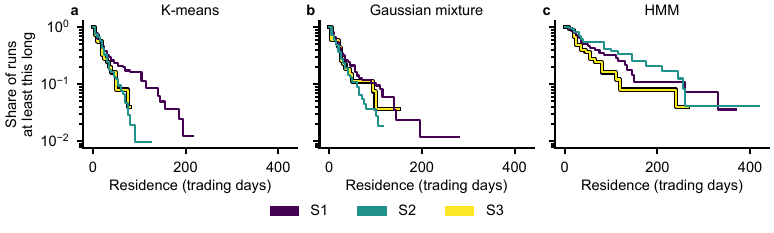}
\caption{\textbf{Residence in the states at $k = 3$, S\&P~500 1M.} Share of the runs of consecutive epochs in each state (step 1) that last at least $d$ trading days, for K-means (\textbf{a}), the Gaussian mixture (\textbf{b}) and the HMM (\textbf{c}). A run of $n$ epochs lasts $n$ times the shift of the scale.}
\label{fig:states_residence_k3-SP500-1M}
\end{figure}

\begin{figure}[htbp]
\centering
\includegraphics[width=\textwidth,height=0.85\textheight,keepaspectratio]{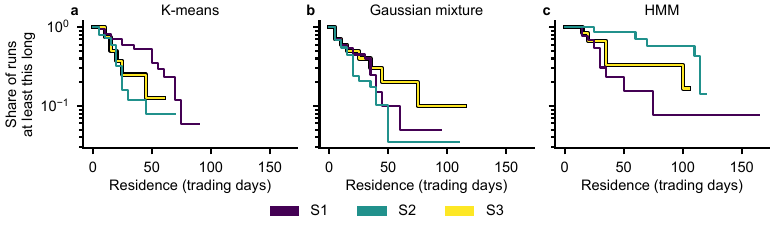}
\caption{\textbf{Residence in the states at $k = 3$, AI~basket 1M.} Share of the runs of consecutive epochs in each state (step 1) that last at least $d$ trading days, for K-means (\textbf{a}), the Gaussian mixture (\textbf{b}) and the HMM (\textbf{c}). A run of $n$ epochs lasts $n$ times the shift of the scale.}
\label{fig:states_residence_k3-AI-1M}
\end{figure}

\begin{figure}[htbp]
\centering
\includegraphics[width=\textwidth,height=0.85\textheight,keepaspectratio]{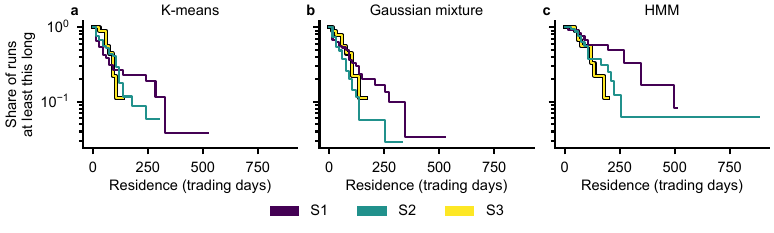}
\caption{\textbf{Residence in the states at $k = 3$, S\&P~500 1Q.} Share of the runs of consecutive epochs in each state (step 1) that last at least $d$ trading days, for K-means (\textbf{a}), the Gaussian mixture (\textbf{b}) and the HMM (\textbf{c}). A run of $n$ epochs lasts $n$ times the shift of the scale.}
\label{fig:states_residence_k3-SP500-1Q}
\end{figure}

\begin{figure}[htbp]
\centering
\includegraphics[width=\textwidth,height=0.85\textheight,keepaspectratio]{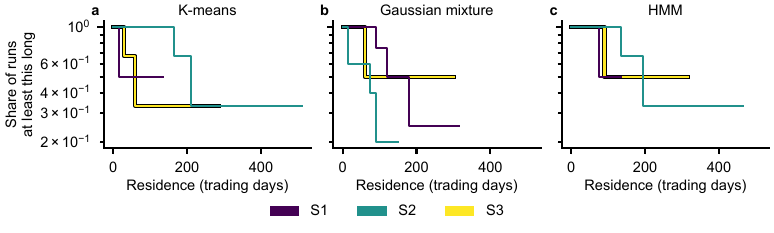}
\caption{\textbf{Residence in the states at $k = 3$, AI~basket 1Q.} Share of the runs of consecutive epochs in each state (step 1) that last at least $d$ trading days, for K-means (\textbf{a}), the Gaussian mixture (\textbf{b}) and the HMM (\textbf{c}). A run of $n$ epochs lasts $n$ times the shift of the scale.}
\label{fig:states_residence_k3-AI-1Q}
\end{figure}

\begin{figure}[htbp]
\centering
\includegraphics[width=\textwidth,height=0.85\textheight,keepaspectratio]{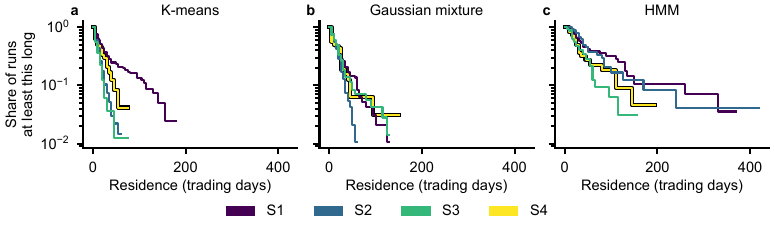}
\caption{\textbf{Residence in the states at $k = 4$, S\&P~500 1M.} Share of the runs of consecutive epochs in each state (step 1) that last at least $d$ trading days, for K-means (\textbf{a}), the Gaussian mixture (\textbf{b}) and the HMM (\textbf{c}). A run of $n$ epochs lasts $n$ times the shift of the scale.}
\label{fig:states_residence_k4-SP500-1M}
\end{figure}

\begin{figure}[htbp]
\centering
\includegraphics[width=\textwidth,height=0.85\textheight,keepaspectratio]{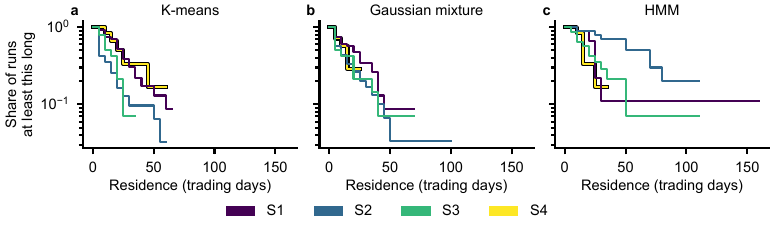}
\caption{\textbf{Residence in the states at $k = 4$, AI~basket 1M.} Share of the runs of consecutive epochs in each state (step 1) that last at least $d$ trading days, for K-means (\textbf{a}), the Gaussian mixture (\textbf{b}) and the HMM (\textbf{c}). A run of $n$ epochs lasts $n$ times the shift of the scale.}
\label{fig:states_residence_k4-AI-1M}
\end{figure}

\begin{figure}[htbp]
\centering
\includegraphics[width=\textwidth,height=0.85\textheight,keepaspectratio]{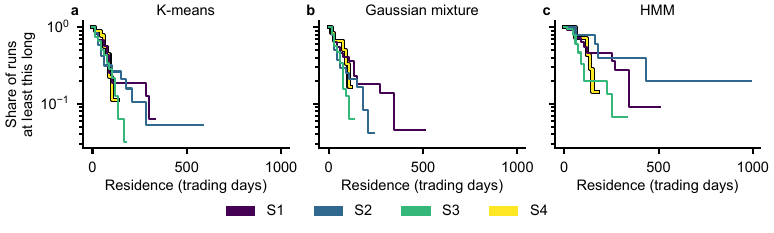}
\caption{\textbf{Residence in the states at $k = 4$, S\&P~500 1Q.} Share of the runs of consecutive epochs in each state (step 1) that last at least $d$ trading days, for K-means (\textbf{a}), the Gaussian mixture (\textbf{b}) and the HMM (\textbf{c}). A run of $n$ epochs lasts $n$ times the shift of the scale.}
\label{fig:states_residence_k4-SP500-1Q}
\end{figure}

\begin{figure}[htbp]
\centering
\includegraphics[width=\textwidth,height=0.85\textheight,keepaspectratio]{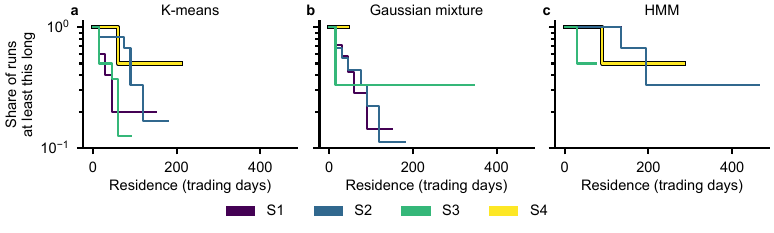}
\caption{\textbf{Residence in the states at $k = 4$, AI~basket 1Q.} Share of the runs of consecutive epochs in each state (step 1) that last at least $d$ trading days, for K-means (\textbf{a}), the Gaussian mixture (\textbf{b}) and the HMM (\textbf{c}). A run of $n$ epochs lasts $n$ times the shift of the scale.}
\label{fig:states_residence_k4-AI-1Q}
\end{figure}

We compare transition frequencies (Figs.~\ref{fig:states_transitions_k2-SP500-1M}
to~\ref{fig:states_transitions_k4-AI-1Q}), residence distributions
(Figs.~\ref{fig:states_residence_k2-SP500-1M} to~\ref{fig:states_residence_k4-AI-1Q}) and conditional
state shares (Figs.~\ref{fig:trajectories_shares_k2-SP500-1M} to~\ref{fig:trajectories_shares_k4-AI-1Q}).
The HMM estimates transition probabilities as part of its fit, so temporal order contributes directly
to its inferred visits.

An uninterrupted sequence of $T$ labels has $T-1$ adjacent pairs.
Each change starts a new run, so the number of changes is $\sum_i R_i-1$, including runs at the sample
boundaries. With three states the fraction of changes between neighbours is
\[
 \frac{n_{12}(1)+n_{21}(1)+n_{23}(1)+n_{32}(1)}{\sum_{i\ne j} n_{ij}(1)} .
\]
At step 5 we use all $T-5$ eligible pairs. The windows within each pair share no returns, but successive
pairs overlap. Only the labels at the endpoints enter the counts. Residence times instead use the full
sequence at step 1 (main text, Eqs.~\ref{eq:run-survival} and~\ref{eq:occupancy-runs}).

At 1M the principal S\&P~500 classification gives 223 runs and 222 changes. Of these changes, 83 take the market
from S1 to S2, 85 from S2 to S1, 25 from S2 to S3 and 27 from S3 to S2. At 1Q the corresponding counts
are 27, 28, 7 and 8 among 73 changes. The mixture fitted to $\mu$ alone gives 216 neighbouring changes
out of 219 at 1M and 52 out of 53 at 1Q. The counts can be reconstructed from the S\&P~500 files
\texttt{benchmark\_transitions.csv} and \texttt{benchmark\_runs.csv}.

\subsection*{S1.5 Comparison with mean correlation alone}
\begin{figure}[htbp]
\centering
\includegraphics[width=\textwidth]{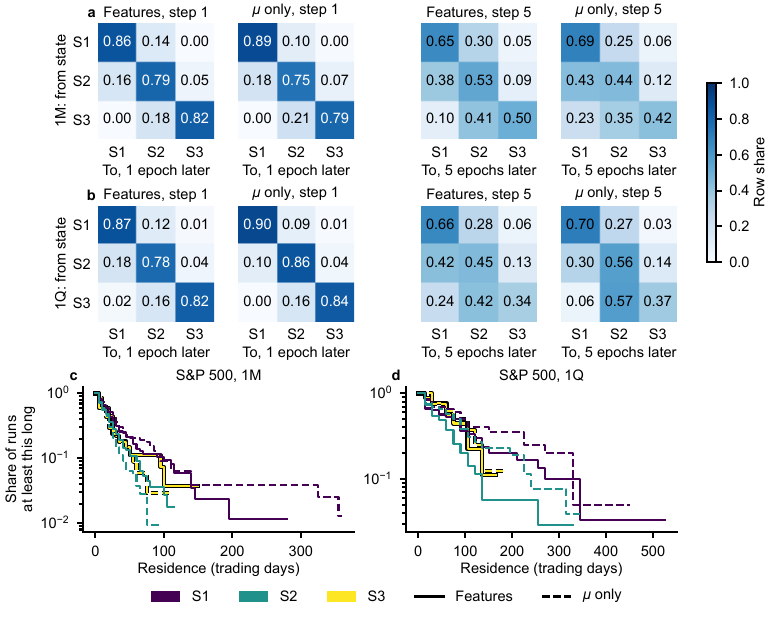}
\caption{\textbf{The principal classification against the $\mu$-only mixture, S\&P~500.} \textbf{a}, \textbf{b}, Row shares of the transitions between the states of the Gaussian mixture ($k = 3$) of the twelve features (Features) and of the Gaussian mixture of $\mu$ alone ($\mu$ only) at steps 1 and 5, every pair of epochs, at 1M (\textbf{a}) and 1Q (\textbf{b}). \textbf{c}, \textbf{d}, Share of the runs of consecutive epochs in each state that last at least as long as the horizontal axis, features solid and $\mu$ only dashed, at 1M (\textbf{c}) and 1Q (\textbf{d}); the runs at the ends of the sample are included. The $\mu$-only mixture is the one of the VIX check, its states numbered by mean $\mu$ and sized by its own fit (Supplementary Tables~\ref{tab:benchmark-dynamics} and~\ref{tab:benchmark-conditions}).}
\label{fig:benchmark}
\end{figure}

We compare the principal classification with the mixture fitted to $\mu$ alone at $k=3$ separately
for the S\&P~500 panel and the AI basket (main text, Section~\ref{sec:mu-bins}).
Table~\ref{tab:benchmark-dynamics} and Fig.~\ref{fig:benchmark} describe the dynamics.
Table~\ref{tab:benchmark-conditions} gives the condition and episode counts. The fits determine their
own state sizes. Paired intervals resample contributions to each statistic with both sets of labels and
the dates fixed. For pair statistics we form contributions before sampling blocks, so a block boundary
creates no artificial transition.

As a check on the choice of comparator, ranking epochs by $\mu$ and dividing them into groups matching
the sizes of the principal states gave the same labels as the mixture fitted to $\mu$ alone for 92\%
of monthly and 94\% of quarterly S\&P~500 epochs. Persistence and F1 were similar. We report a single
mixture comparator throughout. The repository tables named \texttt{benchmark\_*.csv} give the counts
and denominators for that comparison.

\subsection*{S1.6 VIX validation and earlier fits}
Tables~\ref{tab:f1-all-1M} and~\ref{tab:f1-all-1Q} compare classifications based on the twelve
features and on $\mu$ alone for the S\&P~500 panel. The VIX threshold refers to the final trading day
of each epoch and is independent of the drawdown rule. The AI basket has no corresponding VIX test.

Table~\ref{tab:oos} reports the yearly refits and the single split at the start of 2018. We pool
predictions over completed test windows before computing precision, recall and F1. The paired
walk-forward intervals for the difference in F1 span zero at both scales. The in-sample column applies
the original fits to the same test dates so that the evaluation period is common to both comparisons.

\subsection*{S1.7 Continuous score and Granger tests}
\begin{figure}[htbp]
\centering
\includegraphics[width=\textwidth,height=0.85\textheight,keepaspectratio]{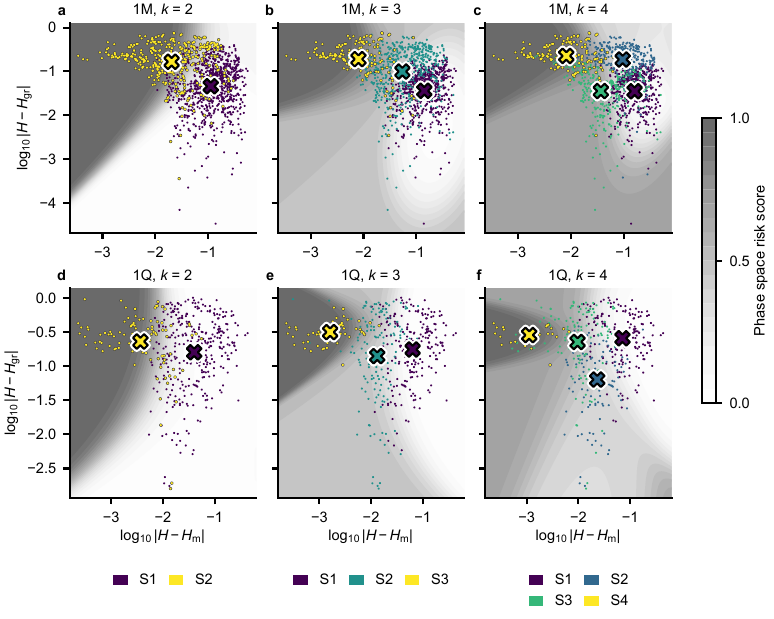}
\caption{\textbf{The risk score over the phase space at $k = 2$, 3 and 4, S\&P~500.} Phase-space risk score over the plane at 1M (\textbf{a}--\textbf{c}) and 1Q (\textbf{d}--\textbf{f}) from the states of the Gaussian mixture at $k = 2$ (\textbf{a}, \textbf{d}), 3 (\textbf{b}, \textbf{e}) and 4 (\textbf{c}, \textbf{f}). One Gaussian per state, weighted by the share of epochs in that state, gives the probability of each state at every position. The score is the expected state with state S$i$ weighted by $(i - 1)/(k - 1)$, from 0 for S1 to 1 for Sk; it is not a calibrated probability of a crisis. Points are epochs coloured by state and crosses are the state means. Panels \textbf{b} and \textbf{e} are Fig.~\ref{fig:risk-score} of the main text.}
\label{fig:risk_score_map-SP500}
\end{figure}

\begin{figure}[htbp]
\centering
\includegraphics[width=\textwidth,height=0.85\textheight,keepaspectratio]{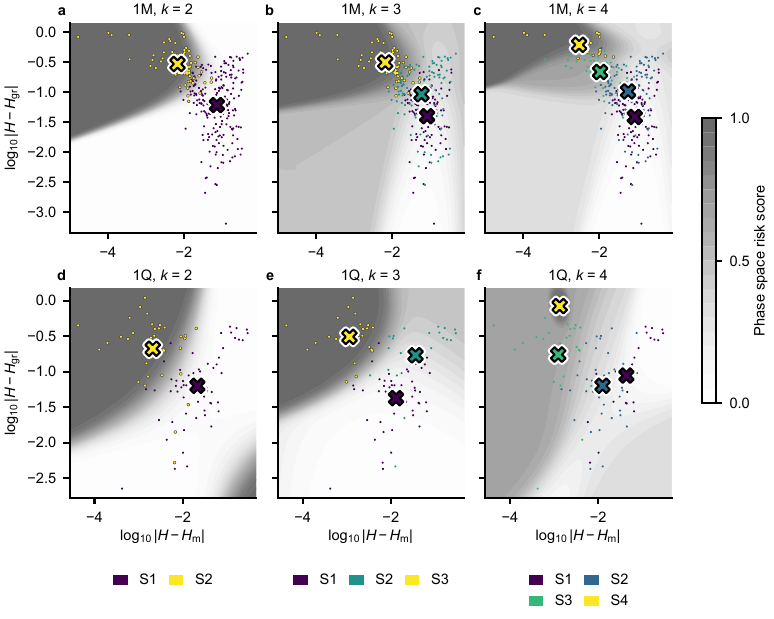}
\caption{\textbf{The risk score over the phase space at $k = 2$, 3 and 4, AI~basket.} Phase-space risk score over the plane at 1M (\textbf{a}--\textbf{c}) and 1Q (\textbf{d}--\textbf{f}) from the states of the Gaussian mixture at $k = 2$ (\textbf{a}, \textbf{d}), 3 (\textbf{b}, \textbf{e}) and 4 (\textbf{c}, \textbf{f}). One Gaussian per state, weighted by the share of epochs in that state, gives the probability of each state at every position. The score is the expected state with state S$i$ weighted by $(i - 1)/(k - 1)$, from 0 for S1 to 1 for Sk; it is not a calibrated probability of a crisis. Points are epochs coloured by state and crosses are the state means.}
\label{fig:risk_score_map-AI}
\end{figure}

\begin{figure}[htbp]
\centering
\includegraphics[width=\textwidth,height=0.85\textheight,keepaspectratio]{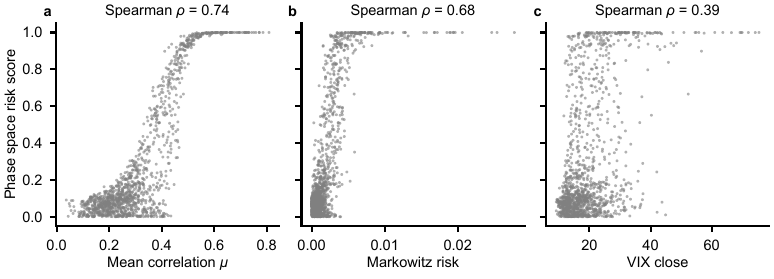}
\caption{\textbf{The risk score against the mean correlation, portfolio risk and the VIX at $k = 2$, S\&P~500 1M.} Phase-space risk score of each epoch against its mean correlation $\mu$ (\textbf{a}), the risk of its minimum-variance (Markowitz) portfolio (\textbf{b}) and the VIX close on its last trading day (\textbf{c}), with Spearman's $\rho$.}
\label{fig:risk_score_scatter_k2-SP500-1M}
\end{figure}

\begin{figure}[htbp]
\centering
\includegraphics[width=\textwidth,height=0.85\textheight,keepaspectratio]{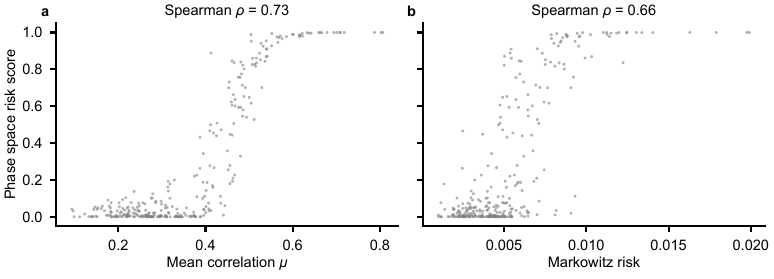}
\caption{\textbf{The risk score against the mean correlation and portfolio risk at $k = 2$, AI~basket 1M.} Phase-space risk score of each epoch against its mean correlation $\mu$ (\textbf{a}) and the risk of its minimum-variance (Markowitz) portfolio (\textbf{b}), with Spearman's $\rho$.}
\label{fig:risk_score_scatter_k2-AI-1M}
\end{figure}

\begin{figure}[htbp]
\centering
\includegraphics[width=\textwidth,height=0.85\textheight,keepaspectratio]{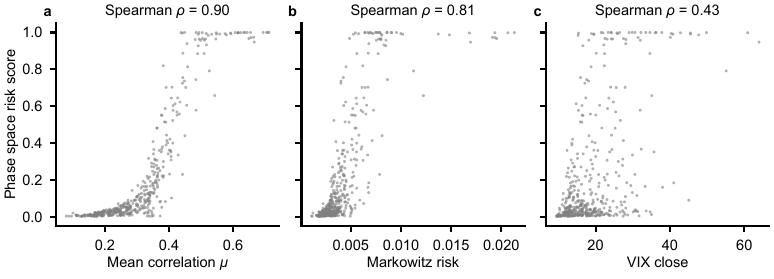}
\caption{\textbf{The risk score against the mean correlation, portfolio risk and the VIX at $k = 2$, S\&P~500 1Q.} Phase-space risk score of each epoch against its mean correlation $\mu$ (\textbf{a}), the risk of its minimum-variance (Markowitz) portfolio (\textbf{b}) and the VIX close on its last trading day (\textbf{c}), with Spearman's $\rho$.}
\label{fig:risk_score_scatter_k2-SP500-1Q}
\end{figure}

\begin{figure}[htbp]
\centering
\includegraphics[width=\textwidth,height=0.85\textheight,keepaspectratio]{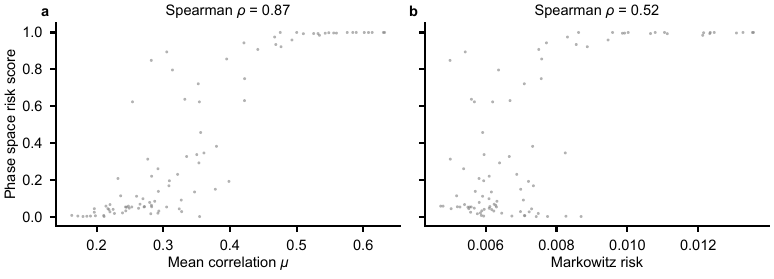}
\caption{\textbf{The risk score against the mean correlation and portfolio risk at $k = 2$, AI~basket 1Q.} Phase-space risk score of each epoch against its mean correlation $\mu$ (\textbf{a}) and the risk of its minimum-variance (Markowitz) portfolio (\textbf{b}), with Spearman's $\rho$.}
\label{fig:risk_score_scatter_k2-AI-1Q}
\end{figure}

\begin{figure}[htbp]
\centering
\includegraphics[width=\textwidth,height=0.85\textheight,keepaspectratio]{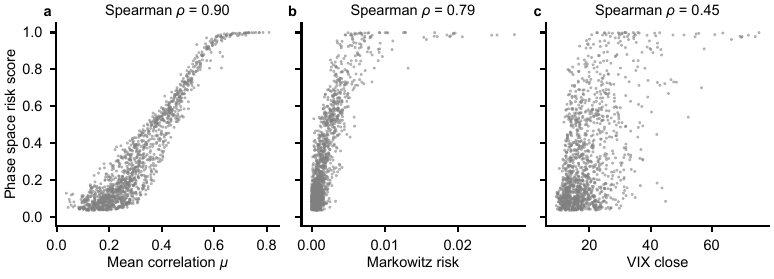}
\caption{\textbf{The risk score against the mean correlation, portfolio risk and the VIX at $k = 3$, S\&P~500 1M.} Phase-space risk score of each epoch against its mean correlation $\mu$ (\textbf{a}), the risk of its minimum-variance (Markowitz) portfolio (\textbf{b}) and the VIX close on its last trading day (\textbf{c}), with Spearman's $\rho$.}
\label{fig:risk_score_scatter_k3-SP500-1M}
\end{figure}

\begin{figure}[htbp]
\centering
\includegraphics[width=\textwidth,height=0.85\textheight,keepaspectratio]{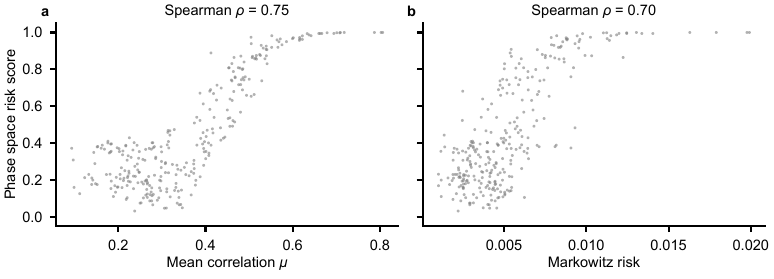}
\caption{\textbf{The risk score against the mean correlation and portfolio risk at $k = 3$, AI~basket 1M.} Phase-space risk score of each epoch against its mean correlation $\mu$ (\textbf{a}) and the risk of its minimum-variance (Markowitz) portfolio (\textbf{b}), with Spearman's $\rho$.}
\label{fig:risk_score_scatter_k3-AI-1M}
\end{figure}

\begin{figure}[htbp]
\centering
\includegraphics[width=\textwidth,height=0.85\textheight,keepaspectratio]{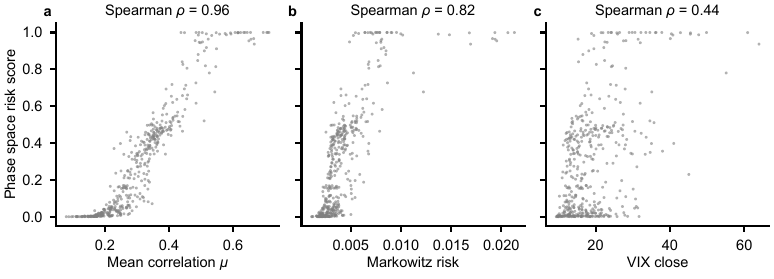}
\caption{\textbf{The risk score against the mean correlation, portfolio risk and the VIX at $k = 3$, S\&P~500 1Q.} Phase-space risk score of each epoch against its mean correlation $\mu$ (\textbf{a}), the risk of its minimum-variance (Markowitz) portfolio (\textbf{b}) and the VIX close on its last trading day (\textbf{c}), with Spearman's $\rho$.}
\label{fig:risk_score_scatter_k3-SP500-1Q}
\end{figure}

\begin{figure}[htbp]
\centering
\includegraphics[width=\textwidth,height=0.85\textheight,keepaspectratio]{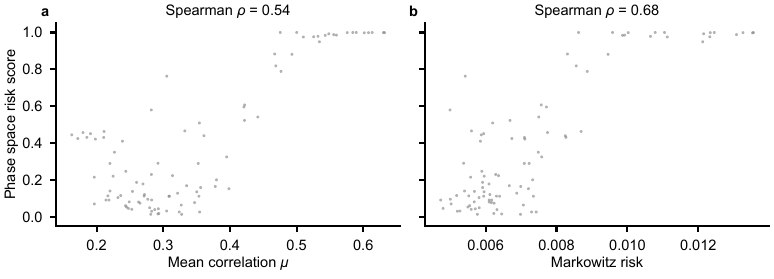}
\caption{\textbf{The risk score against the mean correlation and portfolio risk at $k = 3$, AI~basket 1Q.} Phase-space risk score of each epoch against its mean correlation $\mu$ (\textbf{a}) and the risk of its minimum-variance (Markowitz) portfolio (\textbf{b}), with Spearman's $\rho$.}
\label{fig:risk_score_scatter_k3-AI-1Q}
\end{figure}

\begin{figure}[htbp]
\centering
\includegraphics[width=\textwidth,height=0.85\textheight,keepaspectratio]{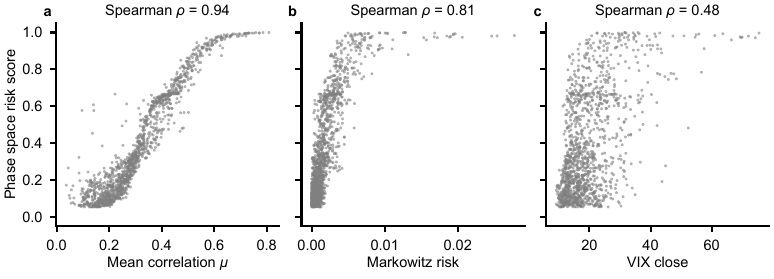}
\caption{\textbf{The risk score against the mean correlation, portfolio risk and the VIX at $k = 4$, S\&P~500 1M.} Phase-space risk score of each epoch against its mean correlation $\mu$ (\textbf{a}), the risk of its minimum-variance (Markowitz) portfolio (\textbf{b}) and the VIX close on its last trading day (\textbf{c}), with Spearman's $\rho$.}
\label{fig:risk_score_scatter_k4-SP500-1M}
\end{figure}

\begin{figure}[htbp]
\centering
\includegraphics[width=\textwidth,height=0.85\textheight,keepaspectratio]{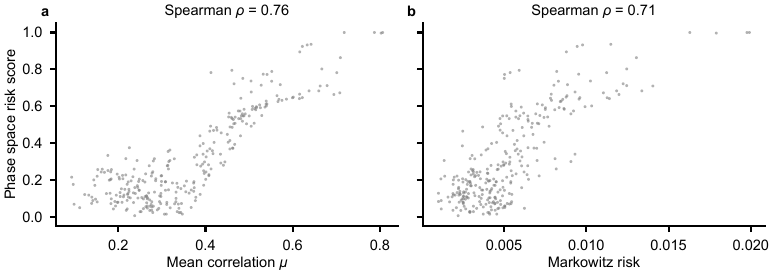}
\caption{\textbf{The risk score against the mean correlation and portfolio risk at $k = 4$, AI~basket 1M.} Phase-space risk score of each epoch against its mean correlation $\mu$ (\textbf{a}) and the risk of its minimum-variance (Markowitz) portfolio (\textbf{b}), with Spearman's $\rho$.}
\label{fig:risk_score_scatter_k4-AI-1M}
\end{figure}

\begin{figure}[htbp]
\centering
\includegraphics[width=\textwidth,height=0.85\textheight,keepaspectratio]{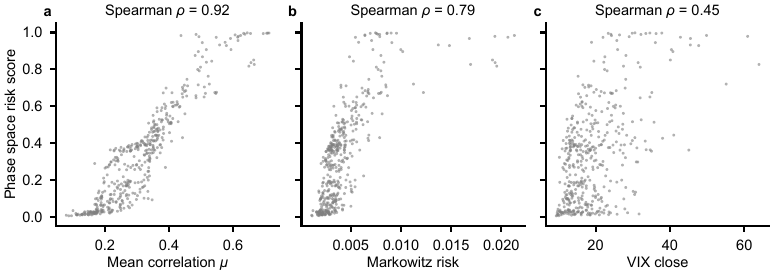}
\caption{\textbf{The risk score against the mean correlation, portfolio risk and the VIX at $k = 4$, S\&P~500 1Q.} Phase-space risk score of each epoch against its mean correlation $\mu$ (\textbf{a}), the risk of its minimum-variance (Markowitz) portfolio (\textbf{b}) and the VIX close on its last trading day (\textbf{c}), with Spearman's $\rho$.}
\label{fig:risk_score_scatter_k4-SP500-1Q}
\end{figure}

\begin{figure}[htbp]
\centering
\includegraphics[width=\textwidth,height=0.85\textheight,keepaspectratio]{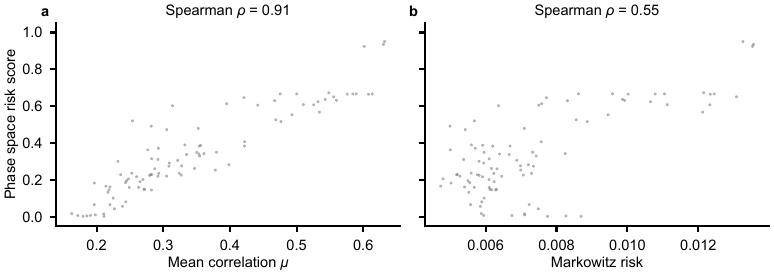}
\caption{\textbf{The risk score against the mean correlation and portfolio risk at $k = 4$, AI~basket 1Q.} Phase-space risk score of each epoch against its mean correlation $\mu$ (\textbf{a}) and the risk of its minimum-variance (Markowitz) portfolio (\textbf{b}), with Spearman's $\rho$.}
\label{fig:risk_score_scatter_k4-AI-1Q}
\end{figure}

The score maps and scatter plots (Figs.~\ref{fig:risk_score_map-SP500}
to~\ref{fig:risk_score_scatter_k4-AI-1Q}) use the Gaussian mixture at each $k$. For the S\&P~500
panel we test whether including one to four lags of the VIX improves the fit of the score given its
own lags and a constant, and reverse the roles of the two series. The score uses full-sample labels.

\textbf{Timing of the score and the VIX.} Table~\ref{tab:granger} gives the two directions of the Granger
tests for the S\&P~500 at $k=3$, starting with the first epoch and retaining every fifth epoch. At 1M the
test of lagged VIX values in the score equation gives $F=12.2$ at one lag and $p<0.001$ at each order from
one to four. In the opposite direction all four $p$-values exceed 0.66. We applied Holm's adjustment to
the 48 tests in levels at this starting position (two directions, four lag orders, three state counts and
two scales). The largest adjusted $p$-value for the four monthly tests of the VIX in the score equation at
$k=3$ was 0.0222.

We examined starting positions and transformations separately using unadjusted tests at $k=3$. At 1M the
same direction of association holds at the 5\% level for all four lag orders starting at each of the first
five epochs. It also holds at the original starting position when we difference both thinned series or
replace the VIX by its logarithm.

At 1Q the original sequence contains 86 observations before allowing for lags. For the VIX in the score
equation the smallest $p$-value is 0.085, and for the score in the VIX equation it is 0.32. Starting with
the second epoch instead gives $p<0.001$ for the VIX in the score equation at one and two lags. Starting
with the third, fourth or fifth epoch gives no rejection at 5\% in either direction. At the original
starting position, first differences give $p=0.048$ for the VIX at one lag only, and using the logarithm
of the VIX gives no rejection. These overlapping choices of starting position probe sensitivity to sampling
and cannot be counted as independent replications.

\subsection*{S1.8 Sensitivity to revised prices}
A repeat download on 24 December 2026 provides a check on the
effect of revisions to adjusted closing prices (main text, Section~\ref{sec:discussion-limits}). The
largest absolute change in $\mu$ across the panels and scales was $2.4\times10^{-5}$. After refitting the
principal classification, the fractions of labels unchanged at 1M and 1Q were respectively 99.8\% and 76\% for
the S\&P~500, 97.9\% and 100\% for the AI basket, and 89\% and 77\% for the dot-com basket. These figures
compare two versions of the inputs for the same epochs. They describe a different source of variation
from changing the initialisation of a fit on fixed data.

For the S\&P~500 at 1Q, the first six components accounted for 94.89\% of the variance in the original data
and 95.02\% in the revised data. The 95\% rule therefore retained seven components in the original fit and
six in the repeat fit. When the repeat fit retained seven components, agreement with the original labels
rose from 76\% to 95\%. With the selection rule unchanged, F1 against the VIX criterion fell from 0.533 to
0.472, while the mixture fitted to $\mu$ alone gave 0.517 in both versions. The paper reports the original
data throughout. The comparison is recorded in the repository's methodology documentation.

\section*{Supplementary Note 2: construction and comparison of the equity baskets}
\subsection*{S2.1 AI basket}
We screened US-listed stocks and American depositary receipts in Nasdaq's screener with a market
capitalisation of at least \$1 billion at screening. We excluded known initial public offerings after
2020. The core tier comprises semiconductors and semiconductor equipment together with Microsoft,
Alphabet, Amazon, Meta, Oracle and IBM. The growth tier covers communication equipment, computer
hardware, electronic components, electrical equipment and parts, and independent power producers.
The software tier covers infrastructure software, including some payments firms.

Among eligible securities passing the price screen we retained one share class per company and selected
the 100 stocks with the highest mean daily dollar volume in December 2020. Daily dollar volume is trading
volume times the closing price before dividend adjustment. Table~\ref{tab:ai-basket} gives counts by
tier and industry, including the numbers shared with the S\&P~500 panel. The basket contains 32 core,
29 growth and 39 software stocks. The files \texttt{AI\_universe.csv} and \texttt{SP500\_universe.csv}
identify individual constituents and the 36 common stocks.

\subsection*{S2.2 Dot-com basket}
We applied the same capitalisation threshold to US-listed equities and depositary receipts with a
listing history dating to 1995 or earlier. The sixteen eligible industries cover application and
infrastructure software, information technology services, semiconductors, semiconductor equipment
and materials, communication equipment, computer hardware, consumer electronics, electronic components,
electronics and computer distribution, scientific and technical instruments, solar, internet content
and information, internet retail, telecommunication services, and electronic gaming and multimedia.

Of 200 candidates, 73 had no prices in the period, 25 had incomplete histories and one exceeded the
daily return threshold. Of the remaining 101 we selected the 100 with the highest mean daily dollar
volume in December 1995, retaining one share class per company. The universe record is
\texttt{TECH\_DOTCOM\_universe.csv}. Only two selected stocks carry internet industry labels.

\subsection*{S2.3 Historical eligibility and liquidity}
Both screens use listings, industry classifications and capitalisations available at screening in 2026.
They omit firms that disappeared from the listings and cannot reconstruct the investment opportunities
of each era. A security's recorded price history can include a predecessor business. The ranking dates
refer to historical trading activity, and the industry categories provide only an approximation to
economic exposure.

The dot-com screen has no liquidity floor. In December 1995, 18 selected stocks traded less than
\$1 million a day on average, with a minimum of \$37 thousand. Monthly mean correlation is 0.219 with
these stocks and 0.248 without them (0.344 and 0.378 over 2001--02). In the full basket, the first
principal component correlates with $\mu$ at $r=0.98$ at both scales. The 349 monthly and 114 quarterly
epochs use conditions dated on the S\&P~500 index (main text, Section~\ref{sec:methods-conditions}).

\subsection*{S2.4 Financial profiles of the AI states}
We report the profiles in the order S1, S2 and S3.
At 1M the respective sample sizes are 104, 120 and 67 epochs. Mean GARCH volatility is 0.034, 0.037 and
0.048, mean Markowitz risk is 0.0038, 0.0046 and 0.0088, and mean panel index return over the final five trading
days is 0.0017, 0.0048 and $-0.0032$. At 1Q the sample sizes are 47, 23 and 24 epochs. Mean GARCH volatility
is 0.059, 0.064 and 0.076, mean Markowitz risk is 0.0060, 0.0069 and 0.0107, and mean panel index return over
the final 15 trading days is 0.0070, 0.0128 and 0.0032. The return here refers to the basket's mean price.
We use the S\&P~500 index to date conditions in both panels.

\subsection*{S2.5 Shared epochs and joint occupancy}
We match the two sequences by both epoch boundaries after fitting each panel
(main text, Table~\ref{tab:joint-states}). The 1M epochs end between 17 February 2021 and 24 November
2026 and the 1Q epochs between 21 April 2021 and 9 November 2026. In the order normal, run-up, crisis and
recovery, the counts are 73, 93, 54 and 69 at 1M and 21, 27, 24 and 21 at 1Q. Two monthly epochs and one quarterly
epoch remain unclassified. The joint S3 counts for the 2022 decline and the tariff shock are 18 of 43 and
5 of 11 at 1M. At 1Q the AI basket occupies S3 in 16 of 18 epochs of the 2022 decline and the S\&P~500 in
eight, all eight shared. The four quarterly visits of each panel to S3 during the tariff shock also coincide.

\subsection*{S2.6 Crises and pre-crisis run-ups}
\textbf{Pairs within crises.} For each panel we retain pairs starting in its own S3 with both endpoints
five shifts apart in the same uninterrupted crisis episode. This excludes pairs that cross an episode
boundary from the numerator and denominator. At 1M the AI basket ends in S3 in 30 of 31 eligible pairs
and the S\&P~500 in 9 of 14. At 1Q the corresponding counts are 11 of 11 and 3 of 3. The two windows of a
pair share no returns, but successive pairs overlap. All eligible quarterly pairs come from the 2022
decline. Across all conditions the main text also reports step-5 counts without the episode
restriction, including pairs crossing boundaries.

\textbf{AI run-ups.} At 1M seven of 45 epochs in the run-up before the 2022 decline lie in S3, with end
dates from 10 March to 11 June 2021. Seven of 48 before the tariff shock lie in S3, with end dates from
16 August to 30 September 2024. The first set includes three negative five-day returns and the second
includes one. At 1Q the two run-ups contain 12 and 15 epochs, respectively, all in S1 or S2.

\subsection*{S2.7 Historical comparison and residence times}

\begin{figure}[htbp]
\centering
\includegraphics[width=\textwidth,height=0.85\textheight,keepaspectratio]{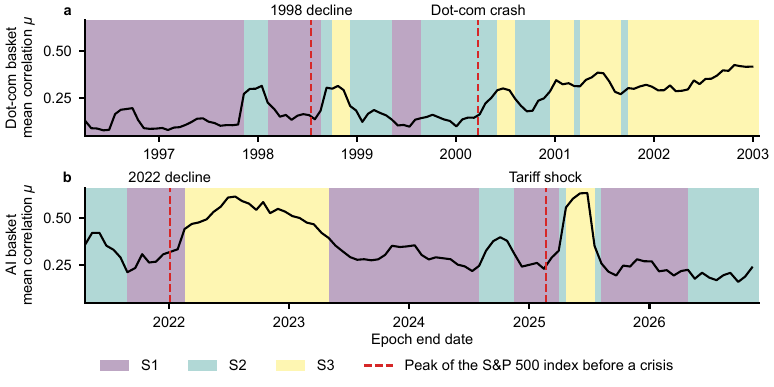}
\caption{\textbf{The dot-com and AI baskets at 1Q.} Mean correlation $\mu$ of the dot-com basket (\textbf{a}) and the AI basket (\textbf{b}) at the last trading day of each epoch, with the background coloured by the state of each basket's own Gaussian mixture; dashed lines mark the peaks of the S\&P~500 index before each crisis of the era. As Fig.~\ref{fig:bubbles} at 1Q.}
\label{fig:bubbles_timeline-AI-1Q}
\end{figure}

\textbf{Timing of the dot-com states.} Table~\ref{tab:bubbles} reports the state shares by condition
and Fig.~\ref{fig:bubbles_timeline-AI-1Q} shows the quarterly comparison. At 1M the run-up before the
1998 decline contains 48 epochs ending from 4 August 1997 to 10 July 1998. Its five S3 epochs end between
28 October and 25 November 1997. The 49 epochs ending from 13 April 1999 to 23 March 2000 contain no S3.
The subsequent decline accounts for 99 of the 103 monthly crisis epochs in S3. Of 17 monthly recovery
epochs, nine follow the 1998 decline and eight end between 8 November and 31 December 2002. All eight
of the latter fall in S3. The sample ends before the index regains its March 2000 peak. At 1Q both
recovery epochs follow the 1998 decline. These samples give little basis for comparing recoveries.

\textbf{Runs in S3.} At step 1 the dot-com basket remains in S3 in 106 of 119 eligible pairs at 1M
and 34 of 38 at 1Q. The median duration of its S3 runs is 25 and 60 trading days, respectively.
Both sequences end in S3, so the final run at each scale is truncated. For the AI basket the median
at 1Q is 180 trading days, the midpoint of just two durations, 60 and 300 trading days. The basket
also ends in S3 at 1M. We retain runs at the sample boundaries throughout.

\section*{Supplementary Note 3: numerical accuracy of financial risk measures}
\subsection*{S3.1 Minimum-variance portfolio estimation}
The sample covariance matrix is singular because there are fewer days than stocks. A long-only
portfolio of zero in-sample variance exists if the simplex of admissible weights intersects the null
space of the covariance matrix. A linear-programming feasibility check finds such a portfolio in 261 of
1299 monthly S\&P~500 epochs (20\%) and 44 of 349 monthly dot-com epochs (13\%). None occurs in the AI
basket or in any quarterly panel.

In the feasible zero-variance cases the SCS solver stops at its tolerance and reports standard deviations
up to 0.0012. Against an interior-point solution from Clarabel, SCS overstates risk by more than 5\% in
a third of the remaining monthly S\&P~500 epochs. The two estimates have Spearman correlation of at least
0.998 for the AI basket and for all quarterly panels. Numerical agreement concerns the in-sample optimum
and gives no assurance about the realised risk of these weights outside the estimation window.

\subsection*{S3.2 GARCH estimation}
The monthly S\&P~500 GARCH(1,1) fit ends at the initial parameter values ($a=0.2$, $a+b=0.9$ in the
notation of the main text). Estimation on percentage returns from several starting points increases
the log-likelihood by 0.49 on a common scale and changes conditional volatility by at most 7.2\%.
The nine monthly walk-forward fits also end at their starting values. For the quarterly dot-com basket,
$a=0$ and $b=1$, so conditional variance increases by a constant at each step.

\subsection*{S3.3 Sensitivity of the classifications}
The manuscript reports the estimates from the primary pipeline. The following checks used cached
features and were performed separately. Refitting the S\&P~500 classification with the alternative
Markowitz and GARCH estimates retains 97.0\% of monthly labels and 99.3\% of quarterly labels.
Monthly F1 against the VIX changes from 0.645 to 0.629, compared with 0.453 for the mixture fitted
to $\mu$ alone. All eight monthly crises still reach S3. The paired out-of-sample F1 differences
change at the second decimal place and their intervals still include zero.

With the alternative Markowitz estimates the AI basket retains 99.0\% of its monthly labels and all
quarterly labels. The dot-com basket retains all labels at both scales.

\section*{Supplementary Note 4: network geometry and persistent homology}
We use the same distances $d_{ij}=\sqrt{2(1-C_{ij})}$ in two constructions (main text,
Section~\ref{sec:methods-features}). The network measures use a single connected graph. The persistence
measures use the sequence of graphs obtained as the distance threshold increases over all pairs.

\subsection*{S4.1 Network entropy}
Let $P(k)$ be the fraction of vertices of degree $k$ in the minimum spanning tree augmented by edges with
$C_{ij}\geq0.65$. Sampling one end of a uniformly chosen edge weights vertices in proportion to their degree.
At a vertex of degree $k$ there are $k-1$ other edges. The remaining-degree distribution and its entropy are
\[
 q_{k-1}=\frac{kP(k)}{\sum_j jP(j)},\qquad
 H_{\mathrm{net}}=-\sum_{r:q_r>0}q_r\ln q_r .
\]
Only the presence of edges enters this measure.

\subsection*{S4.2 Communication efficiency}
Give each edge $e=(i,j)$ length $w_e=d_{ij}$. Write $\ell_{ij}$ for the minimum sum of lengths along a path
from $i$ to $j$. We average the reciprocal length over ordered pairs of distinct vertices,
\[
 E=\frac{1}{N(N-1)}\sum_{\substack{i\ne j\\0<\ell_{ij}<\infty}}\frac{1}{\ell_{ij}} .
\]
A zero or infinite path length contributes zero under this convention.

\subsection*{S4.3 Forman--Ricci curvature}
For unit vertex weights and an edge $e=(i,j)$ of positive weight, define
$A_i=\sum_{f\ni i}w_f^{-1/2}$. The edge curvature can be written as
\[
 F_e=2-\sum_{\substack{f\ni i\\f\ne e}}\sqrt{w_e/w_f}
       -\sum_{\substack{f\ni j\\f\ne e}}\sqrt{w_e/w_f}
     =4-\sqrt{w_e}(A_i+A_j).
\]
The second expression includes $e$ once at each endpoint. We average $F_e$ over edges, excluding weights at
or below $10^{-12}$ from both the sums and the average.

\subsection*{S4.4 Zero-dimensional persistence}
At threshold $t$ we connect every pair with $d_{ij}\leq t$. All vertices enter at zero. An edge joining two
previously separate components ends one component's lifetime. Processing edges in increasing order and retaining
only such mergers constructs a minimum spanning tree. The multiset of finite death times is therefore the
multiset of tree edge lengths, including multiplicities in the event of ties. We compute the diagram with
Ripser, omit the component that survives indefinitely and discard lifetimes at or below $10^{-12}$.
For the remaining lengths $d_j$, persistent entropy is
\[
 H_{\mathrm{pers}}=-\sum_j p_j\ln p_j,\qquad p_j=d_j\big/\sum_\ell d_\ell .
\]

\subsection*{S4.5 First persistence landscape}
A bar $[0,d_j]$ contributes the tent $f_j(t)=\max\{0,\min(t,d_j-t)\}$. At fixed $t$ the tent height is
non-decreasing in $d_j$, so the first landscape $L(t)=\max_j f_j(t)$ equals the tent of the longest bar,
of length $d_*=\max_j d_j$. By symmetry,
\[
 \|L\|_1=2\int_0^{d_*/2}t\,dt=\frac{d_*^2}{4},\qquad
 \|L\|_2=\left(2\int_0^{d_*/2}t^2\,dt\right)^{1/2}=\sqrt{\frac{d_*^3}{12}} .
\]
These are the continuous norms. The computation approximates both integrals by the trapezoidal rule on
512 equally spaced points from zero to $d_*$. An empty set of retained bars gives zero for all three
persistence measures. Both norms increase monotonically with $d_*$ and hence give the same ranking.

\section*{Supplementary Note 5: market conditions and episodes}
\subsection*{S5.1 Historical chronology}
We use the S\&P~500 closing index from 3 January 1995 for all panels. For a non-nested decline we
measure the preceding rise from the first trading day on or after the date twelve months before the
peak. The peak itself belongs to the crisis. Recovery begins after the trough and excludes the day
on which the index regains the peak. A nested recovery takes its own label until its corresponding
peak is regained, after which the earlier recovery can resume.

The S\&P~500 sample intersects eight crises. The first began at the peak of 24 March 2000, before our panel,
and continued to the 2002 bear-market low. The 2010 flash crash and 2011 US downgrade are nested in the recovery
from the Lehman collapse. The remaining episodes occurred in 2018, 2020, 2022 and 2025. The index regained its
2000 peak on 30 May 2007, leaving only the months from June 2007 for the run-up before the Lehman collapse.
The dot-com panel includes the 1998 decline and the dot-com decline, with peaks on 17 July 1998 and 24 March 2000.
The latter run-up covers March 1999 to March 2000. The sample ends during the subsequent recovery.

\subsection*{S5.2 Classification of overlapping windows}
Daily labels and epoch labels refer to different time intervals. A single crisis day takes precedence
over all other days in a window. For other conditions a strict majority is required. If two episodes
of the selected condition fall within a window, the episode with more assigned days supplies its name.
Four monthly and one quarterly S\&P~500 epochs lack a condition label. We include these observations in
the state totals and exclude them from shares conditional on a named condition.

We revised the chronology after examining the first results. Lowering the required rise from 20\% to 15\%
included the run-ups before the Lehman collapse and 2018 (15.9\% and 16.8\%). Allowing nested crises separated
the 2010 and 2011 declines from the surrounding recovery. The original majority rule missed COVID at 1Q, and
the earlier definition left drawdowns of at least 10\% outside the named conditions unclassified. Extending
the index history back to 1995 moved the start of the first crisis from January 2001 to the preceding peak.
The overlap rule retains the short COVID decline at 1Q, but an assigned crisis window can end after the
historical trough. The first and last states in an episode refer to assigned windows. For a recovery
interrupted by nested crises, the endpoint is the last window of its final segment.

\subsection*{S5.3 Quarterly crisis and recovery episodes}
Table~\ref{tab:quarterly-episodes} gives the quarterly counterpart of main-text
Table~\ref{tab:episodes-monthly}. The two classifications reach S3 in the same six crises. The number
of crisis epochs in S3 agrees in six of eight episodes, including the two with no visits to S3. The
differences in 2022 and during the tariff shock account for the three additional quarterly crisis epochs
assigned to S3 by the twelve features.

\subsection*{S5.4 Persistence within uninterrupted episodes}
We count a pair only if both endpoints and the intervening epochs belong
to a single uninterrupted crisis. At 1Q only 14 of the 43 crisis epochs in S3 can start such a pair five
shifts apart. All 14 pairs end in S3. Successive pairs can share observations, and the restriction excludes
the final five epochs of each crisis as starting points. The observed fraction of one consequently has
limited support. Across all conditions without this restriction, 17 of 50 quarterly S3 epochs have an S3
endpoint five shifts later.

\subsection*{S5.5 Sensitivity to individual crises}
We remove the same episode from both classifications and recompute the
difference in the fraction of crisis epochs in S3. At 1M the observed part of the dot-com decline contributes
16 S3 epochs for the twelve features and none for the mixture fitted to $\mu$ alone. Its omission leaves
86 against 89 of 196 epochs. At 1Q the difference remains positive under each omission and ranges from
0.9 to 3.4 percentage points. The exercise changes the weighting of the historical episodes while holding
the original labels fixed.

\clearpage
\section*{Supplementary tables}
\begin{table}[ht]
\caption{Precision, recall and F1 of the state with the highest mean correlation (Sk) against the stress epochs (VIX close above 30 on the epoch's last trading day) of the S\&P~500 at 1M for every clustering algorithm and number of states $k$, with the states clustered from the twelve features or from $\mu$ alone.}\label{tab:f1-all-1M}
\begin{tabular*}{\textwidth}{@{\extracolsep\fill}llrrrr}
\toprule
$k$ & Algorithm & Precision & Recall & F1 (features) & F1 ($\mu$) \\
\midrule
2 & K-means & 0.219 & 0.764 & 0.341 & 0.337 \\
2 & Gaussian mixture & 0.287 & 0.878 & 0.433 & 0.343 \\
2 & HMM & 0.254 & 0.935 & 0.399 & 0.318 \\
3 & K-means & 0.517 & 0.488 & 0.502 & 0.400 \\
3 & Gaussian mixture & 0.582 & 0.724 & 0.645 & 0.453 \\
3 & HMM & 0.360 & 0.846 & 0.505 & 0.340 \\
4 & K-means & 0.526 & 0.415 & 0.464 & 0.466 \\
4 & Gaussian mixture & 0.524 & 0.626 & 0.570 & 0.485 \\
4 & HMM & 0.410 & 0.699 & 0.517 & 0.483 \\
\bottomrule
\end{tabular*}
\end{table}

\begin{table}[ht]
\caption{Precision, recall and F1 of the state with the highest mean correlation (Sk) against the stress epochs (VIX close above 30 on the epoch's last trading day) of the S\&P~500 at 1Q for every clustering algorithm and number of states $k$, with the states clustered from the twelve features or from $\mu$ alone.}\label{tab:f1-all-1Q}
\begin{tabular*}{\textwidth}{@{\extracolsep\fill}llrrrr}
\toprule
$k$ & Algorithm & Precision & Recall & F1 (features) & F1 ($\mu$) \\
\midrule
2 & K-means & 0.353 & 0.600 & 0.444 & 0.258 \\
2 & Gaussian mixture & 0.299 & 0.725 & 0.423 & 0.457 \\
2 & HMM & 0.254 & 0.900 & 0.396 & 0.262 \\
3 & K-means & 0.426 & 0.500 & 0.460 & 0.535 \\
3 & Gaussian mixture & 0.480 & 0.600 & 0.533 & 0.517 \\
3 & HMM & 0.424 & 0.700 & 0.528 & 0.500 \\
4 & K-means & 0.444 & 0.500 & 0.471 & 0.535 \\
4 & Gaussian mixture & 0.586 & 0.425 & 0.493 & 0.452 \\
4 & HMM & 0.436 & 0.600 & 0.505 & 0.500 \\
\bottomrule
\end{tabular*}
\end{table}

\begin{table}[ht]
\caption{Granger $F$-tests between the phase-space risk score of the S\&P~500 ($k = 3$) and the VIX close on the epoch's last trading day, in both directions. Both series are taken at every 5th epoch, so consecutive windows share no trading days, and in levels; a lag is one such step (25 trading days at 1M, 75 trading days at 1Q). The score is in-sample.}\label{tab:granger}
\begin{tabular*}{\textwidth}{@{\extracolsep\fill}lrrrrrr}
\toprule
Scale & Lag & Observations & \hd{F score\\to VIX} & \hd{$p$ score\\to VIX} & \hd{F VIX\\to score} & \hd{$p$ VIX\\to score} \\
\midrule
1M & 1 & 259 & 0.18 & 0.669 & 12.18 & $<$0.001 \\
1M & 2 & 258 & 0.07 & 0.933 & 9.44 & $<$0.001 \\
1M & 3 & 257 & 0.41 & 0.747 & 7.88 & $<$0.001 \\
1M & 4 & 256 & 0.43 & 0.784 & 6.52 & $<$0.001 \\
1Q & 1 & 85 & 0.99 & 0.322 & 2.38 & 0.127 \\
1Q & 2 & 84 & 0.67 & 0.515 & 2.54 & 0.085 \\
1Q & 3 & 83 & 0.54 & 0.657 & 1.91 & 0.135 \\
1Q & 4 & 82 & 0.49 & 0.741 & 1.81 & 0.136 \\
\bottomrule
\end{tabular*}
\end{table}

\begin{table}[ht]
\caption{Out-of-sample precision, recall and F1 of S3, the state with the highest mean correlation, against the stress epochs of the S\&P~500 (VIX close above 30 on the epoch's last trading day). Walk-forward: for each calendar year from 2018 on, the Gaussian mixture refitted on the epochs that end before the year's first test epoch starts, the scaling, principal components and GARCH volatility from those epochs only, and the labels of every test year pooled before the scores are computed. Split: one fit on the epochs that end before the first test epoch starts. Features: the states clustered from all twelve features or from $\mu$ alone. Both score the same test epochs: 448 at 1M (29 stress epochs) and 149 at 1Q (12 stress epochs). In sample: the fit on every epoch, scored on the test epochs. The interval is the 95\% interval of a paired circular block bootstrap (1000 resamples, blocks of 25 epochs).}\label{tab:oos}
\begin{tabular*}{\textwidth}{@{\extracolsep\fill}lllrrrrr}
\toprule
Scale & Scheme & Features & Precision & Recall & F1 & \hd{F1 in\\sample} & \hd{F1 features\\$-$ $\mu$} \\
\midrule
1M & Walk-forward & 12 & 0.377 & 0.793 & 0.511 & 0.511 & \begin{tabular}[t]{@{}r@{}}0.026\\{[}$-$0.049, 0.190{]}\end{tabular} \\
1M & Walk-forward & $\mu$ & 0.432 & 0.552 & 0.485 & 0.487 &  \\
1M & Split & 12 & 0.404 & 0.793 & 0.535 & 0.511 & \begin{tabular}[t]{@{}r@{}}0.066\\{[}$-$0.038, 0.234{]}\end{tabular} \\
1M & Split & $\mu$ & 0.429 & 0.517 & 0.469 & 0.487 &  \\
1Q & Walk-forward & 12 & 0.500 & 0.417 & 0.455 & 0.516 & \begin{tabular}[t]{@{}r@{}}$-$0.064\\{[}$-$0.240, 0.086{]}\end{tabular} \\
1Q & Walk-forward & $\mu$ & 0.467 & 0.583 & 0.519 & 0.500 &  \\
1Q & Split & 12 & 0.455 & 0.417 & 0.435 & 0.516 & \begin{tabular}[t]{@{}r@{}}$-$0.048\\{[}$-$0.200, 0.088{]}\end{tabular} \\
1Q & Split & $\mu$ & 0.412 & 0.583 & 0.483 & 0.500 &  \\
\bottomrule
\end{tabular*}
\end{table}

\begin{table}[ht]
\caption{State shares of the dot-com basket (1996 to 2002) and the AI basket (2021 to 2026) by market condition, each basket with its own Gaussian mixture at $k = 3$. Conditions are dated on the S\&P~500 index with hindsight; a run-up is a rise of the index before a crisis.}\label{tab:bubbles}
\begin{tabular*}{\textwidth}{@{\extracolsep\fill}lllrrrrr}
\toprule
Scale & Basket & Condition & Epochs & Mean $\mu$ & S1 & S2 & S3 \\
\midrule
1M & Dot-com basket & All & 349 & 0.219 & 0.38 & 0.27 & 0.34 \\
1M & Dot-com basket & Normal & 92 & 0.123 & 0.77 & 0.23 & 0.00 \\
1M & Dot-com basket & Run-up & 97 & 0.165 & 0.62 & 0.33 & 0.05 \\
1M & Dot-com basket & Crisis & 142 & 0.309 & 0.02 & 0.25 & 0.72 \\
1M & Dot-com basket & Recovery & 17 & 0.307 & 0.00 & 0.29 & 0.71 \\
1M & AI basket & All & 291 & 0.360 & 0.36 & 0.41 & 0.23 \\
1M & AI basket & Normal & 73 & 0.235 & 0.48 & 0.48 & 0.04 \\
1M & AI basket & Run-up & 93 & 0.321 & 0.41 & 0.44 & 0.15 \\
1M & AI basket & Crisis & 54 & 0.560 & 0.02 & 0.22 & 0.76 \\
1M & AI basket & Recovery & 69 & 0.388 & 0.41 & 0.46 & 0.13 \\
1Q & Dot-com basket & All & 114 & 0.220 & 0.36 & 0.30 & 0.34 \\
1Q & Dot-com basket & Normal & 29 & 0.126 & 0.83 & 0.17 & 0.00 \\
1Q & Dot-com basket & Run-up & 29 & 0.162 & 0.52 & 0.48 & 0.00 \\
1Q & Dot-com basket & Crisis & 53 & 0.305 & 0.02 & 0.24 & 0.74 \\
1Q & Dot-com basket & Recovery & 2 & 0.196 & 0.00 & 1.00 & 0.00 \\
1Q & AI basket & All & 94 & 0.346 & 0.50 & 0.24 & 0.26 \\
1Q & AI basket & Normal & 21 & 0.218 & 0.52 & 0.48 & 0.00 \\
1Q & AI basket & Run-up & 27 & 0.300 & 0.59 & 0.41 & 0.00 \\
1Q & AI basket & Crisis & 24 & 0.512 & 0.12 & 0.04 & 0.83 \\
1Q & AI basket & Recovery & 21 & 0.346 & 0.76 & 0.05 & 0.19 \\
\bottomrule
\end{tabular*}
\end{table}

\begingroup
\renewcommand{\arraystretch}{0.88}
\begin{table}[ht]
\caption{Dynamics of the principal classification (Gaussian mixture of the twelve features, $k = 3$) and of the Gaussian mixture of $\mu$ alone at the same $k$ (the $\mu$-only mixture of the VIX check), each with its states numbered by mean $\mu$ and sized by its own fit (Epochs). A descriptive comparator, not a null model. Persistence: the share of pairs of epochs $(t, t + h)$ in the same state, every pair at step $h$; S1--S3 moves: pairs between the extremes in either direction. At step 5 the two windows of a pair share no trading days, but successive pairs overlap and the horizon is longer. Median days: the median run of consecutive epochs in a state, times the shift in trading days, the runs at the ends of the sample included. Difference: twelve features minus $\mu$ alone, with the 95\% interval of a paired circular block bootstrap of the pair or epoch contributions (1000 resamples, blocks of 25 contributions) that holds both states and the dates fixed and so leaves out the uncertainty of the fit; $^\dagger$: uninformative interval (a denominator below 10, fewer than 95\% of the resamples defined, or no width). Exploratory.}\label{tab:benchmark-dynamics}
\scriptsize
\begin{tabular*}{\textwidth}{@{\extracolsep\fill}llrrr}
\toprule
Market & Measure & \hd{Gaussian\\mixture} & \hd{$\mu$-only\\mixture} & \hd{Difference\\{[}95\% interval{]}} \\
\midrule
S\&P 500 1M & Epochs S1 & 613 & 710 & $-$97 \\
S\&P 500 1M & Epochs S2 & 533 & 425 & 108 \\
S\&P 500 1M & Epochs S3 & 153 & 164 & $-$11 \\
S\&P 500 1M & Persistence step 1 & 0.829 & 0.831 & $-$0.002 {[}$-$0.036, 0.029{]} \\
S\&P 500 1M & Persistence step 5 & 0.584 & 0.573 & 0.012 {[}$-$0.045, 0.068{]} \\
S\&P 500 1M & S3 stay step 1 & 0.824 & 0.793 & 0.031 {[}$-$0.040, 0.086{]} \\
S\&P 500 1M & S3 stay step 5 & 0.497 & 0.421 & 0.076 {[}$-$0.051, 0.198{]} \\
S\&P 500 1M & S1--S3 moves step 1 & 2 of 1298 & 3 of 1298 & $-$1 \\
S\&P 500 1M & S1--S3 moves step 5 & 44 of 1294 & 79 of 1294 & $-$35 \\
S\&P 500 1M & Median days S1 & 20.0 & 25.0 & $-$5.0 \\
S\&P 500 1M & Median days S2 & 15.0 & 15.0 & 0.0 \\
S\&P 500 1M & Median days S3 & 20.0 & 15.0 & 5.0 \\
S\&P 500 1Q & Epochs S1 & 224 & 198 & 26 \\
S\&P 500 1Q & Epochs S2 & 156 & 183 & $-$27 \\
S\&P 500 1Q & Epochs S3 & 50 & 49 & 1 \\
S\&P 500 1Q & Persistence step 1 & 0.830 & 0.876 & $-$0.047 {[}$-$0.079, $-$0.012{]} \\
S\&P 500 1Q & Persistence step 5 & 0.544 & 0.602 & $-$0.059 {[}$-$0.137, 0.012{]} \\
S\&P 500 1Q & S3 stay step 1 & 0.820 & 0.837 & $-$0.017 {[}$-$0.054, 0.028{]} \\
S\&P 500 1Q & S3 stay step 5 & 0.340 & 0.367 & $-$0.027 {[}$-$0.079, 0.031{]} \\
S\&P 500 1Q & S1--S3 moves step 1 & 3 of 429 & 1 of 429 & 2 \\
S\&P 500 1Q & S1--S3 moves step 5 & 25 of 425 & 9 of 425 & 16 \\
S\&P 500 1Q & Median days S1 & 82.5 & 97.5 & $-$15.0 \\
S\&P 500 1Q & Median days S2 & 45.0 & 82.5 & $-$37.5 \\
S\&P 500 1Q & Median days S3 & 75.0 & 90.0 & $-$15.0 \\
AI basket 1M & Epochs S1 & 104 & 159 & $-$55 \\
AI basket 1M & Epochs S2 & 120 & 108 & 12 \\
AI basket 1M & Epochs S3 & 67 & 24 & 43 \\
AI basket 1M & Persistence step 1 & 0.800 & 0.879 & $-$0.079 {[}$-$0.128, $-$0.034{]} \\
AI basket 1M & Persistence step 5 & 0.566 & 0.584 & $-$0.017 {[}$-$0.147, 0.122{]} \\
AI basket 1M & S3 stay step 1 & 0.864 & 0.833 & 0.030 {[}$-$0.090, 0.242{]} \\
AI basket 1M & S3 stay step 5 & 0.656 & 0.333 & 0.323 {[}0.025, 0.525{]} \\
AI basket 1M & S1--S3 moves step 1 & 1 of 290 & 0 of 290 & 1 \\
AI basket 1M & S1--S3 moves step 5 & 9 of 286 & 3 of 286 & 6 \\
AI basket 1M & Median days S1 & 20.0 & 50.0 & $-$30.0 \\
AI basket 1M & Median days S2 & 15.0 & 22.5 & $-$7.5 \\
AI basket 1M & Median days S3 & 20.0 & 32.5 & $-$12.5 \\
AI basket 1Q & Epochs S1 & 47 & 47 & 0 \\
AI basket 1Q & Epochs S2 & 23 & 24 & $-$1 \\
AI basket 1Q & Epochs S3 & 24 & 23 & 1 \\
AI basket 1Q & Persistence step 1 & 0.892 & 0.839 & 0.054 {[}$-$0.011, 0.108{]} \\
AI basket 1Q & Persistence step 5 & 0.551 & 0.461 & 0.090 {[}$-$0.124, 0.315{]} \\
AI basket 1Q & S3 stay step 1 & 0.917 & 0.913 & 0.004 {[}$-$0.042, 0.040{]} \\
AI basket 1Q & S3 stay step 5 & 0.625 & 0.609 & 0.016 {[}$-$0.042, 0.067{]} \\
AI basket 1Q & S1--S3 moves step 1 & 2 of 93 & 0 of 93 & 2 \\
AI basket 1Q & S1--S3 moves step 5 & 18 of 89 & 11 of 89 & 7 \\
AI basket 1Q & Median days S1 & 150.0 & 82.5 & 67.5 \\
AI basket 1Q & Median days S2 & 75.0 & 52.5 & 22.5 \\
AI basket 1Q & Median days S3 & 180.0 & 172.5 & 7.5 \\
\bottomrule
\end{tabular*}
\end{table}

\endgroup
\begin{table}[ht]
\caption{Market conditions of the principal classification (Gaussian mixture, $k = 3$) and of the $\mu$-only mixture (Supplementary Table~\ref{tab:benchmark-dynamics}), with numerators and denominators. The conditions are dated with hindsight on the S\&P~500 index, the same epochs for both. $P$(S3 $\mid$ crisis) is the share of the crisis epochs in S3; $P$(crisis $\mid$ S3) the share of the S3 epochs in a crisis. A named crisis reaches S3 when any of its epochs is in it; a named recovery ends in the state of the last epoch of its last segment (a recovery broken by nested crises has several). One crisis left out: the range over the named crises of $P$(S3 $\mid$ crisis) with that crisis's epochs removed from both, the states not refitted; nested crises are not independent. Interval and $^\dagger$ as in Supplementary Table~\ref{tab:benchmark-dynamics}. Exploratory.}\label{tab:benchmark-conditions}
\begin{tabular*}{\textwidth}{@{\extracolsep\fill}llrrr}
\toprule
Market & Measure & \hd{Gaussian\\mixture} & \hd{$\mu$-only\\mixture} & \hd{Difference\\{[}95\% interval{]}} \\
\midrule
S\&P 500 1M & $P$(S3 $\mid$ crisis) & 102/285 (0.358) & 89/285 (0.312) & \begin{tabular}[t]{@{}r@{}}0.046\\{[}$-$0.046, 0.152{]}\end{tabular} \\
S\&P 500 1M & $P$(crisis $\mid$ S3) & 102/153 (0.667) & 89/164 (0.543) & 0.124 \\
S\&P 500 1M & $P$(S3 $\mid$ normal) & 14/317 (0.044) & 26/317 (0.082) & $-$0.038 \\
S\&P 500 1M & Crisis $-$ normal & 0.314 & 0.230 & 0.083 \\
S\&P 500 1M & Crises reach S3 & 8 of 8 & 7 of 8 & 1 \\
S\&P 500 1M & Recoveries reach S1 & 8 of 8 & 8 of 8 & 0 \\
S\&P 500 1M & Recoveries end in S1 & 8 of 8 & 7 of 8 & 1 \\
S\&P 500 1M & One crisis left out & 0.341 to 0.439 & 0.278 to 0.454 & $-$0.015 to 0.069 \\
S\&P 500 1Q & $P$(S3 $\mid$ crisis) & 43/117 (0.368) & 40/117 (0.342) & \begin{tabular}[t]{@{}r@{}}0.026\\{[}0.000, 0.072{]}\end{tabular} \\
S\&P 500 1Q & $P$(crisis $\mid$ S3) & 43/50 (0.860) & 40/49 (0.816) & 0.044 \\
S\&P 500 1Q & $P$(S3 $\mid$ normal) & 4/104 (0.038) & 4/104 (0.038) & 0.000 \\
S\&P 500 1Q & Crisis $-$ normal & 0.329 & 0.303 & 0.026 \\
S\&P 500 1Q & Crises reach S3 & 6 of 8 & 6 of 8 & 0 \\
S\&P 500 1Q & Recoveries reach S1 & 6 of 8 & 6 of 8 & 0 \\
S\&P 500 1Q & Recoveries end in S1 & 4 of 8 & 5 of 8 & $-$1 \\
S\&P 500 1Q & One crisis left out & 0.330 to 0.494 & 0.303 to 0.460 & 0.009 to 0.034 \\
AI basket 1M & $P$(S3 $\mid$ crisis) & 41/54 (0.759) & 23/54 (0.426) & \begin{tabular}[t]{@{}r@{}}0.333\\{[}0.125, 0.478{]}\end{tabular} \\
AI basket 1M & $P$(crisis $\mid$ S3) & 41/67 (0.612) & 23/24 (0.958) & $-$0.346 \\
AI basket 1M & $P$(S3 $\mid$ normal) & 3/73 (0.041) & 0/73 (0.000) & 0.041 \\
AI basket 1M & Crisis $-$ normal & 0.718 & 0.426 & 0.292 \\
AI basket 1M & Crises reach S3 & 2 of 2 & 2 of 2 & 0 \\
AI basket 1M & Recoveries reach S1 & 2 of 2 & 2 of 2 & 0 \\
AI basket 1M & Recoveries end in S1 & 1 of 2 & 1 of 2 & 0 \\
AI basket 1Q & $P$(S3 $\mid$ crisis) & 20/24 (0.833) & 20/24 (0.833) & \begin{tabular}[t]{@{}r@{}}0.000\\{[}0.000, 0.000{]}$^\dagger$\end{tabular} \\
AI basket 1Q & $P$(crisis $\mid$ S3) & 20/24 (0.833) & 20/23 (0.870) & $-$0.036 \\
AI basket 1Q & $P$(S3 $\mid$ normal) & 0/21 (0.000) & 0/21 (0.000) & 0.000 \\
AI basket 1Q & Crisis $-$ normal & 0.833 & 0.833 & 0.000 \\
AI basket 1Q & Crises reach S3 & 2 of 2 & 2 of 2 & 0 \\
AI basket 1Q & Recoveries reach S1 & 2 of 2 & 2 of 2 & 0 \\
AI basket 1Q & Recoveries end in S1 & 2 of 2 & 2 of 2 & 0 \\
\bottomrule
\end{tabular*}
\end{table}

\begin{table}[ht]
\caption{Loadings of the principal components at 1M on the twelve standardised features, with each component's share of the variance and its Pearson correlation $r$ with $\mu$. The components keep 95\% of the variance; the sign of a component is arbitrary.}\label{tab:pca-1M}
\begin{tabular*}{\textwidth}{@{\extracolsep\fill}llrrrrrrr}
\toprule
Market & Feature & PC1 & PC2 & PC3 & PC4 & PC5 & PC6 & PC7 \\
\midrule
S\&P 500 & Panel index return & $-$0.01 & 0.04 & $-$0.13 & 0.96 & $-$0.21 & 0.00 &  \\
 & $\mu$ & 0.38 & 0.13 & 0.13 & $-$0.03 & $-$0.19 & 0.00 &  \\
 & GARCH volatility & 0.26 & 0.06 & 0.27 & 0.23 & 0.65 & $-$0.15 &  \\
 & Markowitz risk & 0.34 & $-$0.07 & 0.23 & 0.07 & 0.35 & $-$0.14 &  \\
 & Network entropy & 0.33 & 0.16 & $-$0.09 & $-$0.05 & $-$0.35 & $-$0.13 &  \\
 & Communication efficiency & 0.39 & 0.10 & 0.03 & $-$0.02 & $-$0.05 & 0.14 &  \\
 & Forman--Ricci curvature & $-$0.38 & $-$0.09 & $-$0.01 & 0.00 & $-$0.05 & $-$0.26 &  \\
 & Persistent entropy & $-$0.26 & $-$0.08 & 0.54 & 0.03 & $-$0.16 & $-$0.61 &  \\
 & Landscape $L_1$ norm & $-$0.17 & 0.67 & $-$0.01 & $-$0.02 & 0.11 & $-$0.03 &  \\
 & Landscape $L_2$ norm & $-$0.18 & 0.67 & $-$0.01 & $-$0.02 & 0.10 & $-$0.03 &  \\
 & $H_\mathrm{m}$ & 0.32 & 0.17 & 0.25 & $-$0.06 & $-$0.42 & $-$0.23 &  \\
 & $H_\mathrm{gr}$ & $-$0.19 & 0.02 & 0.68 & 0.07 & $-$0.14 & 0.65 &  \\
 & Variance share & 0.52 & 0.15 & 0.10 & 0.08 & 0.07 & 0.03 &  \\
 & $r$ with $\mu$ & 0.95 & 0.17 & 0.15 & $-$0.03 & $-$0.17 & 0.00 &  \\
AI basket & Panel index return & $-$0.03 & 0.10 & $-$0.11 & 0.92 & 0.36 & $-$0.04 & $-$0.06 \\
 & $\mu$ & 0.37 & 0.08 & 0.25 & 0.04 & $-$0.05 & $-$0.10 & $-$0.13 \\
 & GARCH volatility & 0.29 & 0.09 & $-$0.26 & 0.19 & $-$0.43 & 0.62 & 0.43 \\
 & Markowitz risk & 0.35 & $-$0.04 & 0.06 & 0.15 & $-$0.27 & $-$0.29 & 0.08 \\
 & Network entropy & 0.26 & 0.20 & 0.27 & $-$0.19 & 0.67 & 0.13 & 0.55 \\
 & Communication efficiency & 0.38 & 0.08 & 0.06 & 0.04 & $-$0.12 & $-$0.07 & $-$0.09 \\
 & Forman--Ricci curvature & $-$0.38 & $-$0.11 & 0.04 & 0.02 & 0.05 & 0.00 & 0.11 \\
 & Persistent entropy & $-$0.25 & $-$0.30 & 0.40 & 0.20 & $-$0.30 & $-$0.32 & 0.59 \\
 & Landscape $L_1$ norm & $-$0.21 & 0.64 & 0.08 & 0.00 & $-$0.18 & $-$0.10 & 0.04 \\
 & Landscape $L_2$ norm & $-$0.21 & 0.64 & 0.08 & $-$0.01 & $-$0.16 & $-$0.09 & 0.05 \\
 & $H_\mathrm{m}$ & 0.29 & 0.04 & 0.53 & 0.08 & $-$0.07 & $-$0.07 & $-$0.23 \\
 & $H_\mathrm{gr}$ & $-$0.25 & $-$0.08 & 0.56 & 0.11 & $-$0.05 & 0.62 & $-$0.25 \\
 & Variance share & 0.54 & 0.14 & 0.10 & 0.09 & 0.05 & 0.03 & 0.02 \\
 & $r$ with $\mu$ & 0.94 & 0.11 & 0.28 & 0.04 & $-$0.04 & $-$0.06 & $-$0.07 \\
\bottomrule
\end{tabular*}
\end{table}

\begin{table}[ht]
\caption{Loadings of the principal components at 1Q on the twelve standardised features, with each component's share of the variance and its Pearson correlation $r$ with $\mu$. The components keep 95\% of the variance; the sign of a component is arbitrary.}\label{tab:pca-1Q}
\begin{tabular*}{\textwidth}{@{\extracolsep\fill}llrrrrrrr}
\toprule
Market & Feature & PC1 & PC2 & PC3 & PC4 & PC5 & PC6 & PC7 \\
\midrule
S\&P 500 & Panel index return & $-$0.03 & 0.07 & 0.73 & 0.51 & $-$0.43 & 0.08 & $-$0.04 \\
 & $\mu$ & 0.37 & 0.19 & 0.05 & $-$0.21 & $-$0.17 & 0.00 & $-$0.08 \\
 & GARCH volatility & 0.24 & 0.25 & 0.16 & 0.37 & 0.55 & $-$0.42 & 0.26 \\
 & Markowitz risk & 0.36 & 0.10 & $-$0.05 & 0.14 & 0.22 & $-$0.20 & $-$0.01 \\
 & Network entropy & 0.35 & $-$0.04 & 0.19 & $-$0.26 & $-$0.02 & 0.13 & 0.26 \\
 & Communication efficiency & 0.38 & 0.06 & 0.09 & $-$0.15 & 0.01 & 0.07 & $-$0.32 \\
 & Forman--Ricci curvature & $-$0.36 & $-$0.03 & $-$0.10 & 0.07 & $-$0.09 & $-$0.09 & 0.62 \\
 & Persistent entropy & $-$0.19 & 0.48 & $-$0.31 & 0.13 & $-$0.34 & $-$0.47 & $-$0.35 \\
 & Landscape $L_1$ norm & $-$0.29 & 0.29 & 0.34 & $-$0.39 & 0.22 & $-$0.06 & $-$0.06 \\
 & Landscape $L_2$ norm & $-$0.30 & 0.29 & 0.34 & $-$0.38 & 0.21 & $-$0.06 & $-$0.05 \\
 & $H_\mathrm{m}$ & 0.27 & 0.38 & $-$0.06 & $-$0.25 & $-$0.44 & $-$0.09 & 0.49 \\
 & $H_\mathrm{gr}$ & $-$0.04 & 0.58 & $-$0.21 & 0.26 & 0.18 & 0.71 & 0.04 \\
 & Variance share & 0.53 & 0.13 & 0.09 & 0.08 & 0.06 & 0.05 & 0.03 \\
 & $r$ with $\mu$ & 0.93 & 0.24 & 0.06 & $-$0.20 & $-$0.15 & 0.00 & $-$0.05 \\
AI basket & Panel index return & $-$0.01 & 0.04 & $-$0.22 & 0.95 & $-$0.18 &  &  \\
 & $\mu$ & 0.36 & $-$0.07 & 0.26 & 0.06 & $-$0.04 &  &  \\
 & GARCH volatility & 0.32 & 0.08 & 0.08 & 0.05 & 0.57 &  &  \\
 & Markowitz risk & 0.35 & $-$0.03 & $-$0.06 & 0.08 & 0.25 &  &  \\
 & Network entropy & 0.33 & 0.11 & 0.00 & $-$0.12 & $-$0.47 &  &  \\
 & Communication efficiency & 0.37 & 0.06 & 0.09 & 0.03 & 0.02 &  &  \\
 & Forman--Ricci curvature & $-$0.37 & $-$0.12 & $-$0.04 & $-$0.02 & $-$0.02 &  &  \\
 & Persistent entropy & $-$0.29 & $-$0.37 & 0.04 & 0.12 & 0.50 &  &  \\
 & Landscape $L_1$ norm & $-$0.21 & 0.53 & 0.38 & 0.08 & 0.07 &  &  \\
 & Landscape $L_2$ norm & $-$0.21 & 0.53 & 0.38 & 0.08 & 0.07 &  &  \\
 & $H_\mathrm{m}$ & 0.20 & $-$0.30 & 0.60 & 0.19 & 0.00 &  &  \\
 & $H_\mathrm{gr}$ & $-$0.21 & $-$0.42 & 0.47 & 0.03 & $-$0.30 &  &  \\
 & Variance share & 0.58 & 0.14 & 0.11 & 0.08 & 0.03 &  &  \\
 & $r$ with $\mu$ & 0.94 & $-$0.10 & 0.29 & 0.06 & $-$0.02 &  &  \\
\bottomrule
\end{tabular*}
\end{table}

\begin{table}[ht]
\caption{The AI basket: its 100 stocks by tier and Yahoo industry. The rule takes the US-listed stocks and ADRs of Nasdaq's screener listed by 2020 with a market cap of at least \$1~bn on the download day whose present Yahoo industry is in a tier, and the named platforms (MSFT, GOOGL, AMZN, META, ORCL, IBM) whatever their industry, with one share class per company and complete prices, and keeps the 100 with the largest mean daily dollar volume in December 2020, as the dot-com basket does in December 1995. The last column counts the stocks also in the S\&P~500 panel.}\label{tab:ai-basket}
\begin{tabular*}{\textwidth}{@{\extracolsep\fill}llrr}
\toprule
Tier & Industry & Stocks & In the S\&P~500 panel \\
\midrule
Core & Named platforms & 6 & 4 \\
 & Semiconductor Equipment \& Materials & 8 & 4 \\
 & Semiconductors & 18 & 11 \\
Growth & Communication Equipment & 8 & 4 \\
 & Computer Hardware & 8 & 2 \\
 & Electrical Equipment \& Parts & 5 & 1 \\
 & Electronic Components & 6 & 4 \\
 & Utilities: independent Power Producers & 2 & 0 \\
Software & Software: infrastructure & 39 & 6 \\
All &  & 100 & 36 \\
\bottomrule
\end{tabular*}
\end{table}

\begin{table}[ht]
\caption{S\&P~500 episodes at 1Q. Each fraction counts S3 epochs within the crisis. The last two columns
give the state of the final recovery epoch. The columns headed Features use the principal classification and those headed $\mu$ the mixture fitted to $\mu$ alone.
The dot-com decline is observed from 2001 onwards.}\label{tab:quarterly-episodes}
\centering
\begin{tabular*}{\linewidth}{@{\extracolsep{\fill}}lrrrrrr@{}}
\toprule
 & \multicolumn{2}{c}{Crisis in S3} & \multicolumn{2}{c}{Crisis, twelve features} &
 \multicolumn{2}{c}{Recovery end}\\
Crisis & Features & $\mu$ & Start & End & Features & $\mu$\\
\midrule
Dot-com decline & 0/30 & 0/30 & S1 & S2 & S2 & S1\\
Lehman collapse & 11/28 & 11/28 & S2 & S3 & S2 & S2\\
Flash crash & 7/8 & 7/8 & S2 & S3 & S2 & S2\\
US downgrade & 7/12 & 7/12 & S2 & S3 & S1 & S1\\
2018 decline & 0/9 & 0/9 & S1 & S2 & S1 & S1\\
COVID & 6/6 & 6/6 & S3 & S3 & S2 & S2\\
2022 decline & 8/18 & 7/18 & S1 & S3 & S1 & S1\\
Tariff shock & 4/6 & 2/6 & S1 & S3 & S1 & S1\\
\bottomrule
\end{tabular*}
\end{table}

\clearpage
\section*{Supplementary figures}

\clearpage

\clearpage

\clearpage

\clearpage

\clearpage

\clearpage

\clearpage

\clearpage

\clearpage

\clearpage

\clearpage

\clearpage

\clearpage

\clearpage

\clearpage

\clearpage

\clearpage
\begin{figure}[htbp]
\centering
\includegraphics[width=\textwidth,height=0.85\textheight,keepaspectratio]{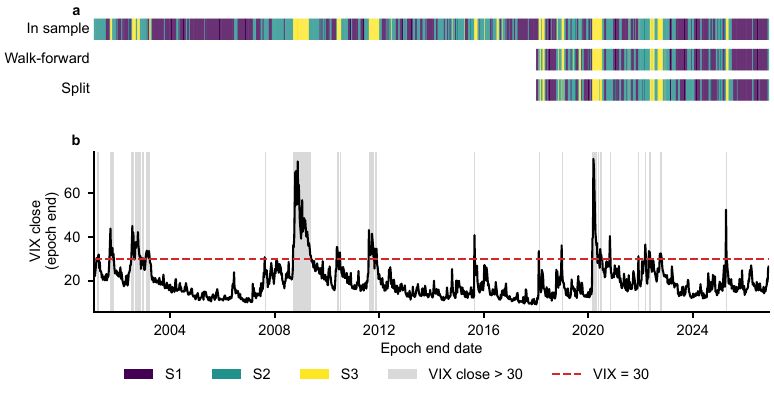}
\caption{\textbf{States out of sample, S\&P~500 1M.} \textbf{a}, State of the Gaussian mixture ($k = 3$) of each epoch, drawn from its last trading day, fitted on every epoch (in sample), refitted on the epochs before each calendar year from 2018 on (walk-forward) and fitted once on the epochs before 2018 (split); out-of-sample rows are blank before the first test epoch. \textbf{b}, Closing value of the VIX on the last trading day of each epoch with the threshold of 30 (dashed line). Grey bands mark the stress epochs, whose close is above it.}
\label{fig:oos_timeline-SP500-1M}
\end{figure}

\begin{figure}[htbp]
\centering
\includegraphics[width=\textwidth,height=0.85\textheight,keepaspectratio]{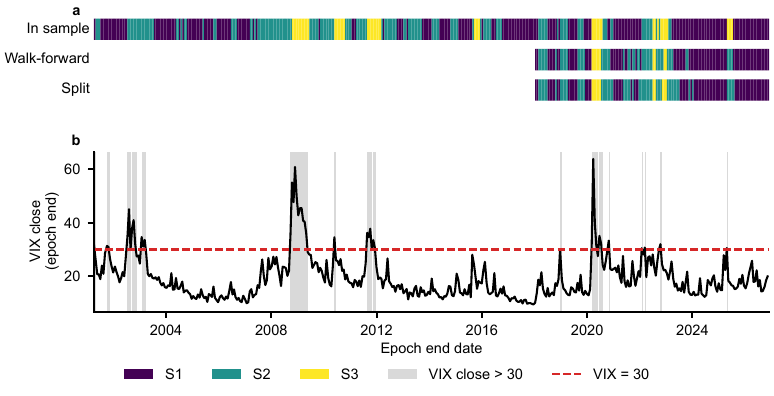}
\caption{\textbf{States out of sample, S\&P~500 1Q.} \textbf{a}, State of the Gaussian mixture ($k = 3$) of each epoch, drawn from its last trading day, fitted on every epoch (in sample), refitted on the epochs before each calendar year from 2018 on (walk-forward) and fitted once on the epochs before 2018 (split); out-of-sample rows are blank before the first test epoch. \textbf{b}, Closing value of the VIX on the last trading day of each epoch with the threshold of 30 (dashed line). Grey bands mark the stress epochs, whose close is above it.}
\label{fig:oos_timeline-SP500-1Q}
\end{figure}

\clearpage

\clearpage

\end{document}